\documentclass[11pt,letterpaper]{article}

\usepackage[margin=1in]{geometry}
\usepackage[T1]{fontenc}
\usepackage[utf8]{inputenc}
\usepackage{lmodern}
\usepackage{microtype}
\usepackage{amsmath,amssymb,amsthm}
\usepackage{graphicx}
\usepackage{booktabs,array,tabularx,longtable,multirow}
\usepackage{algorithm,float,pdflscape}
\usepackage[font=small,labelfont=bf]{caption}
\usepackage{parskip}
\usepackage{natbib}
\usepackage[dvipsnames]{xcolor}
\usepackage{hyperref}
\usepackage{bookmark}
\usepackage{xurl}
\hypersetup{
  pdftitle={A Signal Recovery Coefficient: Semiparametric Inference for Evaluating Alternatives to Clinical Measurements},
  pdfauthor={Suin Kim; Haeun Moon},
  pdfkeywords={biomarker evaluation, cross-fitting, efficient influence function, estimated responses, digital mobility},
  colorlinks=true,
  linkcolor=MidnightBlue,
  citecolor=MidnightBlue,
  urlcolor=MidnightBlue
}

\newcolumntype{Y}{>{\raggedright\arraybackslash}X}
\allowdisplaybreaks[1]
\newtheorem{theorem}{Theorem}
\newtheorem{proposition}{Proposition}
\newtheorem{lemma}{Lemma}

\theoremstyle{remark}
\newtheorem{remark}{Remark}
\newtheorem{corollary}{Corollary}

\makeatletter
\renewcommand\paragraph{\@startsection{paragraph}{4}{\z@}%
  {-1.4ex \@plus -.4ex \@minus -.2ex}%
  {.55ex \@plus .2ex}%
  {\normalfont\normalsize\bfseries}}
\renewcommand{\fps@figure}{htbp}
\makeatother

\newcommand{\startsupplement}{%
  \clearpage
  \phantomsection\label{supplementary-material}
  \pdfbookmark[0]{Supplementary Materials}{supplementary.materials}%
  \begin{center}\LARGE\bfseries Supplementary Materials\end{center}
  \medskip
  \setcounter{section}{0}%
  \setcounter{subsection}{0}%
  \setcounter{subsubsection}{0}%
  \setcounter{equation}{0}%
  \setcounter{figure}{0}%
  \setcounter{table}{0}%
  \setcounter{algorithm}{0}%
  \setcounter{theorem}{0}%
  \setcounter{proposition}{0}%
  \setcounter{lemma}{0}%
  \setcounter{assumption}{0}%
  \setcounter{remark}{0}%
  \setcounter{corollary}{0}%
  \renewcommand{\thesection}{S\arabic{section}}%
  \renewcommand{\theequation}{S\arabic{equation}}%
  \renewcommand{\thefigure}{S\arabic{figure}}%
  \renewcommand{\thetable}{S\arabic{table}}%
  \renewcommand{\thealgorithm}{S\arabic{algorithm}}%
  \renewcommand{\thetheorem}{S\arabic{theorem}}%
  \renewcommand{\theproposition}{S\arabic{proposition}}%
  \renewcommand{\thelemma}{S\arabic{lemma}}%
  \renewcommand{\theassumption}{S\arabic{assumption}}%
  \renewcommand{\theremark}{S\arabic{remark}}%
  \renewcommand{\thecorollary}{S\arabic{corollary}}%
  \renewcommand{\theHsection}{supp.\arabic{section}}%
  \renewcommand{\theHequation}{supp.\arabic{equation}}%
  \renewcommand{\theHfigure}{supp.\arabic{figure}}%
  \renewcommand{\theHtable}{supp.\arabic{table}}%
  \renewcommand{\theHalgorithm}{supp.\arabic{algorithm}}%
  \renewcommand{\theHtheorem}{supp.\arabic{theorem}}%
  \renewcommand{\theHproposition}{supp.\arabic{proposition}}%
  \renewcommand{\theHlemma}{supp.\arabic{lemma}}%
  \renewcommand{\theHassumption}{supp.\arabic{assumption}}%
  \renewcommand{\theHremark}{supp.\arabic{remark}}%
  \renewcommand{\theHcorollary}{supp.\arabic{corollary}}%
  \captionsetup{labelfont=md}%
}

\title{\bfseries A Signal Recovery Coefficient: Semiparametric Inference for Evaluating Alternatives to Clinical Measurements}
\author{%
  Suin Kim$^{1}$ \quad and \quad Haeun Moon$^{2}$\\[0.5em]
  \small $^{1}$Institute for Data Innovation in Science, Seoul National University\\
  \small $^{2}$Department of Statistics, Seoul National University\\[0.35em]
  \small for the Alzheimer's Disease Neuroimaging Initiative\thanks{This work was supported by the Global-LAMP Program through a grant from the National Research Foundation of Korea (NRF) funded by the Ministry of Education (No. RS-2023-00301976), and by an NRF grant funded by the Korean government (MSIT) (No. RS-2026-25499129). Data used in preparation of this article were obtained from the Alzheimer's Disease Neuroimaging Initiative (ADNI) database (\url{https://adni.loni.usc.edu/}). As such, the investigators within the ADNI contributed to the design and implementation of ADNI and/or provided data but did not participate in analysis or writing of this report. A complete listing of ADNI investigators can be found at: \url{http://adni.loni.usc.edu/wp-content/uploads/how_to_apply/ADNI_Acknowledgement_List.pdf}.}%
}
\date{}

\begin{document}
\maketitle
% Main manuscript body. Compile main.tex.
\begin{abstract}
Costly or invasive clinical measurements motivate accessible alternatives. Candidates are commonly evaluated by how well they reproduce an established measurement or predict a clinical outcome. Neither criterion, however, directly assesses whether a candidate preserves the variation in expected clinical outcomes captured by the established measurement. We propose a signal recovery coefficient, defined as the proportion of variation in $E(Y\mid X)$, the expected outcome given the established measurement $X$, that is recoverable from a candidate. We first study unrestricted estimation through successive regressions with estimated responses, where dependence among estimation errors complicates inference. We establish conditions under which a three-way cross-fitted estimator attains the efficiency bound in a nonparametric model. We also develop a basis-restricted estimator that projects the recoverable signal onto a prespecified finite-dimensional space, avoiding successive regressions. The resulting coefficient never exceeds the signal recovery coefficient, so inference for it yields valid lower confidence bounds even under basis misspecification; when the space contains the recoverable signal, the estimator attains the efficiency bound. It further provides a chi-square test of zero recovery, where first-order inference is degenerate. Applications to Alzheimer's disease biomarkers and daily-life walking measurements show that rankings by signal recovery can differ from conventional criteria.
\end{abstract}

\noindent%

\section{Introduction}
\label{sec:intro}

When an established clinical measurement is costly, invasive, or requires specialized equipment, investigators often seek more accessible measurements that can assume some of its roles. In Alzheimer's disease research, blood biomarkers have been evaluated as alternatives to positron emission tomography (PET) and cerebrospinal fluid (CSF) assays and as first-stage screening tools preceding those tests \citep{Palmqvist2025}. In research on mobility impairment, wearable devices can measure walking performance in daily life, raising the question of how well these measurements can fulfill some of the roles of supervised clinic-based assessments \citep{mikolaizak2022}. These settings pose a common replacement problem: what constitutes an adequate replacement depends on the clinical question the established measurement is intended to address \citep{Goldsack2020}. When the scientific interest lies in how the biological, pathological, or functional state represented by the established measurement relates to a clinical outcome, rather than in predicting the outcome itself, the relevant question is whether a more accessible measurement preserves the information that the established measurement carries about that outcome \citep{jack2018}. We focus on this outcome-related role and ask, for a prespecified clinical outcome, how much of this information can be recovered from a more accessible measurement. Throughout, we refer to the established measurement as the \emph{reference}, denoted by $X$, and to the more accessible measurement as the \emph{candidate}, denoted by $M$; we denote the outcome by $Y$.

Candidate measurements are commonly evaluated in two ways. One approach assesses how well $M$ reproduces $X$, using criteria such as the area under the receiver operating characteristic curve (AUC) for a dichotomized reference, rank correlation between $X$ and $M$, or the proportion of variation in $X$ explained by $M$. Blood biomarkers have been evaluated in this way against amyloid burden \citep{jack2023}, and wearable gait measures against clinical motor severity \citep{ZiaUrRehman2021}; we refer to this type of evaluation as \emph{reference prediction}. A second approach assesses how well $M$ predicts $Y$, often relative to the predictive performance of $X$. Blood biomarkers have been evaluated in this way against cognitive outcomes, including comparisons with amyloid PET \citep{mattssoncarlgren2023}, and sensor-derived gait measures against self-reported walking limitations \citep{adusumilli2018}; we refer to this as \emph{outcome prediction}.

These two evaluations can favor candidates for reasons unrelated to the reference's outcome-related role. Reference prediction can favor a candidate that captures variation in $X$ that contributes little to the outcome. Associations with clinical outcomes may vary across the range of a reference measurement \citep{Farrell2021}. Conversely, outcome prediction can favor a candidate that predicts $Y$ using prognostic information that is not represented by $X$. Such a candidate can predict the outcome well without preserving the outcome-related information carried by the reference. When it replaces the reference, however, its values are interpreted as information about the state that the reference measures, so that prognostic information from other sources is attributed to that state. Neither criterion therefore isolates the part of the reference that distinguishes individuals with different expected outcomes. We call the extent to which a candidate retains this information \emph{signal recovery}.

To quantify signal recovery, let $\nu(x):=E(Y\mid X=x)$ denote the outcome-related signal carried by the reference. The part of this signal that is recoverable from the candidate is $\mu(m):=E\{\nu(X)\mid M=m\}$. We define the signal recovery coefficient as
\begin{equation}\label{eq:theta-intro}
\theta := \frac{\operatorname{Var}\{\mu(M)\}}{\operatorname{Var}\{\nu(X)\}},
\end{equation}
whenever $\operatorname{Var}\{\nu(X)\}>0$. That is, $\theta$ is the proportion of variation in the reference's outcome-related signal that remains representable from the candidate. A value of one means that the entire reference signal is recoverable from $M$, whereas a value of zero means that $M$ recovers none of its variation. Because the coefficient is defined through $\nu(X)$, it rewards a candidate only for reproducing the part of the reference that distinguishes individuals with different expected outcomes.

\begin{figure}[htp!]
    \centering
    \includegraphics[width=\linewidth]{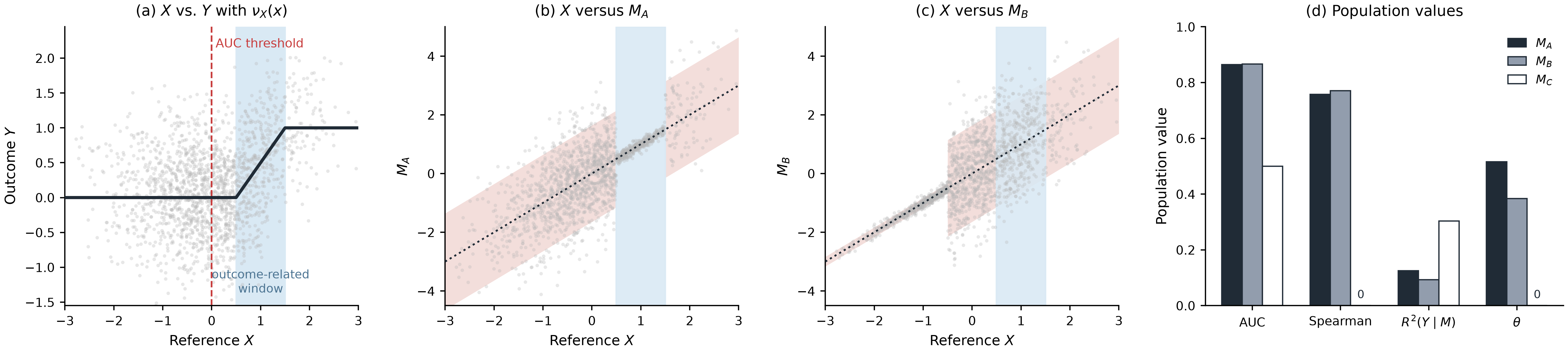}
    \caption{\footnotesize A toy example with mutually independent $X,W\sim N(0,1)$ and $\epsilon\sim N(0,1/16)$, where $Y=\nu(X)+0.5W+\epsilon$ and $\nu(x)=\min\{\max(x-0.5,0),1\}$. Candidates $M_A$ and $M_B$ are noisy versions of $X$, with normal noise whose standard deviation is 0.1 on the interval $0.5 < X <1.5$ for $M_A$ and on $X < -0.5$ for $M_B$, and 1 elsewhere. Candidate $M_C$ is $W$ measured with standard normal noise. Panel (a) shows $\nu$ together with the cutoff $X>0$ used to define the binary reference for AUC (dashed line) and the interval over which $\nu$ varies (shaded region). Panels (b) and (c) plot $M_A$ and $M_B$ against $X$. Panel (d) reports population values of AUC for predicting $I(X>0)$, Spearman correlation with $X$, $R^2(Y \mid M)$, and $\theta$ for each candidate.}
    \label{fig:intro-targets}
\end{figure}

Figure~\ref{fig:intro-targets} illustrates why signal recovery can differ from both reference prediction and outcome prediction. In the example, the outcome-related signal $\nu(X)$ varies only over part of the range of $X$, a pattern that can arise when associations with subsequent outcomes strengthen only beyond particular ranges of amyloid burden, gait speed, or kidney function \citep{Farrell2021,Toots2013}. Candidate $M_A$ measures $X$ precisely where $\nu(X)$ varies, whereas $M_B$ is precise mainly where $\nu(X)$ is flat. Candidate $M_C$ is independent of $X$ and contains separate information about $Y$. Because $M_A$ and $M_B$ are similarly associated with $X$ overall, AUC and Spearman correlation barely distinguish them. Outcome prediction favors $M_C$, which predicts $Y$ well without measuring $X$. In contrast, $\theta$ ranks $M_A$ highest because it recovers the largest share of the variation in $\nu$.

Our goal is to estimate the signal recovery coefficient $\theta$ from the available data. A natural starting point is a nonparametric plug-in estimator, obtained by estimating the regression functions that define the numerator and denominator of $\theta$ using flexible machine-learning methods. This approach can accommodate complex relationships and reduce bias due to model misspecification, but the resulting plug-in estimator may inherit estimation error from these nuisance functions and fail to achieve root-$n$ convergence or valid inference without further correction. This motivates a one-step estimator, following the general approach in the semiparametric literature \citep{bickel1993,kennedy2024}. Estimating the required regression functions, however, involves successive regressions in which fitted values from one regression serve as responses in the next. Such regressions also arise in longitudinal causal inference \citep{Bang2005}, and the dependence among their estimation errors complicates control of the second-order remainder. We construct an unrestricted estimator using three-way cross-fitting and give conditions under which it attains the nonparametric efficiency bound. As an alternative route, we develop a basis-restricted estimator that projects the recoverable signal onto a prespecified finite-dimensional space, thereby avoiding regressions on estimated responses. Its inference conditions are expressed in terms of nuisance-estimation rates, which can be assessed using established convergence-rate results for flexible machine-learning methods. Because projection can only discard part of the recoverable signal, the projected coefficient never exceeds $\theta$; we therefore obtain lower confidence bounds for $\theta$ that remain valid even when the space omits part of this signal. When the space contains the recoverable signal, the two coefficients coincide, and the basis-restricted estimator attains the same efficiency bound as the unrestricted estimator. Finally, the projection yields a chi-square test of zero recovery that addresses null degeneracy without requiring additional sample splitting beyond that used for nuisance estimation or data perturbation, strategies considered in related importance-measure testing problems \citep{Williamson2023,Dai2024,chen2024zipper}.

We illustrate the proposed methods in two clinical applications. In Alzheimer's disease, we evaluate plasma biomarkers as alternatives to costly PET imaging and invasive cerebrospinal fluid assays, assessing how much of the reference measurements' signal about clinical severity they recover. The biomarkers based on phosphorylated tau 217 have the highest estimated recovery for amyloid PET, tau PET, and cerebrospinal fluid references, although conventional evaluation criteria sometimes favor other candidates. In mobility impairment, we evaluate wearable measures of daily-life walking as alternatives to clinic-based assessments, using patient- or caregiver-reported function as the outcome \citep{mikolaizak2022}. Across four clinical populations, a panel of 24 walking measures recovers substantial reference signal in several analyses despite only moderate prediction of individual clinical measurements. Among individual measures, 90th-percentile walking speed consistently ranks near the top. These applications illustrate how signal recovery can distinguish candidates that preserve the reference's association with clinically relevant outcomes from those favored by conventional prediction criteria.

\section{The Signal Recovery Coefficient}\label{sec:target}

\subsection{Definition and interpretation}\label{sec:definition}

We observe $Z_1,\dots,Z_n$, independent copies of $Z=(X,M,Y)$ drawn from an unknown distribution $P_0$. Here, $X\in\mathcal X\subseteq\mathbb R^p$ is the reference, $M\in\mathcal M\subseteq\mathbb R^q$ is the candidate, and $Y\in\mathbb R$ is the outcome, with $p$ and $q$ fixed. Let $\mathcal P$ denote the nonparametric model of all distributions of $Z$ under which $Y$ has finite variance, and suppose that $P_0\in\mathcal P$. For $P\in\mathcal P$, we write $E_P$ and $\operatorname{Var}_P$ for expectation and variance under $P$ and abbreviate $E_0:=E_{P_0}$ and $\operatorname{Var}_0:=\operatorname{Var}_{P_0}$. More generally, a subscript $0$ denotes evaluation at $P_0$. For an integrable function $f$ of $Z$, we write $Pf:=\int f\,dP$ and $\mathbb P_n f:=n^{-1}\sum_{i=1}^n f(Z_i)$. 

For $P\in\mathcal P$, let $\nu_P(x):=E_P(Y\mid X=x)$ denote the outcome-related signal carried by the reference, and let $\mu_P(m):=E_P\{\nu_P(X)\mid M=m\}$ denote the part of that signal representable as a function of the candidate. Both $\nu_P(X)$ and $\mu_P(M)$ are square-integrable since $Y$ has finite variance under $P$. We define
$$\Theta_X(P) := \operatorname{Var}_P\{\nu_P(X)\}, \qquad \Theta_{XM}(P) := \operatorname{Var}_P\{\mu_P(M)\},$$
and, for distributions satisfying $\Theta_X(P)>0$,
\begin{equation}\label{eq:components}
\Psi(P) := \frac{\Theta_{XM}(P)}{\Theta_X(P)}.
\end{equation}
The coefficient in \eqref{eq:theta-intro} is $\Psi$ evaluated at the data-generating distribution, $\theta:=\Psi(P_0)$, where the functions $\nu$ and $\mu$ in Section~\ref{sec:intro} correspond to $\nu_0$ and $\mu_0$. Iterated expectation gives $E_P\{\nu_P(X)\}=E_P\{\mu_P(M)\}=E_P(Y)$. Because an additive shift of $Y$ shifts both $\nu_P$ and $\mu_P$ by the same constant and leaves $\Psi(P)$ unchanged, we assume throughout that $E_P(Y) = 0$. Under this convention, $\Theta_X(P)=E_P\{\nu_P(X)^2\}$ and $\Theta_{XM}(P)=E_P\{\mu_P(M)^2\}$.

The interpretation of $\Psi$ rests on a projection. Because $\mu_P(M)$ is the conditional mean of $\nu_P(X)$ given $M$, it is the orthogonal projection in $L_2(P)$ of $\nu_P(X)$ onto the closed subspace of square-integrable functions of $M$, and the residual $\nu_P(X)-\mu_P(M)$ is orthogonal to every element of that subspace. It follows that
\begin{equation}\label{eq:recovery-error}
    E_P [\{\nu_P(X) - \mu_P(M)\}^2] = \Theta_X(P) - \Theta_{XM}(P) = \Theta_X(P)\{1-\Psi(P)\},
\end{equation}
so $1-\Psi(P)$ is the minimum mean squared error for approximating the reference signal by a function of $M$, normalized by the variance of the reference signal. The same projection gives the following properties.

\begin{proposition}[Properties of the signal recovery coefficient]\label{prop:properties}
Let $P\in\mathcal P$ satisfy $\Theta_X(P)>0$.
\begin{enumerate}
    \item[(i)] $\Psi(P)=\sup_f\operatorname{Corr}_P^2\{\nu_P(X),f(M)\}$, where the supremum is over measurable functions $f$ with $0<\operatorname{Var}_P\{f(M)\}<\infty$. If $\Psi(P)>0$, the supremum is attained at $f=\mu_P$.
    \item[(ii)] $0\leq\Psi(P)\leq1$. Moreover, $\Psi(P)=1$ if and only if $\nu_P(X)=\mu_P(M)$ $P$-almost surely, and $\Psi(P)=0$ if and only if $\mu_P(M)=0$ $P$-almost surely.
    \item[(iii)] $\Psi(P)$ is unchanged by measurable one-to-one transformations of $X$ or $M$ with measurable inverses and by affine transformations of $Y$ with nonzero slope.
\end{enumerate}
\end{proposition}

Part (i) characterizes $\Psi(P)$ as the maximal squared correlation between the reference signal and functions of the candidate. By part (ii), $\Psi(P)=0$ exactly when $\mu_P(M)=0$, a condition weaker than independence of $M$ and $X$: a candidate may be closely associated with $X$ and yet recover little of the signal when the association is concentrated where $\nu_P$ is flat, as for $M_B$ in Figure~\ref{fig:intro-targets}. By part (iii), candidates measured on different scales can be compared without rescaling, whereas a nonlinear transformation of $Y$, such as a logarithm or a dichotomization, may change $\nu_P$ and hence $\Psi(P)$. The outcome, including its scale, is therefore part of the definition of the target and should be specified in advance according to the clinical question that the reference is intended to address.

\paragraph*{Recovery beyond prespecified covariates}
In practice, the relevant question may concern only the outcome-related signal that the reference carries beyond covariates, such as age, sex, and education level. To assess recovery beyond covariates $C$, let $g_P(X,C):=E_P(Y\mid X,C)-E_P(Y\mid C)$ denote the outcome-related signal in $X$ beyond $C$. Its projection onto square-integrable functions of $(M,C)$ is $\mu_{P,C}(M,C):=E_P\{g_P(X,C)\mid M,C\}$, giving the covariate-adjusted coefficient
$$\Psi_C(P):=\frac{E_P\{\mu_{P,C}(M,C)^2\}}{E_P\{g_P(X,C)^2\}}.$$
Because $E_P\{g_P(X,C)\mid C\}=0$, functions of $C$ alone recover none of this signal, so $\Psi_C$ credits $M$ only for what it adds to $C$. Its numerator and denominator are those of $\Psi(P)$ with reference $(X,C)$ and candidate $(M,C)$, each reduced by $\operatorname{Var}_P\{E_P(Y\mid C)\}$, which is $\Theta_X(P)$ with $C$ as the reference; in particular, the denominator $\operatorname{Var}_P\{E_P(Y\mid X,C)\}-\operatorname{Var}_P\{E_P(Y\mid C)\}$ is the numerator of the variable importance measure of \citet{Williamson2021} for $X$ given $C$. These expressions allow the estimation and inference procedures developed below to be extended to $\Psi_C$. To keep the exposition focused, we develop the methods for $\Psi$ in the main text and present the corresponding estimators for $\Psi_C$, together with their asymptotic properties (Proposition~\ref{prop:supp-covariates}), in Section~\ref{sec:supp-covariates} of the supplementary material. An application is given in Section~\ref{sec:supp-adni}.

\paragraph*{Relation to nonparametric ANOVA}
A related approach to evaluating $M$ as a replacement for $X$ is to quantify the predictive information lost when $X$ is omitted from a regression of $Y$ on $(X,M)$. A nonparametric analysis of variance (ANOVA) measures this loss through $\Delta_{X\mid M}(P):=E_P[\{E_P(Y\mid X,M)-E_P(Y\mid M)\}^2]$, a population analogue of the leave-one-covariate-out importance of $X$ \citep{lei2018}. For $W\in\{X,M,(X,M)\}$, let $R^2_P(Y\mid W):=\operatorname{Var}_P\{E_P(Y\mid W)\}/\operatorname{Var}_P(Y)$ denote the population coefficient of determination. The standardized increment $\Delta_{X\mid M}(P)/\operatorname{Var}_P(Y)=R^2_P(Y\mid X,M)-R^2_P(Y\mid M)$ is the variable importance measure of \citet{Williamson2021,Williamson2023}. Signal recovery applies a similar comparison to the reference signal $\nu_P(X)$ rather than to $Y$. Since $E_P\{\nu_P(X)\mid X,M\}=\nu_P(X)$, the variation lost when $X$ is omitted is $E_P[\{\nu_P(X)-\mu_P(M)\}^2]$. By \eqref{eq:recovery-error}, this quantity divided by $\Theta_X(P)$ equals $1-\Psi(P)$. Equivalently, $\Psi(P)$ is the coefficient of determination for regressing $\nu_P(X)$ on $M$.

For $Y$, the outcome-prediction criterion $R^2_P(Y\mid M)$ and the standardized ANOVA increment sum to $R^2_P(Y\mid X,M)$, which may depend on the candidate. Their relationship to signal recovery is particularly simple when
\begin{equation}\label{eq:no-extra-info}
    E_P(Y\mid X,M)=E_P(Y\mid X) \quad P\text{-almost surely}.
\end{equation}
Under this condition, $M$ provides no additional information about the conditional mean of $Y$ given $X$, and $E_P(Y\mid M)=\mu_P(M)$. It follows that $R^2_P(Y\mid M) =R^2_P(Y\mid X)\Psi(P)$ and $R^2_P(Y\mid X,M)-R^2_P(Y\mid M) =R^2_P(Y\mid X)\{1-\Psi(P)\}$. For a fixed reference and outcome, outcome prediction then increases with signal recovery, whereas the ANOVA increment decreases with it. Both quantities are scaled by $R^2_P(Y\mid X)$, so a small increment can reflect a weak reference signal rather than high recovery. When \eqref{eq:no-extra-info} does not hold, the two criteria can reflect information about $Y$ beyond the reference signal and need not rank candidates according to $\Psi(P)$.

The ANOVA null $\Delta_{X\mid M}(P)=0$ states that $X$ provides no additional conditional-mean information about $Y$ given $M$. Under \eqref{eq:no-extra-info}, this null is equivalent to complete recovery, $\Psi(P)=1$. A candidate may recover most of the reference signal without satisfying this null, while failure to reject it does not establish adequate recovery. When the goal is to assess the degree of recovery, an interval estimate of $\theta$ or a noninferiority test of $H_0:\theta\leq\theta_0$, where $\theta_0$ is a prespecified minimum acceptable recovery level, is more informative. The zero-recovery test in Section~\ref{sec:br} concerns the opposite boundary, $\theta=0$.

\paragraph*{Relation to measurement error models}
In measurement error models, an error-prone measurement $M$ of $X$ is called a surrogate when $Y$ and $M$ are conditionally independent given $X$, that is, when $M$ carries no information about $Y$ beyond what $X$ provides; the measurement error is then said to be nondifferential \citep{carroll2006,keogh2020}. Internal validation studies, in which $(Y,X,M)$ are observed jointly on a subsample, are used to correct estimates of the regression of $Y$ on $X$ in a main study where only $M$ is measured. Such corrections typically assume that the error is nondifferential and that $M$ and $X$ are related through a measurement error model, such as the classical additive model $M=X+U$ with $U$ independent of $X$ \citep{rosner1989}. Nondifferential error implies \eqref{eq:no-extra-info}, its conditional-mean counterpart, so $\Psi(P)=R^2_P(Y\mid M)/R^2_P(Y\mid X)$ for any surrogate. For scalar $X$ and linear $\nu_P$, $\Psi(P)=\operatorname{Var}_P\{E_P(X\mid M)\}/\operatorname{Var}_P(X)$, whether or not $M$ is a surrogate. When $E_P(X\mid M)$ is linear, this equals the squared validity coefficient used in dietary validation studies \citep{kaaks1997}, which reduces to the reliability ratio $\operatorname{Var}_P(X)/\operatorname{Var}_P(M)$ under the additive model \citep{carroll2006}. Signal recovery requires neither of these assumptions: $M$ need not be an error-prone version of $X$, as when it is obtained from a different modality, such as a blood biomarker in place of PET imaging, and it may carry information about $Y$ beyond $X$.

\paragraph*{Relation to surrogate endpoints}
In clinical trials, the term surrogate refers instead to an endpoint that replaces the clinical outcome. Surrogate endpoint evaluation asks whether treatment effects on the surrogate permit valid inference about treatment effects on the outcome \citep{prentice1989}. More recent work has developed model-agnostic surrogacy measures and flexible estimators \citep[e.g.,][]{wang2020}; \citet{Elliott2023} reviews this literature. Signal recovery shares the aim of assessing a measurement as a substitute, but the candidate replaces the reference, not the outcome. The coefficient is a functional of the joint distribution of $(X,M,Y)$ alone and involves no treatment contrast.

\subsection{Pathwise differentiability and efficient influence functions}\label{sec:eif}

The signal recovery coefficient is defined as a functional of the joint distribution of $(X,M,Y)$, without parametric models for the regressions involved, and we study its estimation in the nonparametric model $\mathcal P$. We begin by showing that $\Psi$ is pathwise differentiable at $P_0$ relative to $\mathcal P$, that is, that there exists a mean-zero, square-integrable function $\varphi_0$ such that $\left.\frac{d}{d\epsilon}\Psi(P_\epsilon)\right|_{\epsilon=0}=E_0\{\varphi_0(Z)s(Z)\}$ for every regular parametric submodel $\{P_\epsilon:|\epsilon|<\delta\}\subset\mathcal P$ through $P_0$ with score $s$. Standard semiparametric efficiency theory then implies that, in the nonparametric model, $\varphi_0$ is unique and is the efficient influence function (EIF) of $\Psi$, and that its variance, the efficiency bound, is a lower bound on the asymptotic variance of regular estimators of $\theta=\Psi(P_0)$, as discussed by \citet{bickel1993}.

Because $\Psi=\Theta_{XM}/\Theta_X$, we establish pathwise differentiability of the numerator and denominator and obtain the EIF of $\Psi$ by the chain rule. We write $\theta_X:=\Theta_X(P_0)$ and $\theta_{XM}:=\Theta_{XM}(P_0)$, so that $\theta=\theta_{XM}/\theta_X$. The denominator $\Theta_X$ involves only $\nu_P$, and its EIF follows from the results of \citet{Williamson2021} on variable importance. The numerator $\Theta_{XM}$ depends on $\mu_P$, which is itself a conditional expectation of $\nu_P(X)$. The nonlinear recursive orthogonalization method of \citet[Theorem~C.1]{Chernozhukov2026} applies to this functional, with Riesz representers $2\mu_P(M)$ and $2E_P\{\mu_P(M)\mid X\}$ corresponding to $\mu_P$ and $\nu_P$, respectively. The following lemma identifies the resulting EIFs.

\begin{lemma}[Efficient influence functions of $\Theta_X$, $\Theta_{XM}$, and $\Psi$]\label{lem:eif}
Let $P\in\mathcal P$ satisfy $E_P(Y)=0$ and $E_P(Y^4)<\infty$, and define
$\eta_P(x):=E_P\{\mu_P(M)\mid X=x\}$. For $z=(x,m,y)$, the functionals $\Theta_X$ and $\Theta_{XM}$ are pathwise differentiable at $P$ relative to $\mathcal P$, with EIFs
\begin{align*}
    \varphi_{X,P}(z) &:= \nu_P(x)^2 + 2\nu_P(x)\{y-\nu_P(x)\} - \Theta_X(P), \\
    \varphi_{XM,P}(z) &:= \mu_P(m)^2 + 2\mu_P(m)\{\nu_P(x) - \mu_P(m)\} + 2\eta_P(x)\{y-\nu_P(x)\} - \Theta_{XM}(P).
\end{align*}
Consequently, if $\Theta_X(P)>0$, then $\Psi$ is pathwise differentiable at $P$ relative to $\mathcal P$, with EIF
\begin{equation}\label{eq:eif-theta}
    \varphi_P(z) := \frac{\varphi_{XM,P}(z) - \Psi(P)\varphi_{X,P}(z)}{\Theta_X(P)}.
\end{equation}
\end{lemma}
The variance $\sigma^2:=\operatorname{Var}_0 \{\varphi_0(Z)\}$ is the nonparametric efficiency bound for $\theta$.

\begin{remark}[Degeneracy at zero and complete recovery] \label{rem:degenerate}
    If $\theta=0$, then $\mu_0(M)=0$ and $\eta_0(X)=0$ almost surely, so $\varphi_{XM,0}=\varphi_0=0$. If $\theta=1$, then $\mu_0(M)=\nu_0(X)$ and $\eta_0(X)=\nu_0(X)$ almost surely, so $\varphi_{XM,0}=\varphi_{X,0}$ and again $\varphi_0=0$. In either case, $\sigma^2=0$, and Wald intervals and tests based on the first-order approximation need not have correct coverage or type I error. We address testing $\theta=0$ in Section~\ref{sec:br}.
\end{remark}

We next characterize the remainders in the von Mises expansions of $\Theta_X$ and $\Theta_{XM}$. For any functions $f$ and $g$ of $X$, we write $\langle f,g\rangle_X:=E_0\{f(X)g(X)\}$ and $\|f\|_X^2:=\langle f,f\rangle_X$, with analogous notation for functions of $M$. For $P$ satisfying the conditions of Lemma~\ref{lem:eif} and such that $\nu_P$, $\mu_P$, and $\eta_P$ are square-integrable under $P_0$,
\begin{equation}\label{eq:vm}
    \Theta_r(P)-\theta_r =-E_0\{\varphi_{r,P}(Z)\}+R_r(P,P_0), \qquad r\in\{X,XM\},
\end{equation}
where $R_X(P,P_0):=-\|\nu_P-\nu_0\|_X^2$ and $R_{XM}(P,P_0):=-\|\mu_P-\mu_0\|_M^2-2\langle\nu_P-\nu_0,u_P\rangle_X$, with $u_P(x):=\eta_P(x)-E_0\{\mu_P(M)\mid X=x\}$. The same formulas for the remainders hold when $\nu_P$, $\mu_P$, and $\eta_P$ are replaced by arbitrary square-integrable functions of the same arguments, even if they do not arise from a common distribution $P$. While $R_X(P,P_0)$ involves only the squared error in $\nu_P$, $R_{XM}(P,P_0)$ contains an inner product involving $\nu_P-\nu_0$ and $u_P$, where $u_P$ is the difference between $\eta_P$ and $E_0\{\mu_P(M)\mid X\}$. This term requires additional control when the regression functions are estimated successively using fitted values as responses.

\section{Estimation and Inference}\label{sec:estimation}

We use the EIFs in Lemma~\ref{lem:eif} to construct estimators of the signal recovery coefficient and study their asymptotic properties. In Section~\ref{sec:ur}, we develop an estimator of $\theta$ based on successive regressions for $\nu_0$, $\mu_0$, and $\eta_0$. We construct the estimator using three-way cross-fitting, alternating between the two training folds across successive regression stages. Section~\ref{sec:br} then considers the projection of $\mu_0$ onto a prespecified finite-dimensional space of functions of $M$. The corresponding coefficient can be estimated using regressions with observed responses; it never exceeds $\theta$ and equals $\theta$ when $\mu_0$ belongs to the space. This basis-restricted approach further provides a test of zero recovery, addressing the degeneracy of conventional Wald inference for $\theta$ under the null.

\subsection{Unrestricted estimation and inference}\label{sec:ur}

A natural approach to estimating $\theta_X$ and $\theta_{XM}$ is to substitute estimated conditional means into their definitions. We first estimate $\nu_0$ by regressing $Y$ on $X$, and then estimate $\mu_0$ by regressing the fitted values $\hat\nu(X)$ on $M$. This gives the plug-in estimators
\begin{equation}\label{eq:naive}
    \hat\theta_X^{\mathrm{naive}}:=\mathbb P_n\{\hat\nu(X)^2\},\qquad
    \hat\theta_{XM}^{\mathrm{naive}}:=\mathbb P_n\{\hat\mu(M)^2\}.
\end{equation}
Although straightforward to compute, these estimators can inherit bias from the estimated regression functions that is not negligible at the $n^{-1/2}$ scale. We therefore consider the one-step correction based on the EIFs in Lemma~\ref{lem:eif} \citep{vanderlaan2011,kennedy2024}. For $\theta_{XM}$, this correction involves $\eta_0(x)=E_0\{\mu_0(M)\mid X=x\}$, which we estimate by regressing $\hat\mu(M)$ on $X$. For $r\in\{X,XM\}$, let $\hat\varphi_r$ denote the EIF in Lemma~\ref{lem:eif} with the regression functions replaced by their estimates and $\Theta_r(P)$ replaced by $\hat\theta_r^{\mathrm{naive}}$. The one-step estimate of $\theta_r$ is then $\hat\theta_r^{\mathrm{naive}}+\mathbb P_n\hat\varphi_r$. Here, the subsequent regressions for $\mu_0$ and $\eta_0$ use fitted values from the preceding stages as responses.

Estimating the regression functions using machine learning methods can make it difficult to show that the empirical fluctuations induced by the fitted regression functions are $o_p(n^{-1/2})$ when the same observations are used for fitting and evaluation. Rather than impose a Donsker condition on the estimated functions, we reserve one fold for evaluation, as in cross-fitting \citep{chernozhukov2018,kennedy2024}. The successive regressions require an additional separation between fitting stages. We therefore alternate the two remaining folds so that each regression with an estimated response uses fitted values obtained from a regression fitted on the other fold. We refer to this arrangement as three-way cross-fitting. A related sample-splitting procedure for regression on an estimated response has been studied by \citet{fisher2023}. For the squared terms in the estimating equations, we use products of estimates from the two fitting sequences, motivated by double cross-fit estimators in which nuisance functions are fitted on separate samples \citep{Newey2018,mcclean2026}.

\begin{figure}
    \centering
    \includegraphics[width=1\linewidth]{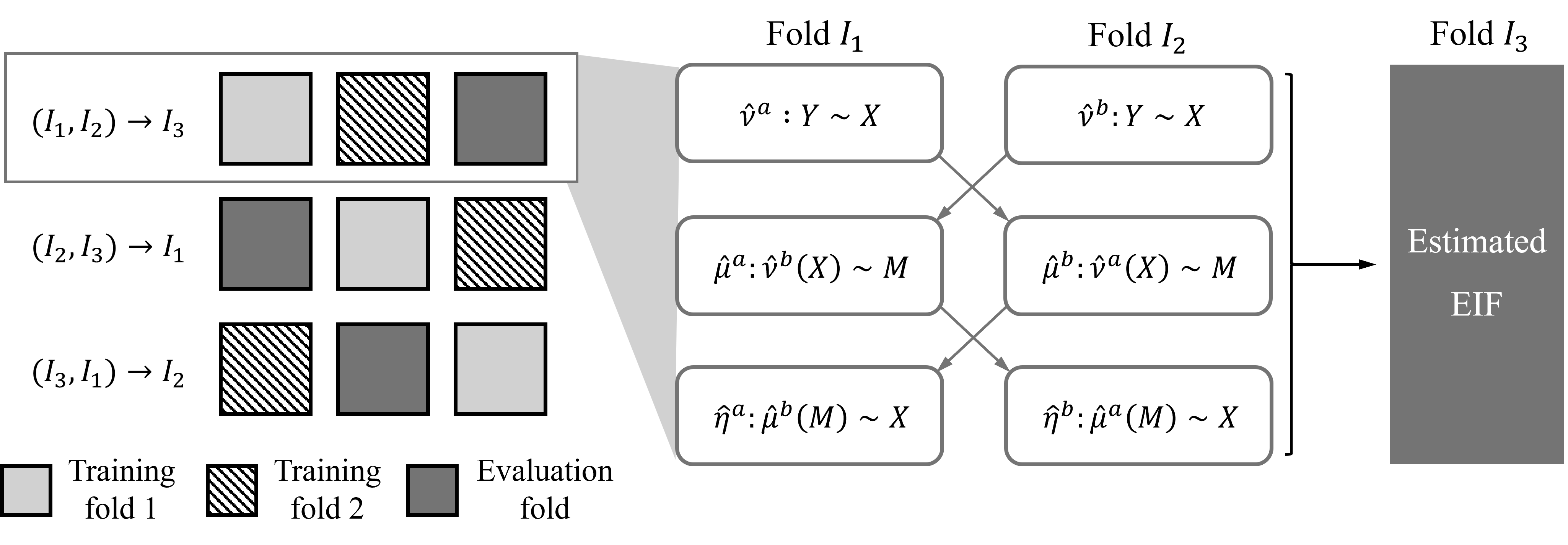}
    \caption{\footnotesize Three-way cross-fitting for the unrestricted estimator. Left, the three assignments of training folds (light gray and hatched) and the evaluation fold (dark gray). Right, the two fitting sequences for evaluation fold $I_3$: $I_1\to I_2\to I_1$ and $I_2\to I_1\to I_2$. In each sequence, the fitted values from one regression are used as responses for the next regression on the other fold. All six regression estimates are evaluated on $I_3$ to form the summands in \eqref{eq:ur-estimator-X} and \eqref{eq:ur-estimator-XM}.}
    \label{fig:threeway}
\end{figure}

Specifically, we partition the observations into three folds $I_1$, $I_2$, and $I_3$. For each evaluation fold $I_k$, let $\{a,b\}=\{1,2,3\}\setminus\{k\}$ denote the two training folds. Starting on $I_a$, we fit $\hat\nu^a$ by regressing $Y$ on $X$, then fit $\hat\mu^b$ by regressing $\hat\nu^a(X)$ on $M$ using $I_b$, and finally fit $\hat\eta^a$ by regressing $\hat\mu^b(M)$ on $X$ using $I_a$. Reversing the roles of $a$ and $b$ gives $\hat\nu^b$, $\hat\mu^a$, and $\hat\eta^b$. The superscript identifies the fold on which a regression is fitted; $\hat\mu^j$ and $\hat\eta^j$ also depend on the other training fold through their estimated responses. All fitted functions are evaluated on $I_k$, and the procedure is repeated with each fold serving as the evaluation fold. Figure~\ref{fig:threeway} illustrates the construction.

For a function $f$ of $Z$, let $\mathbb P_{n,k}f:=|I_k|^{-1}\sum_{i\in I_k}f(Z_i)$ denote its empirical mean over $I_k$. For each $k$, write $\bar\nu=(\hat\nu^a+\hat\nu^b)/2$, $\bar\mu=(\hat\mu^a+\hat\mu^b)/2$, and $\bar\eta=(\hat\eta^a+\hat\eta^b)/2$. We construct the estimators using the EIFs in Lemma~\ref{lem:eif}, replacing the regression functions by these averages and the squared terms $\bar\nu(X)^2$ and $\bar\mu(M)^2$ by $\hat\nu^a(X)\hat\nu^b(X)$ and $\hat\mu^a(M)\hat\mu^b(M)$, respectively. This gives
\begin{align}
    \hat\theta_X &:= \sum_{k=1}^3 \frac{|I_k|}{n}\,\mathbb P_{n,k}\left[2\bar\nu(X)Y-\hat\nu^a(X)\hat\nu^b(X)\right], \label{eq:ur-estimator-X}\\
    \hat\theta_{XM}^{\mathrm{UR}} &:= \sum_{k=1}^3 \frac{|I_k|}{n}\,\mathbb P_{n,k}\left[2\bar\nu(X)\bar\mu(M)-\hat\mu^a(M)\hat\mu^b(M)+2\bar\eta(X)\{Y-\bar\nu(X)\}\right], \label{eq:ur-estimator-XM}\\
    \hat\theta^{\mathrm{UR}} &:= \frac{\hat\theta_{XM}^{\mathrm{UR}}}{\hat\theta_X}. \label{eq:ur-estimator}
\end{align}
At the true regression functions, the bracketed terms in \eqref{eq:ur-estimator-X} and \eqref{eq:ur-estimator-XM} have expectations $\theta_X$ and $\theta_{XM}$, respectively. We refer to $\hat\theta^{\mathrm{UR}}$ as the unrestricted (UR) estimator. We note that the indices $a$ and $b$, and the fitted functions and their averages, depend on the evaluation fold $k$.

We next examine the conditions under which $\hat\theta^{\mathrm{UR}}$ is asymptotically efficient. For each evaluation fold $I_k$ and $r\in\{X,XM\}$, let $\hat f_r^{(k)}$ denote the summand in \eqref{eq:ur-estimator-X} or \eqref{eq:ur-estimator-XM}, viewed as a function of $Z$ with the fitted regressions held fixed. We decompose the estimation error on each fold as
\begin{equation}\label{eq:ur-decomposition}
    \mathbb P_{n,k}\hat f_r^{(k)}-\theta_r =(\mathbb P_{n,k} - P_0)\varphi_{r,0} +(\mathbb P_{n,k}-P_0)\{\hat f_r^{(k)}-\varphi_{r,0}-\theta_r\}+R_{r,n}^{(k),\mathrm{UR}},
\end{equation}
where $R_{r,n}^{(k),\mathrm{UR}}:=P_0\hat f_r^{(k)}-\theta_r$. The first term is the centered empirical mean of the EIF $\varphi_{r,0}$ and determines the first-order sampling variation when the other terms are negligible. The second term is an empirical-process term. To characterize the remainders, define $\delta_\nu^j:=\hat\nu^j-\nu_0$ and $\delta_\mu^j:=\hat\mu^j-\mu_0$ for $j\in\{a,b\}$, $\bar\delta_\nu:=(\delta_\nu^a+\delta_\nu^b)/2$, and $\bar u_\eta(x):=\bar\eta(x)-E_0\{\bar\mu(M)\mid X=x\}$. Direct calculation gives
\begin{equation}\label{eq:ur-remainder}
    R_{X,n}^{(k),\mathrm{UR}} = -\langle\delta_\nu^a,\delta_\nu^b\rangle_X, \qquad R_{XM,n}^{(k),\mathrm{UR}} = -\langle\delta_\mu^a,\delta_\mu^b\rangle_M-2\langle\bar\delta_\nu,\bar u_\eta\rangle_X.
\end{equation}
Compared with the remainders in Section~\ref{sec:eif}, the squared errors in $\nu$ and $\mu$ are replaced by inner products of errors from the two fitting sequences.

We impose the following sufficient conditions for asymptotic linearity of $\hat{\theta}^{\mathrm{UR}}$.
\begin{enumerate}
    \item[(A1)] $\|\hat f_r^{(k)}-\varphi_{r,0}-\theta_r\|_{L_2(P_0)}\overset{p}{\to}0$ for $k=1,2,3$ and $r\in\{X,XM\}$.
    \item[(A2)] $|\langle\delta_\nu^a,\delta_\nu^b\rangle_X|+|\langle\delta_\mu^a,\delta_\mu^b\rangle_M|+|\langle\bar\delta_\nu,\bar u_\eta\rangle_X|=o_p(n^{-1/2})$ for $k=1,2,3$.
\end{enumerate}
Since $\hat f_r^{(k)}$ is constructed without using observations in $I_k$, the $L_2(P_0)$ convergence in (A1) suffices to make the empirical-process term in \eqref{eq:ur-decomposition} $o_p(n^{-1/2})$, without imposing a Donsker condition on the fitted estimating functions. Condition (A2) makes the remainders in \eqref{eq:ur-remainder} $o_p(n^{-1/2})$.

\begin{theorem}[Asymptotic linearity of the unrestricted estimator]\label{thm:ur}
    Suppose (A1)--(A2) hold, $E_0(Y^4)<\infty$, and $\theta_X>0$. Then $\hat\theta^{\mathrm{UR}}-\theta=\mathbb P_n\varphi_0+o_p(n^{-1/2})$ and $\sqrt n(\hat\theta^{\mathrm{UR}}-\theta)\overset{d}{\to}N(0,\sigma^2)$, where $\sigma^2:=\operatorname{Var}_0\{\varphi_0(Z)\}$.
\end{theorem}
Since $\varphi_0$ is the EIF of $\Psi$, $\hat\theta^{\mathrm{UR}}$ attains the nonparametric efficiency bound under these conditions.

For interval estimation, we estimate the asymptotic variance $\sigma^2$ using the fitted functions evaluated on each held-out fold. For $i\in I_k$, let $\hat\varphi_{X,i}^{\mathrm{UR}} := \hat f_X^{(k)}(Z_i) - \hat\theta_X$. By \eqref{eq:eif-theta} and the definition of $\hat\theta^{\mathrm{UR}}$, the estimated influence function
can be written as
\begin{equation}\label{eq:ur-if-est}
    \hat\varphi_i^{\mathrm{UR}} := \frac{ \hat f_{XM}^{(k)}(Z_i) - \hat\theta^{\mathrm{UR}}\hat f_X^{(k)}(Z_i)}{\hat\theta_X}, \qquad \hat\sigma_{\mathrm{UR}}^2 := \frac1n\sum_{i=1}^n(\hat\varphi_i^{\mathrm{UR}})^2.
\end{equation}

\begin{corollary}[Wald inference for the unrestricted estimator] \label{cor:ur-inference}
    Under the conditions of Theorem~\ref{thm:ur}, $\hat\sigma_{\mathrm{UR}}^2\overset{p}{\to}\sigma^2$. If $\sigma^2>0$, then, for any $\alpha\in(0,1)$, the interval
    $\hat\theta^{\mathrm{UR}} \pm z_{1-\alpha/2}\hat\sigma_{\mathrm{UR}}/\sqrt n$ has asymptotic coverage $1-\alpha$, where $z_{1-\alpha/2}$ is the $(1-\alpha/2)$ quantile of the standard normal distribution.
\end{corollary}

The benefit of three-way cross-fitting is most apparent in the first stage, where $\hat\nu^a$ and $\hat\nu^b$ are independent. Let $b_\nu^j(x):=E\{\hat\nu^j(x)\}-\nu_0(x)$ denote the bias of $\hat\nu^j$, with the expectation taken over the observations used for fitting. Independence gives $E\langle\delta_\nu^a,\delta_\nu^b\rangle_X=\langle b_\nu^a,b_\nu^b\rangle_X$, whereas $E\|\delta_\nu^j\|_X^2$ includes both squared bias and integrated estimation variance. Thus, the expectation of the crossed product does not contain the integrated variance, although its stochastic variation must still be controlled. Related results for double cross-fit estimators show that, under suitable conditions, independent fitting can permit efficient inference even when nuisance estimators converge more slowly than $n^{-1/4}$ \citep{Newey2018,mcclean2026}.

The same independence argument does not apply to the subsequent regressions. Both $\hat\mu^a$ and $\hat\mu^b$ depend on the two training folds through their estimated responses, and the remainder involving $\bar u_\eta$ contains errors from successive regression stages. In the supplementary material, we analyze these terms for ordinary least squares (OLS) series regression under conditions on the regression spaces and conditional expectation operators. The resulting expansion identifies contributions from approximation error and covariance between estimation errors at different stages. In one example, the UR estimator attains the nonparametric efficiency bound even though $\|\hat\nu^j-\nu_0\|_X\asymp_p n^{-1/5}$, slower than the $o_p(n^{-1/4})$ rate sufficient to make a squared-error remainder negligible. In another, covariance between errors from successive stages prevents an efficient root-$n$ expansion. These results show that three-way cross-fitting can permit efficient inference with relatively slow first-stage convergence, provided that the approximation and cross-stage covariance terms are sufficiently controlled.

\subsection{Basis-restricted estimation and inference}\label{sec:br}

The unrestricted estimator requires successive regressions with estimated responses: $\hat\nu(X)$ is used to estimate $\mu_0$, and the resulting $\hat\mu(M)$ is used to estimate $\eta_0$. As the preceding analysis shows, dependence among the estimation errors from these regressions can make the remainder conditions difficult to check. To avoid this, we develop a basis-restricted estimator of the signal recovery attainable within a prespecified finite-dimensional space of functions of $M$. This coefficient is defined through the projection of $\mu_0$ onto that space and can be estimated using regressions with observed responses.

Let $b(M)=(b_1(M),\ldots,b_d(M))^\top$ be a vector of basis functions, let $\phi(M):=b(M)-E_0\{b(M)\}$, and write $V:=\operatorname{span}\{\phi_1,\ldots,\phi_d\}$. Let $\Pi_V$ denote the orthogonal projection onto $V$ in $L_2(P_0)$, and define $\gamma_0:=E_0\{\nu_0(X)\phi(M)\}$ and $\Sigma_0:=E_0\{\phi(M)\phi(M)^\top\}$. Throughout this subsection, we take $d$ to be fixed and assume that $E_0\{\|b(M)\|_2^4\}<\infty$ and that $\Sigma_0$ is nonsingular. Since $\gamma_0=E_0\{\mu_0(M)\phi(M)\}$, the projection of $\mu_0$ onto $V$ is $\Pi_V\mu_0(M)=\gamma_0^\top\Sigma_0^{-1}\phi(M)$. Then, the projected signal recovery coefficient is defined as
$$ \theta_V:=\frac{\theta_{XV}}{\theta_X}, \qquad\theta_{XV}:=\gamma_0^\top\Sigma_0^{-1}\gamma_0.$$
The following proposition describes the relation between $\theta_V$ and the signal recovery coefficient $\theta$ in \eqref{eq:theta-intro}.

\begin{proposition}[Properties of the projected coefficient]\label{prop:br-projection}
    Suppose $\theta_X>0$.
    \begin{enumerate}
        \item[(i)] The coefficient $\theta_V$ is the maximal squared correlation between $\nu_0(X)$ and functions in $V$, $\theta_V=\sup_{f \in V, \operatorname{Var}_0\{f(M)\}>0}\operatorname{Corr}_0^2\{\nu_0(X),f(M)\}$.
        \item[(ii)] The difference between $\theta$ and $\theta_V$ satisfies
        \begin{equation}\label{eq:br-projection}
            \theta-\theta_V = \frac{\|\mu_0-\Pi_V\mu_0\|_M^2}{\theta_X}\geq0.
        \end{equation}
        Consequently, $0\leq\theta_V\leq\theta\leq1$, with $\theta_V=\theta$ if and only if $\mu_0\in V$.
        \item[(iii)] If $V_1\subseteq V_2$ are two spaces defined by centered basis functions satisfying the conditions above, then $\theta_{V_1}\leq\theta_{V_2}$.
    \end{enumerate}
\end{proposition}

The inequality in \eqref{eq:br-projection} has an important consequence for inference. Under conditions ensuring valid inference for $\theta_V$, a lower confidence bound for $\theta_V$ is also a lower confidence bound for $\theta$, even when $\mu_0\notin V$. A basis that omits part of $\mu_0$ may yield a conservative bound, whereas $\mu_0\in V$ allows inference for $\theta_V$ to apply directly to $\theta$.

Estimation of $\theta_{XV}$ reduces to estimating $\gamma_0$ and $\Sigma_0$. Since both moments depend on the unknown distribution
\(P_0\), we derive their EIFs before constructing an estimator. For a general $P\in\mathcal P$, let $\phi_P(M):=b(M)-E_P\{b(M)\}$ and define
\begin{equation}\label{eq:br-functional}
    \gamma_P:=E_P\{\nu_P(X)\phi_P(M)\},\quad \Sigma_P:=E_P\{\phi_P(M)\phi_P(M)^\top\},\quad \Theta_{XV}(P):=\gamma_P^\top\Sigma_P^{-1}\gamma_P,
\end{equation}
whenever $\Sigma_P$ is nonsingular. At $P_0$, these definitions agree with $\gamma_0$, $\Sigma_0$, and $\theta_{XV}$.

\begin{lemma}[Efficient influence functions of $\gamma$, $\Sigma$, and $\Theta_{XV}$]\label{lem:eif-br}
    Let $P\in\mathcal P$ satisfy $E_P(Y)=0$, $E_P(Y^4)<\infty$, and $E_P\{\|b(M)\|_2^4\}<\infty$, with $\Sigma_P$ nonsingular, and define $\alpha_P(x):=E_P\{\phi_P(M)\mid X=x\}$. For $z=(x,m,y)$, the EIFs of $\gamma$ and $\Sigma$ are
    \begin{equation}\label{eq:eif-gamma}
        \varphi_{\gamma,P}(z):=\nu_P(x)\phi_P(m)+\alpha_P(x)\{y-\nu_P(x)\}-\gamma_P,\qquad
        \varphi_{\Sigma,P}(z):=\phi_P(m)\phi_P(m)^\top-\Sigma_P.
    \end{equation}
    Consequently, $\Theta_{XV}$ has EIF
    \begin{equation}\label{eq:eif-xv}
        \varphi_{XV,P}(z):=2\gamma_P^\top\Sigma_P^{-1}\varphi_{\gamma,P}(z)
        -\gamma_P^\top\Sigma_P^{-1}\varphi_{\Sigma,P}(z)\Sigma_P^{-1}\gamma_P.
    \end{equation}
    If $\mu_P$ belongs to the span of the components of $\phi_P$, then $\varphi_{XV,P}=\varphi_{XM,P}$.
\end{lemma}

The function $\alpha_P$ in \eqref{eq:eif-gamma} is the Riesz representer, componentwise, of the linear functional $f\mapsto E_P\{f(X)\phi_P(M)\}$ \citep{newey1994,ChernozhukovNeweySingh2022a}. The EIF for $\gamma$, and hence that for \(\Theta_{XV}\), involves the regression functions $\nu_P$ and $\alpha_P$. At $P_0$, these can be estimated by regressing the observed responses $Y$ and $b(M)$ on $X$, respectively, with centering for the latter.

We estimate $\gamma_0$ by augmenting the plug-in moment with the residual term in \eqref{eq:eif-gamma}. For functions $\nu$ and $\alpha$ of $X$, let $h_\gamma(Z;\nu,\alpha) :=\nu(X)\phi(M)+\alpha(X)\{Y-\nu(X)\}$. For fixed $\nu$ and $\alpha$, iterated expectation gives
\begin{equation}\label{eq:br-moment-remainder}
    E_0\{h_\gamma(Z;\nu,\alpha)\}-\gamma_0 = -E_0\big[\{\alpha(X)-\alpha_0(X)\}\{\nu(X)-\nu_0(X)\}\big].
\end{equation}
The correction leaves a second-order remainder involving only the errors in estimating $\nu_0$ and $\alpha_0$. We use cross-fitting to estimate these moments. We partition the observations into $K$ folds $I_1,\ldots,I_K$, with $K$ fixed, and fit $\hat\nu^{(-k)}$ and $\hat\alpha^{(-k)}$ without using $I_k$. For $i\in I_k$, let $\hat h_i:=\hat\nu^{(-k)}(X_i)\phi(M_i) + \hat\alpha^{(-k)}(X_i)\{Y_i-\hat\nu^{(-k)}(X_i)\}$. The moment estimators are
\begin{equation}\label{eq:br-gamma-estimator}
    \hat\gamma:=\frac1n\sum_{i=1}^n\hat h_i,\qquad
    \hat\Sigma:=\mathbb P_n\{\phi(M)\phi(M)^\top\},\qquad
    \hat\beta:=\hat\Sigma^{-1}\hat\gamma.
\end{equation}
In practice, we replace $E_0\{b(M)\}$ in $\phi$ by its sample mean; the supplementary material justifies this centering.

A direct estimator of $\theta_{XV}$ is $\tilde\theta_{XV} := \hat\gamma^\top\hat\Sigma^{-1}\hat\gamma$. Unlike the unrestricted estimator, which averages fitted estimating expressions, this estimator substitutes estimated moments into the quadratic form $\gamma^\top\Sigma^{-1}\gamma$. Let $\beta_0 := \Sigma_0^{-1}\gamma_0$. The estimation error admits the exact decomposition
\begin{equation}\label{eq:br-identity}
\tilde\theta_{XV}-\theta_{XV} =2\beta_0^\top(\hat\gamma-\gamma_0) - \beta_0^\top(\hat\Sigma-\Sigma_0)\beta_0 + (\hat\gamma-\hat\Sigma\beta_0)^\top \hat\Sigma^{-1}(\hat\gamma-\hat\Sigma\beta_0).
\end{equation}
The first two terms correspond to the linearization of $\Theta_{XV}$ in \eqref{eq:eif-xv}. The last term is nonnegative and, when $\hat\gamma$ and $\hat\Sigma$ are root-$n$ consistent, is $O_p(n^{-1})$. Although negligible for first-order inference, this term can contribute to upward finite-sample bias in $\tilde\theta_{XV}$.

We therefore subtract an estimate of its leading expectation. Let $\xi_0 := \varphi_{\gamma,0}-\varphi_{\Sigma,0}\beta_0$ and $\Omega_\xi:=\operatorname{Var}_0\{\xi_0(Z)\}$. Under the conditions stated below, $\hat\gamma-\hat\Sigma\beta_0 = \mathbb P_n\xi_0+o_p(n^{-1/2})$. Because $E_0\{\xi_0(Z)\}=0$, the leading quadratic approximation has expectation $E_0\left\{(\mathbb P_n\xi_0)^\top\Sigma_0^{-1} (\mathbb P_n\xi_0)\right\} = n^{-1}\operatorname{tr}(\Sigma_0^{-1}\Omega_\xi)$. We estimate $\Omega_\xi$ by
$$\hat\xi_i:= \hat h_i-\phi(M_i)\phi(M_i)^\top\hat\beta, \qquad \hat\Omega_\xi := \frac1n\sum_{i=1}^n\hat\xi_i\hat\xi_i^\top.$$
Since $\hat\Sigma\hat\beta=\hat\gamma$, the vectors $\hat\xi_i$ have empirical mean zero, so $\hat\Omega_\xi$ is their empirical covariance matrix. We define the basis-restricted (BR) estimator by
\begin{align}
    \hat\theta_{XV}^{\mathrm{BR}}
    &:=\tilde\theta_{XV}
       -\frac1n\operatorname{tr}
       (\hat\Sigma^{-1}\hat\Omega_\xi),
    \label{eq:br-numerator-estimator}\\
    \hat\theta^{\mathrm{BR}}
    &:=\frac{\hat\theta_{XV}^{\mathrm{BR}}}{\hat\theta_X},
    \label{eq:br-estimator}
\end{align}
where $\hat\theta_X$ is the estimator in
\eqref{eq:ur-estimator-X}, or any estimator satisfying
$\hat\theta_X-\theta_X
=\mathbb P_n\varphi_{X,0}+o_p(n^{-1/2})$.
The trace correction is $O_p(n^{-1})$ under the conditions below and therefore does not change the first-order asymptotic distribution. It targets the quadratic contribution in \eqref{eq:br-identity} rather than all sources of finite-sample bias. Further details are given in the supplementary material.

To establish asymptotic linearity, write $h_0(Z):=h_\gamma(Z;\nu_0,\alpha_0)$ and $\hat h^{(-k)}(Z):=h_\gamma(Z;\hat\nu^{(-k)},\hat\alpha^{(-k)})$. We require the following conditions for each $k=1,\ldots,K$.
\begin{enumerate}
    \item[(B1)] $\|\hat h^{(-k)}-h_0\|_{L_2(P_0;\mathbb R^d)}\overset{p}{\to}0$.
    \item[(B2)] $\|\hat\nu^{(-k)}-\nu_0\|_X\,\|\hat\alpha_j^{(-k)}-\alpha_{0,j}\|_X=o_p(n^{-1/2})$ for $j=1,\ldots,d$.
\end{enumerate}
Condition (B1), together with the independence of each evaluation fold from the fitted regressions, controls the empirical-process term arising from the cross-fitted moment estimator $\hat\gamma$ in \eqref{eq:br-gamma-estimator}. By \eqref{eq:br-moment-remainder}, (B2) controls its remaining bias. These conditions give $\hat\gamma-\gamma_0=\mathbb P_n\varphi_{\gamma,0}+o_p(n^{-1/2})$. Because (B2) restricts the product of the two errors, neither regression is required to converge at $o_p(n^{-1/4})$ when the other converges sufficiently faster.

\begin{theorem}[Asymptotic linearity of the basis-restricted estimator]\label{thm:br}
    Suppose (B1)--(B2) hold, $E_0(Y^4)<\infty$, and $\theta_X>0$. Suppose also that $\hat\theta_X-\theta_X=\mathbb P_n\varphi_{X,0}+o_p(n^{-1/2})$. Then
    $$\hat\theta_{XV}^{\mathrm{BR}}-\theta_{XV} = \mathbb P_n\varphi_{XV,0}+o_p(n^{-1/2}),\qquad \hat\theta^{\mathrm{BR}}-\theta_V
        =\mathbb P_n\varphi_{V,0}+o_p(n^{-1/2}),$$
    where $\varphi_{V,0}(z):=(\varphi_{XV,0}(z)-\theta_V\varphi_{X,0}(z))/\theta_X$. Consequently, $\sqrt n(\hat\theta^{\mathrm{BR}}-\theta_V)\overset{d}{\to}N(0,\sigma_V^2)$, where $\sigma_V^2:=\operatorname{Var}_0\{\varphi_{V,0}(Z)\}$. If, in addition, $\mu_0\in V$, then $\theta_V=\theta$ and $\varphi_{V,0}=\varphi_0$, so $\hat\theta^{\mathrm{BR}}$ attains the nonparametric efficiency bound for $\theta$.
\end{theorem}

To construct Wald intervals for $\theta_V$ and lower confidence bounds for $\theta$, we estimate the asymptotic variance $\sigma_V^2$ using the following influence-function estimates. We define $\hat\varphi_{\gamma,i}:=\hat h_i-\hat\gamma$, $\hat\varphi_{\Sigma,i}:=\phi(M_i)\phi(M_i)^\top-\hat\Sigma$, and $\hat\varphi_{XV,i}:=2\hat\beta^\top\hat\varphi_{\gamma,i} -\hat\beta^\top\hat\varphi_{\Sigma,i}\hat\beta$. Let $\hat\varphi_{X,i}$ be a consistent estimate of $\varphi_{X,0}(Z_i)$ constructed from the estimator of $\theta_X$; when \eqref{eq:ur-estimator-X} is used, take $\hat\varphi_{X,i}=\hat\varphi_{X,i}^{\mathrm{UR}}$ from Section~\ref{sec:ur}. Set
\begin{equation}\label{eq:br-if-est}
    \hat\varphi_i^{\mathrm{BR}}
    :=\frac{\hat\varphi_{XV,i}-\hat\theta^{\mathrm{BR}}\hat\varphi_{X,i}}{\hat\theta_X},\qquad
    \hat\sigma_{\mathrm{BR}}^2:=\frac1n\sum_{i=1}^n(\hat\varphi_i^{\mathrm{BR}})^2.
\end{equation}

\begin{corollary}[Wald inference for the basis-restricted estimator]\label{cor:br-inference}
    Suppose the conditions of Theorem~\ref{thm:br} hold and $n^{-1}\sum_{i=1}^n\{\hat\varphi_{X,i}-\varphi_{X,0}(Z_i)\}^2=o_p(1)$. Then $\hat\sigma_{\mathrm{BR}}^2\overset{p}{\to}\sigma_V^2$. If $\sigma_V^2>0$, the interval $\hat\theta^{\mathrm{BR}}\pm z_{1-\alpha/2}\hat\sigma_{\mathrm{BR}}/\sqrt n$ has asymptotic coverage $1-\alpha$ for $\theta_V$. The lower endpoint of a one-sided interval, $L_{n,\alpha}:=\hat\theta^{\mathrm{BR}}-z_{1-\alpha}\hat\sigma_{\mathrm{BR}}/\sqrt n$, satisfies $\liminf_{n\to\infty}P_0(\theta\geq L_{n,\alpha})\geq1-\alpha$. When $\mu_0\in V$, the two-sided interval also has asymptotic coverage $1-\alpha$ for $\theta$.
\end{corollary}

Without assuming $\mu_0\in V$, the two-sided interval estimates $\theta_V$, not $\theta$. The inequality in \eqref{eq:br-projection} nevertheless makes $L_{n,\alpha}$ a lower confidence bound for $\theta$. A similar use of approximating functions to obtain lower confidence bounds appears in \citet{Zhang2022} and \citet{Wang2024}. The inequality concerns the population coefficients; it need not hold for the corresponding finite-sample estimates.

\paragraph*{Testing zero recovery}
Testing $H_0:\theta=0$ requires a different approach, because $\varphi_0$ vanishes under the null by Remark~\ref{rem:degenerate}. The projection in \eqref{eq:br-projection} provides a test without requiring that $\mu_0\in V$. Under $H_0$, $\mu_0=0$ almost surely, which implies $\gamma_0=0$; the converse need not hold when $V$ does not contain $\mu_0$. Thus, an asymptotically level-$\alpha$ test of $\gamma_0=0$ is also an asymptotically level-$\alpha$ test of $H_0$, even if $V$ does not contain $\mu_0$. Unlike the EIF of $\theta$, the EIF of $\gamma$ need not vanish under this null. We can therefore use the asymptotic normality of $\hat\gamma$, without an additional sample split or data perturbation of the type considered for related importance measures \citep{Williamson2023,Dai2024,chen2024zipper}. Let $\Omega_\gamma:=\operatorname{Var}_0\{\varphi_{\gamma,0}(Z)\}$ and $\hat\Omega_\gamma:=n^{-1}\sum_{i=1}^n(\hat h_i-\hat\gamma)(\hat h_i-\hat\gamma)^\top$. Consider the statistic
\begin{equation}\label{eq:zero-test}
    T_{\mathrm{zero}}:=n\hat\gamma^\top\hat\Omega_\gamma^{-1}\hat\gamma.
\end{equation}

\begin{corollary}[Test of zero recovery]\label{cor:zero-test}
    Suppose (B1)--(B2) hold, $E_0(Y^4)<\infty$, and $\theta_X>0$. If $\Omega_\gamma$ is nonsingular and $\hat\Omega_\gamma\overset{p}{\to}\Omega_\gamma$, then, under $H_0:\theta=0$, $T_{\mathrm{zero}}\overset{d}{\to}\chi_d^2$.
\end{corollary}

We reject $H_0$ at asymptotic level $\alpha$ when $T_{\mathrm{zero}}>\chi^2_{d,1-\alpha}$. The test has no asymptotic power beyond its nominal level against alternatives for which $\theta>0$ but $\gamma_0=0$. The choice of $V$ therefore affects which departures from zero recovery the test can detect.

\paragraph*{Choice of basis}
Including many basis functions may increase the variability of the estimates or make $\hat\Sigma$ poorly conditioned. The preceding results assume that $d$ is fixed and that $\Sigma_0$ is nonsingular. We recommend specifying the basis before examining the estimates and reporting the functions it contains. When $\mu_0\in V$ is not justified, estimates and two-sided confidence intervals from this procedure should be interpreted as referring to $\theta_V$; inference about $\theta$ can instead be based on the lower confidence bound above.

\section{Simulation Studies}\label{sec:simulation}

We examine the finite-sample performance of the UR and BR estimators. We generate a three-dimensional reference $X$, a candidate $M$ that measures the first two coordinates of $X$ with correlation $r$ and carries no information about the third, and an outcome $Y$ that depends on all three coordinates of $X$. We vary $r$ to obtain $\theta\in\{0.1,0.3,0.5,0.7\}$ and consider $200\leq n\leq5000$, with 500 Monte Carlo replications. We estimate the regression functions by local quadratic regression or kernel ridge regression and compare each estimator with a naive plug-in estimator that uses the same regression fits without any bias correction. In these experiments, the bias of the UR and BR estimators, scaled by $\sqrt n$, generally decreases toward zero as $n$ increases, whereas the scaled bias of the plug-in estimators remains away from zero at the largest sample sizes. We also examine the sensitivity of the UR and BR estimators to nuisance-regression methods in a 20-dimensional setting with irrelevant predictors and interactions, using OLS, a generalized additive model, XGBoost, and a multilayer perceptron. Complete designs and results are given in Section~\ref{sec:supp-simulation} of the supplementary material.

Additionally, we examine the type I error and power of the zero-recovery test in Corollary~\ref{cor:zero-test} in two settings, in which, under the null, $M$ is either independent of $(X,Y)$ or depends on both $X$ and $Y$ although $\mu_0(M)=0$. With $n\in\{1000,2000,5000\}$ and 10,000 Monte Carlo replications, the test controls the type I error in both settings, with rejection rates of 0.045--0.050 in the first and 0.041--0.051 in the second. Power increases with $n$ and $\theta$ and, for the same $\theta$, is lower in the second setting; at $n=5000$, the test rejects in more than 80\% of replications for $\theta\geq0.005$ in both settings.

\section{Applications}\label{sec:applications}
 
\begin{figure}[tb]
\centering
\includegraphics[width=\linewidth]{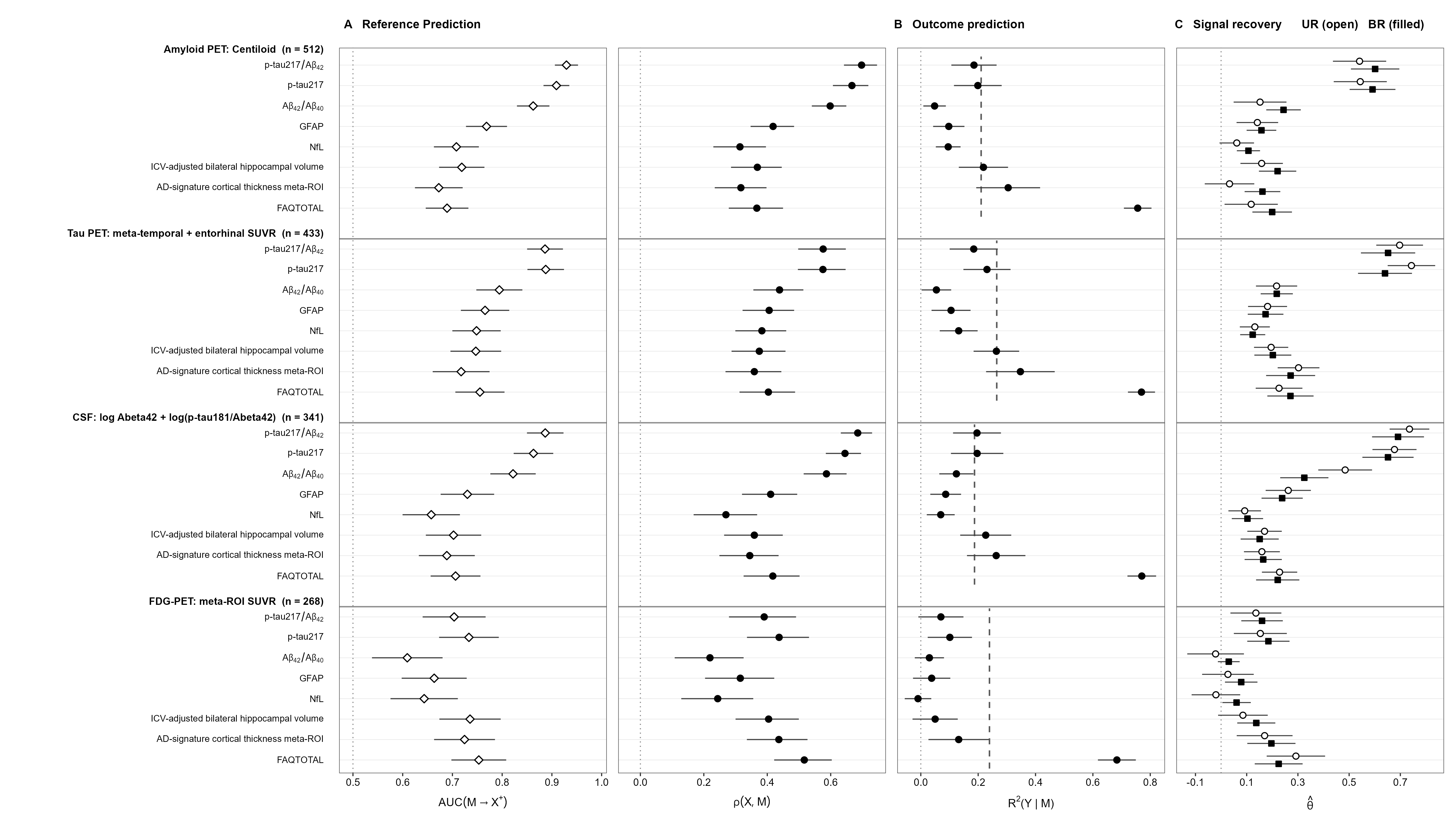}
\caption{\footnotesize Individual candidate comparisons in ADNI. From left to right, the figure shows AUC, Spearman correlation, cross-fitted $R^2(Y\mid M)$, and signal recovery $\theta$. Dashed vertical lines in the outcome-prediction panel mark $\hat R^2(Y\mid X)$. Open circles and filled squares denote UR and BR recovery estimates, and bars denote 95\% confidence intervals.}
\label{fig:adni-individual-candidates}
\end{figure}

\paragraph*{Alzheimer's disease}
Data used in the preparation of this article were obtained from the Alzheimer's Disease Neuroimaging Initiative (ADNI) database (\url{https://adni.loni.usc.edu/}). The ADNI was launched in 2003 as a public-private partnership, led by Principal Investigator Michael W. Weiner, MD. The primary goal of ADNI has been to test whether serial magnetic resonance imaging (MRI), positron emission tomography (PET), other biological markers, and clinical and neuropsychological assessment can be combined to measure the progression of mild cognitive impairment (MCI) and early Alzheimer's disease (AD). We take as $Y$ the Clinical Dementia Rating Sum of Boxes (CDR-SB), a measure of clinical severity in which higher scores indicate greater cognitive and functional impairment. We consider four biological reference panels for $X$: amyloid PET, tau PET, CSF biomarkers, and fluorodeoxyglucose PET (FDG-PET). The first three assess amyloid or tau pathology, whereas FDG-PET reflects neuronal dysfunction. The candidates $M$ are eight more accessible measurements: five plasma biomarkers, two MRI measurements, and the Functional Activities Questionnaire (FAQ). Figure~\ref{fig:adni-individual-candidates} compares the eight candidates by AUC and Spearman correlation for reference prediction, $R^2(Y\mid M)$ for outcome prediction, and the UR and BR estimates of $\theta$. For amyloid PET, tau PET, and CSF, signal recovery clearly separates plasma p-tau217 and p-tau217/A$\beta$42 from the other candidates under both estimators. This is consistent with clinical evidence that p-tau217-based blood tests most accurately identify amyloid and tau pathology among leading blood tests \citep{Schindler2024}, and with the 2025 U.S. Food and Drug Administration (FDA) clearance of a plasma p-tau217/A$\beta$42 ratio test to aid in detecting amyloid plaques \citep{FDA2025}. The other criteria do not single out these two measurements. Plasma A$\beta$42/A$\beta$40 ranks close to them by AUC and Spearman correlation for amyloid PET, and FAQ and the MRI measurements predict CDR-SB at least as well, yet all three recover substantially less, plausibly because MRI may reflect neurodegeneration arising from processes beyond amyloid and tau pathology \citep{jack2018} and FAQ shares functional content and informant reporting with CDR-SB. With FDG-PET as the reference, FAQ instead has the largest recovery estimates, so the candidate identified depends on the signal being recovered.

\begin{figure}[tb]
\centering
\includegraphics[width=\linewidth]{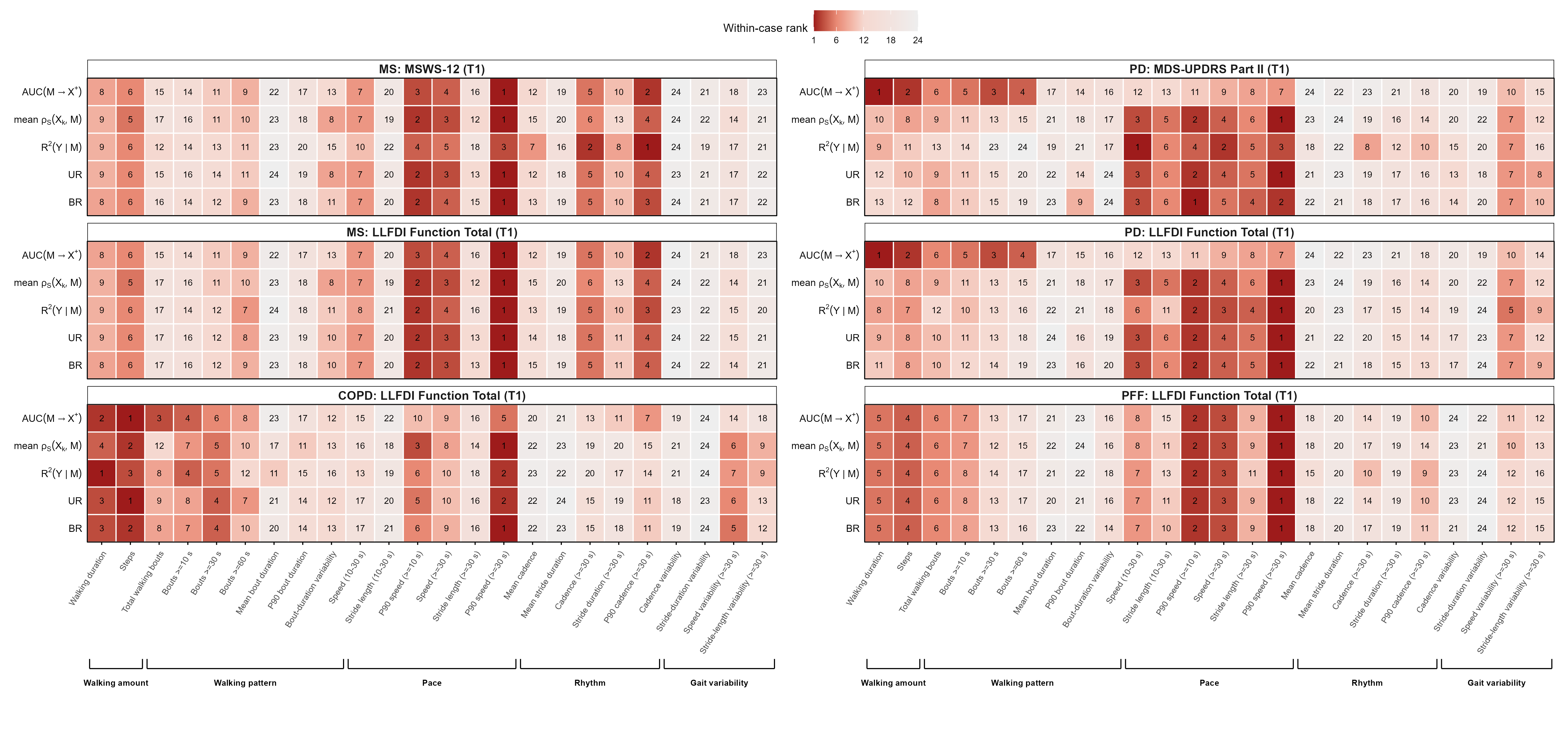}
\caption{\footnotesize Rankings of individual DMOs in the six Mobilise-D analyses. Columns are the 24 DMOs, grouped as walking amount, walking pattern, pace, rhythm, and gait variability. Within each panel, rows show AUC for the prespecified clinical anchor, the average absolute Spearman correlation with the five clinical reference measurements, $R^2(Y\mid M_j)$, and the UR and BR estimates of signal recovery. Ranks are assigned separately within each panel and row, with 1 indicating the largest point estimate and the darkest shading.}
\label{fig:mobilised-individual-dmo}
\end{figure}

\paragraph*{Mobility impairment}
We use baseline data from the multiple sclerosis (MS), Parkinson's disease (PD), chronic obstructive pulmonary disease (COPD), and proximal femoral fracture (PFF) cohorts of the Mobilise-D Clinical Validation Study \citep{mikolaizak2022,Becker2026}. We take as $Y$ a patient- or caregiver-reported measure of daily functioning: the Late-Life Function and Disability Instrument (LLFDI) Function Component in all four cohorts, the 12-item MS Walking Scale (MSWS-12) in MS, and MDS-UPDRS Part II, which covers motor experiences of daily living, in PD, giving six analyses. As $X$, we use five supervised clinic-based assessments of mobility capacity and physical function, including the six-minute walk distance and the Short Physical Performance Battery in every cohort. The candidates $M$ are 24 digital mobility outcomes (DMOs) derived from a wearable sensor during daily life. The DMO panel retains much of the clinical assessments' outcome-related signal in several analyses, most notably in PFF and COPD, although it predicts $Y$ less well than $X$ in all six analyses and predicts the individual reference measurements only moderately. Figure~\ref{fig:mobilised-individual-dmo} compares the rankings of the 24 individual DMOs within each analysis. Among these measures, signal recovery consistently singles out faster walking during sustained bouts: the 90th-percentile walking speed in bouts over 30 seconds ranks among the top two under both estimators in all six analyses and first in four, whereas outcome prediction ranks the corresponding cadence measure first in MS with MSWS-12, and AUC ranks walking duration and step count highest in PD with LLFDI.

Additional details of the two applications are provided in Sections~\ref{sec:supp-adni} and~\ref{sec:supp-mobilised} of the supplementary material.

\section{Discussion}\label{sec-conc}

We proposed the signal recovery coefficient to evaluate whether an accessible candidate can replace a reference measurement while preserving the reference's outcome-related role. The applications show that the coefficient can lead to conclusions that differ from those based on reference prediction or outcome prediction. Three considerations apply to its use. First, the coefficient is defined relative to a reference and an outcome, and both must be specified before the analysis. Second, the coefficient complements, and does not replace, existing evaluation criteria: reference prediction is appropriate for reproducing the reference, as in classifying a pathological state, and outcome prediction for predicting the outcome. Third, the two estimators suit different settings. The unrestricted estimator targets $\theta$ without a prespecified basis, whereas the basis-restricted estimator requires one but avoids regressions on estimated responses and provides a test of zero recovery.

Several limitations of the present work indicate directions for further research. The coefficient is a population-level summary of the extent to which the candidate recovers the reference signal, and a large value does not imply agreement between the two measurements for individual participants. In screening, the question is instead for which participants the reference measurement can be omitted. One extension is to average the squared recovery error $\{\nu_0(X)-\mu_0(M)\}^2$ in \eqref{eq:recovery-error} within prespecified regions of candidate values, such as the negative, intermediate, and positive zones used in two-cutoff screening \citep{Palmqvist2025}. Additionally, we can extend it to binary outcomes, although when the event is uncommon, $\theta_{XM}$ and $\theta_X$ are small relative to the variability of their estimates. For time-to-event outcomes, the coefficient can be defined for the survival probability at a fixed horizon or for the restricted mean survival time; estimating it then requires the censoring distribution as an additional nuisance function and censoring that is independent of the event time given $(X,M)$.

\section{Disclosure Statement}\label{disclosure-statement}

The authors report no conflicts of interest. We report that generative AI was not used in the research or preparation of this manuscript.

\section{Acknowledgements}\label{acknowledgements}

Data collection and sharing for the Alzheimer's Disease Neuroimaging Initiative (ADNI) is funded by the National Institute on Aging (National Institutes of Health Grant U19 AG024904). The grantee organization is the Northern California Institute for Research and Education. In the past, ADNI has also received funding from the National Institute of Biomedical Imaging and Bioengineering, the Canadian Institutes of Health Research, and private sector contributions through the Foundation for the National Institutes of Health (FNIH) including generous contributions from the following: AbbVie; Alzheimer's Association; Alzheimer's Drug Discovery Foundation; Araclon Biotech; BioClinica, Inc.; Biogen; Bristol-Myers Squibb Company; CereSpir, Inc.; Cogstate; Eisai Inc.; Elan Pharmaceuticals, Inc.; Eli Lilly and Company; EuroImmun; F. Hoffmann-La Roche Ltd and its affiliated company Genentech, Inc.; Fujirebio; GE Healthcare; IXICO Ltd.; Janssen Alzheimer Immunotherapy Research \& Development, LLC.; Johnson \& Johnson Pharmaceutical Research \& Development LLC.; Lumosity; Lundbeck; Merck \& Co., Inc.; Meso Scale Diagnostics, LLC.; NeuroRx Research; Neurotrack Technologies; Novartis Pharmaceuticals Corporation; Pfizer Inc.; Piramal Imaging; Servier; Takeda Pharmaceutical Company; and Transition Therapeutics.

\section{Data Availability Statement}\label{data-availability-statement}

This study uses data from two sources, neither of which is redistributed with this article. Data from the Alzheimer's Disease Neuroimaging Initiative (ADNI) were obtained from the ADNI database (\url{https://adni.loni.usc.edu/}) under the ADNI Data Use Agreement, which does not permit redistribution. Qualified researchers may obtain access by applying through the Laboratory of Neuro Imaging Image and Data Archive (\url{https://adni.loni.usc.edu/data-samples/adni-data/}), subject to review by the ADNI Data Sharing and Publications Committee. Data from the Mobilise-D Clinical Validation Study are publicly available on Zenodo \citep{Becker2026} (version 1.0.0; \url{https://doi.org/10.5281/zenodo.21060991}) under the Creative Commons Attribution-NonCommercial-NoDerivatives 4.0 International license.

\section*{Supplementary Material}

\begin{description}

\item[Supplementary Appendix:] Proofs, additional theoretical results, simulation studies, and analyses of the ADNI and Mobilise-D applications. (Included below.)

\item[Replication Materials:] Code for reproducing the simulations and data analyses, including data-processing scripts and synthetic datasets. (Separate ZIP archive.)

\end{description}

\startsupplement
% Supplementary body. Compile main.tex.
\section{Proofs of the main results}\label{sup:proof}

We use the notation of the main manuscript. Throughout this section, expectations and conditional expectations are taken under $P_0$ unless another distribution is specified. Population averages of fitted functions are evaluated with the fitted functions held fixed. In pointwise algebra, function arguments are suppressed when clear from context: functions of $X$ are evaluated at $x$, and functions of $M$ at $m$. Additional notation will be introduced in the corresponding proofs.

\begin{proof}[Proof of Proposition~\ref{prop:properties}]
Write $U=\nu_P(X)$ and $V=\mu_P(M)$. Since $V=E_P(U\mid M)$, the residual $U-V$ is orthogonal to every square-integrable function of $M$. For any $f$ with $0<\operatorname{Var}_P\{f(M)\}<\infty$,
$$\operatorname{Corr}_P^2\{U,f(M)\} =\frac{\operatorname{Cov}_P\{V,f(M)\}^2}{\operatorname{Var}_P(U)\operatorname{Var}_P\{f(M)\}} \leq\frac{\operatorname{Var}_P(V)}{\operatorname{Var}_P(U)} =\Psi(P),$$
where the inequality follows from Cauchy--Schwarz. If $\Psi(P)>0$, equality is attained by taking $f=\mu_P$. If $\Psi(P)=0$, the correlation is zero for every admissible $f$. This proves (i).

The same orthogonality gives $\operatorname{Var}_P(U) =\operatorname{Var}_P(V)+E_P\{(U-V)^2\}$. Consequently, $0\leq\Psi(P)\leq1$, with $\Psi(P)=1$ if and only if $U=V$ almost surely. Also, $\Psi(P)=0$ if and only if $\operatorname{Var}_P(V)=0$. Since $E_P(V)=E_P(Y)=0$, this is equivalent to $V=0$ almost surely, proving (ii).

Finally, a measurable one-to-one transformation with a measurable inverse preserves the $\sigma$-field generated by $X$ or $M$. The conditional expectations defining $U$ and $V$, and hence $\Psi(P)$, are therefore unchanged by such transformations. If $Y$ is replaced by $a+bY$, where $b\ne0$, the corresponding conditional means become $a+bU$ and $a+bV$. Their variances are both multiplied by $b^2$, leaving $\Psi(P)$ unchanged. This proves (iii).
\end{proof}

\begin{proof}[Proof of Lemma~\ref{lem:eif}]

Fix $P\in\mathcal P$ satisfying $E_P(Y)=0$ and $E_P(Y^4)<\infty$. Let $s$ be a bounded measurable function with $E_P\{s(Z)\}=0$, and consider the submodel $dP_t=(1+ts)\,dP$ for $t$ sufficiently close to zero. This submodel has score $s$ at $t=0$. Define $\nu_t(x):=E_{P_t}(Y\mid X=x)-E_{P_t}(Y)$ and $\mu_t(m):=E_{P_t}\{\nu_t(X)\mid M=m\}$. At $t=0$, these equal $\nu_P$ and $\mu_P$. The centering leaves the variance functionals unchanged, even though $E_{P_t}(Y)$ need not be zero. Differentiating the conditional means gives
\begin{align*}
    \dot\nu(x) &=E_P[\{Y-\nu_P(X)\}s(Z)\mid X=x] -E_P\{Ys(Z)\}, \\
    \dot\mu(m) &=E_P\{\dot\nu(X)\mid M=m\} +E_P[\{\nu_P(X)-\mu_P(M)\}s(Z)\mid M=m],
\end{align*}
where dots denote derivatives at $t=0$. Using $E_P\{\nu_P(X)\}=0$, we obtain
\begin{align*}
    \left.\frac{d}{dt}\Theta_X(P_t)\right|_{t=0} &= E_P\{\nu_P(X)^2s(Z)\} + 2E_P\{\nu_P(X)\dot\nu(X)\}\\
    &=E_P\!\left[ \{\nu_P(X)^2+2\nu_P(X)(Y-\nu_P(X))\}s(Z) \right]\\
    &=E_P\{\varphi_{X,P}(Z)s(Z)\},
\end{align*}
where the last equality follows from $E_P\{s(Z)\}=0$.

To differentiate $\Theta_{XM}$, we first use $E_P\{\mu_P(M)\mid X\}=\eta_P(X)$ to write
\begin{align*}
    E_P\{\mu_P(M)\dot\mu(M)\} &= E_P\{\eta_P(X)\dot\nu(X)\} + E_P[\mu_P(M)\{\nu_P(X)-\mu_P(M)\}s(Z)] \\
    &= E_P[\eta_P(X)\{Y-\nu_P(X)\}s(Z)] + E_P[\mu_P(M)\{\nu_P(X)-\mu_P(M)\}s(Z)].
\end{align*}
The term involving $E_P\{Ys(Z)\}$ vanishes because $E_P\{\eta_P(X)\}=0$. Substituting this expression into the derivative of $\Theta_{XM}$ gives
\begin{align*}
    \left.\frac{d}{dt}\Theta_{XM}(P_t)\right|_{t=0} &=E_P\{\mu_P(M)^2s(Z)\} +2E_P\{\mu_P(M)\dot\mu(M)\}\\
    &=E_P\!\left[ \{\mu_P(M)^2 +2\mu_P(M)(\nu_P(X)-\mu_P(M))\}s(Z) \right]\\
    &\quad +2E_P[\eta_P(X)\{Y-\nu_P(X)\}s(Z)]\\
    &=E_P\{\varphi_{XM,P}(Z)s(Z)\}.
\end{align*}
If $\Theta_X(P)>0$, the quotient rule yields
$$ \left.\frac{d}{dt}\Psi(P_t)\right|_{t=0} = E_P\left[ \frac{\varphi_{XM,P}(Z)-\Psi(P)\varphi_{X,P}(Z)} {\Theta_X(P)} s(Z) \right] = E_P\{\varphi_P(Z)s(Z)\}.$$

Conditional Jensen's inequality and $E_P(Y^4)<\infty$ imply that $\nu_P(X)$, $\mu_P(M)$, and $\eta_P(X)$ have finite fourth moments. The displayed influence functions are therefore square-integrable by Cauchy--Schwarz, and each has mean zero by iterated expectation. Since bounded mean-zero scores are dense in the nonparametric tangent space $L_2^0(P)$, the derivative identities establish the claimed efficient influence functions.
\end{proof}

\begin{proof}[Proof of Theorem~\ref{thm:ur}]
Let $I_1,I_2,I_3$ be disjoint folds chosen independently of the observations, with $n_k=|I_k|$, $w_k=n_k/n$, and $n_k/n\to1/3$. For each evaluation fold $I_k$, let $a,b$ index the other two folds. We use the crossed nuisance fits defined in Section~\ref{sec:ur} in the main text, suppressing their dependence on $k$. The corresponding uncentered component summands are
\begin{equation}\label{eq:supp-ur-summands}
\begin{aligned}
    \hat f_X^{(k)}(Z) &= 2\bar\nu(X)Y-\hat\nu^a(X)\hat\nu^b(X),\\
    \hat f_{XM}^{(k)}(Z) &= 2\bar\eta(X)Y-\hat\mu^a(M)\hat\mu^b(M) + 2\bar\nu(X)\{\bar\mu(M)-\bar\eta(X)\}.
\end{aligned}
\end{equation}
With $\mathbb P_{n,k}f=n_k^{-1}\sum_{i\in I_k}f(Z_i)$, the component estimators satisfy
$$\hat\theta_X=\sum_{k=1}^3w_k\mathbb P_{n,k}\hat f_X^{(k)}, \qquad \hat\theta_{XM}^{\mathrm{UR}} = \sum_{k=1}^3w_k\mathbb P_{n,k}\hat f_{XM}^{(k)}.$$

Using $E_0(Y\mid X)=\nu_0(X)$, we have $P_0\hat f_X^{(k)} = 2 \langle\nu_0,\bar\nu\rangle_X
-\langle\hat\nu^a,\hat\nu^b\rangle_X$. For the numerator, iterated expectation gives $P_0\hat f_{XM}^{(k)} = 2\langle\mu_0,\bar\mu\rangle_M - \langle\hat\mu^a,\hat\mu^b\rangle_M - 2\langle\bar\delta_\nu,\bar u_\eta\rangle_X$. Subtracting the corresponding component targets yields
\begin{equation}\label{eq:supp-ur-remainders}
\begin{aligned}
    R_{X,n}^{(k),\mathrm{UR}} &:= P_0\hat f_X^{(k)}-\theta_X = -\langle\delta_\nu^a, \delta_\nu^b\rangle_X,\\
    R_{XM,n}^{(k),\mathrm{UR}} &:= P_0\hat f_{XM}^{(k)}-\theta_{XM} = -\langle\delta_\mu^a,\delta_\mu^b\rangle_M - 2\langle\bar\delta_\nu,\bar u_\eta\rangle_X.
\end{aligned}
\end{equation}
Under (A2), both remainders in \eqref{eq:supp-ur-remainders} are $o_p(n^{-1/2})$.

For $r\in\{X,XM\}$, let $g_{r,k}=\hat f_r^{(k)}-\theta_r-\varphi_{r,0}$. By (A1), $\|g_{r,k}\|_{L_2(P_0)}=o_p(1)$. Let $\mathcal F_{-k}$ be the $\sigma$-field generated by the training observations and the randomness used to fit the nuisance functions. Conditional on $\mathcal F_{-k}$, the observations in $I_k$ are independent with distribution $P_0$. It follows that
$$E\left[ n w_k^2\{(\mathbb P_{n,k}-P_0)g_{r,k}\}^2 \mid\mathcal F_{-k} \right] \leq w_k\|g_{r,k}\|_{L_2(P_0)}^2=o_p(1).$$
Conditional Chebyshev's inequality then gives $w_k(\mathbb P_{n,k}-P_0)g_{r,k} =o_p(n^{-1/2})$. Since the number of folds is fixed,
\begin{equation}\label{eq:supp-ur-components}
    \hat\theta_r-\theta_r =\mathbb P_n\varphi_{r,0} +\bar R_{r,n}^{\mathrm{UR}} +o_p(n^{-1/2}), \qquad r\in\{X,XM\},
\end{equation}
where $\bar R_{r,n}^{\mathrm{UR}}:=\sum_{k=1}^3 w_kR_{r,n}^{(k),\mathrm{UR}}$. Moreover, $|R_{r,n}^{(k),\mathrm{UR}}| =|P_0g_{r,k}| \leq \|g_{r,k}\|_{L_2(P_0)}=o_p(1)$, so both component estimators are consistent.

Since $\theta_X>0$, the ratio identity and (A2) give
\[ \hat\theta^{\mathrm{UR}}-\theta =\mathbb P_n\varphi_0+o_p(n^{-1/2}). \]
By $E_0(Y^4)<\infty$ and Lemma~\ref{lem:eif}, $\varphi_0\in L_2^0(P_0)$. The central limit theorem gives $\sqrt n(\hat\theta^{\mathrm{UR}}-\theta) \overset{d}{\to}N(0,\sigma^2)$, where $\sigma^2=\operatorname{Var}_0\{\varphi_0(Z)\}$ is the nonparametric efficiency bound.
\end{proof}

\begin{proof}[Proof of Proposition~\ref{prop:br-projection}]
Since $\gamma_0=E_0\{\mu_0(M)\phi(M)\}$ and $\Sigma_0$ is nonsingular, the orthogonal projection of $\mu_0$ onto $V$ is $\Pi_V\mu_0(M)=\beta_0^\top\phi(M)$, where $\beta_0=\Sigma_0^{-1}\gamma_0$. Consequently, $\|\Pi_V\mu_0\|_M^2 =\beta_0^\top\Sigma_0\beta_0 =\gamma_0^\top\Sigma_0^{-1}\gamma_0 =\theta_{XV}$.

For any $f\in V$ with positive variance, write $f(M)=c^\top\phi(M)$ for some nonzero $c\in\mathbb R^d$. Since $E_0\{\nu_0(X)\}=0$ and $E_0\{\phi(M)\}=0$,
$$\operatorname{Corr}_0^2\{\nu_0(X),f(M)\} =\frac{(c^\top\gamma_0)^2}{\theta_X\,c^\top\Sigma_0c} \leq \frac{\gamma_0^\top\Sigma_0^{-1}\gamma_0}{\theta_X} =\theta_V,$$
where the inequality follows from Cauchy--Schwarz. If $\gamma_0\ne0$, equality holds for $c=\Sigma_0^{-1}\gamma_0$; if $\gamma_0=0$, the correlation is zero for every admissible $f$. This proves (i).

By orthogonality of the projection, $\|\mu_0\|_M^2 =\|\Pi_V\mu_0\|_M^2 +\|\mu_0-\Pi_V\mu_0\|_M^2$. Since $\theta_{XM}=\|\mu_0\|_M^2$, it follows that
$$\theta-\theta_V =\frac{\|\mu_0-\Pi_V\mu_0\|_M^2}{\theta_X} \geq0,$$
with equality if and only if $\mu_0\in V$. Moreover, $\theta_V\geq0$, and $\theta\leq1$ by the conditional-variance decomposition of $\nu_0(X)$ given $M$. This establishes (ii). Finally, if $V_1\subseteq V_2$, the supremum in (i) over $V_1$ cannot exceed that over $V_2$. Hence $\theta_{V_1}\leq\theta_{V_2}$, proving (iii).
\end{proof}

\begin{proof}[Proof of Lemma~\ref{lem:eif-br}]
As in the proof of Lemma~\ref{lem:eif}, consider the submodel $dP_t=(1+ts)\,dP$ for bounded $s$ satisfying $E_P\{s(Z)\}=0$, and use the same centered regression $\nu_t$. Let $\phi=\phi_P$ and $\phi_t(m)=\phi(m)-E_{P_t}\{\phi(M)\}$. Since $E_P\{\nu_P(X)\}=E_P\{\phi(M)\}=0$, the derivatives of the centering terms do not contribute to $\dot\gamma$ or $\dot\Sigma$. Using the expression for $\dot\nu$ from the proof of Lemma~\ref{lem:eif}, we obtain
\begin{align*}
    \dot\gamma &= E_P\{\nu_P(X)\phi(M)s(Z)\} + E_P\{\dot\nu(X)\phi(M)\} =E_P\{\varphi_{\gamma,P}(Z)s(Z)\},\\
    \dot\Sigma &=E_P\{\phi(M)\phi(M)^\top s(Z)\} =E_P\{\varphi_{\Sigma,P}(Z)s(Z)\}.
\end{align*}

Let $\beta_P=\Sigma_P^{-1}\gamma_P$. Differentiating $\Theta_{XV}(P_t)=\gamma_{P_t}^\top \Sigma_{P_t}^{-1}\gamma_{P_t}$ gives
$$\left.\frac{d}{dt}\Theta_{XV}(P_t)\right|_{t=0} =2\beta_P^\top\dot\gamma - \beta_P^\top\dot\Sigma\beta_P=E_P\{\varphi_{XV,P}(Z)s(Z)\}.$$

Iterated expectation gives mean zero, and the assumed fourth moments, together with conditional Jensen's and Cauchy--Schwarz inequalities, give square integrability of the displayed gradients. The tangent-space argument in the proof of Lemma~\ref{lem:eif} therefore identifies the stated efficient influence functions, componentwise for $\gamma_P$ and $\Sigma_P$. Finally, suppose $\mu_P$ belongs to the span of the components of $\phi_P$. Since $\gamma_P=E_P\{\mu_P(M)\phi_P(M)\}$ and $\Sigma_P$ is nonsingular, we have $\mu_P(M)=\beta_P^\top\phi_P(M)$ almost surely. Conditioning on $X$ then gives $\eta_P(X)=\beta_P^\top\alpha_P(X)$. It follows that $\Theta_{XV}(P)=E_P\{\mu_P(M)^2\}=\Theta_{XM}(P)$, and substitution into the expression for $\varphi_{XV,P}$ yields
$$\varphi_{XV,P}(z)=2\nu_P(x)\mu_P(m) +2\eta_P(x)\{y-\nu_P(x)\}-\mu_P(m)^2-\Theta_{XM}(P) = \varphi_{XM,P}(z).$$
\end{proof}

\begin{proof}[Proof of Theorem~\ref{thm:br}]
For each evaluation fold $I_k$, let $\hat h^{(-k)}(Z):=h_\gamma(Z;\hat\nu^{(-k)},\hat\alpha^{(-k)})$ and $w_k:=|I_k|/n$. Write $h_0(Z):=h_\gamma(Z;\nu_0,\alpha_0)$, so that $h_0-\gamma_0=\varphi_{\gamma,0}$. The estimation error of $\hat\gamma$ decomposes as
\begin{align*}
	\hat\gamma-\gamma_0 &=\mathbb P_n\varphi_{\gamma,0} +\sum_{k=1}^K w_k (\mathbb P_{n,k}-P_0)(\hat h^{(-k)}-h_0)\\
	&\quad-\sum_{k=1}^K w_k E_0\big[ \{\hat\alpha^{(-k)}(X)-\alpha_0(X)\} \{\hat\nu^{(-k)}(X)-\nu_0(X)\} \big].
\end{align*}
Conditional on the training observations, the observations in $I_k$ are independent of $\hat h^{(-k)}$. By (B1), conditional Chebyshev's inequality makes the second term $o_p(n^{-1/2})$. By Cauchy--Schwarz and (B2), the last term is $o_p(n^{-1/2})$, since $d$ and $K$ are fixed. Consequently, $\hat\gamma-\gamma_0 =\mathbb P_n\varphi_{\gamma,0} +o_p(n^{-1/2}) =O_p(n^{-1/2})$. Similarly, since $d$ is fixed and $\varphi_{\Sigma,0}$ has finite second moments, $\hat\Sigma-\Sigma_0 =\mathbb P_n\varphi_{\Sigma,0} =O_p(n^{-1/2})$. Nonsingularity of $\Sigma_0$ implies that $\hat\Sigma$ is invertible with probability tending to one and $\hat\Sigma^{-1}\overset{p}{\to}\Sigma_0^{-1}$. Hence $\hat\beta\overset{p}{\to}\beta_0$.

Since $\gamma_0=\Sigma_0\beta_0$, the preceding expansions give $\hat\gamma-\hat\Sigma\beta_0=O_p(n^{-1/2})$. Together with $\hat\Sigma^{-1}=O_p(1)$, this implies $(\hat\gamma-\hat\Sigma\beta_0)^\top \hat\Sigma^{-1} (\hat\gamma-\hat\Sigma\beta_0) =O_p(n^{-1})$. The quadratic-form identity in Section~\ref{sec:br} in the main text therefore yields
\begin{align*}
	\tilde\theta_{XV}-\theta_{XV} &=\mathbb P_n\left\{ 2\beta_0^\top\varphi_{\gamma,0} -\beta_0^\top\varphi_{\Sigma,0}\beta_0 \right\} +o_p(n^{-1/2})\\
	&=\mathbb P_n\varphi_{XV,0} +o_p(n^{-1/2}),
\end{align*}
where the second equality follows from Lemma~\ref{lem:eif-br}.

It remains to show that the trace correction is $O_p(n^{-1})$. By (B1) and the independence of each evaluation fold from the fitted regressions, conditional Markov's inequality gives $n^{-1}\sum_{i=1}^n \|\hat h_i-h_0(Z_i)\|_2^2=o_p(1)$. Since $h_0$ has finite second moments, $n^{-1}\sum_{i=1}^n\|\hat h_i\|_2^2=O_p(1)$. Additionally, the fourth-moment assumption on $b(M)$ gives $n^{-1}\sum_{i=1}^n\|\phi(M_i)\|_2^4 =O_p(1)$. Thus, using $\hat\xi_i=\hat h_i-\phi(M_i)\phi(M_i)^\top\hat\beta$ and $\hat\beta=O_p(1)$,
$$\begin{aligned}
	\operatorname{tr}(\hat\Omega_\xi) &=\frac1n\sum_{i=1}^n\|\hat\xi_i\|_2^2\\
	&\leq \frac2n\sum_{i=1}^n\|\hat h_i\|_2^2 +2\|\hat\beta\|_2^2 \frac1n\sum_{i=1}^n\|\phi(M_i)\|_2^4\\
	&=O_p(1).
\end{aligned}$$
Since $\|\hat\Sigma^{-1}\|_{\mathrm{op}}=O_p(1)$, $n^{-1}\operatorname{tr} (\hat\Sigma^{-1}\hat\Omega_\xi) =O_p(n^{-1}) = o_p(n^{-1/2})$. It follows that $\hat\theta_{XV}^{\mathrm{BR}}-\theta_{XV} =\mathbb P_n\varphi_{XV,0} +o_p(n^{-1/2})$.

The assumed expansion of $\hat\theta_X$ and $\theta_X>0$ imply $\hat\theta_X\overset{p}{\to}\theta_X$. Using the ratio identity, we obtain
$$\hat\theta^{\mathrm{BR}}-\theta_V =\frac{ (\hat\theta_{XV}^{\mathrm{BR}}-\theta_{XV}) -\theta_V(\hat\theta_X-\theta_X) }{\hat\theta_X} =\mathbb P_n\varphi_{V,0} +o_p(n^{-1/2}).$$
By the moment assumptions and Lemmas~\ref{lem:eif}--\ref{lem:eif-br}, $\varphi_{V,0}$ has finite variance. The central limit theorem therefore gives $\sqrt n(\hat\theta^{\mathrm{BR}}-\theta_V) \overset{d}{\longrightarrow} N(0,\sigma_V^2)$. If, in addition, $\mu_0\in V$, then Proposition~\ref{prop:br-projection} and Lemma~\ref{lem:eif-br} give $\theta_V=\theta$ and $\varphi_{V,0}=\varphi_0$. Hence $\hat\theta^{\mathrm{BR}}$ attains the nonparametric efficiency bound for $\theta$.
\end{proof}

\begin{proof}[Proof of Corollary~\ref{cor:ur-inference}]
For $r\in\{X,XM\}$ and $i\in I_k$, define $\hat\varphi_{r,i}^{\mathrm{UR}}:=\hat f_r^{(k)}(Z_i)-\hat\theta_r$, where $\hat\theta_{XM}:=\hat\theta_{XM}^{\mathrm{UR}}$. Let $g_{r,k}$ be as defined in the proof of Theorem~\ref{thm:ur}. The independence of the evaluation observations from the nuisance fits gives $E\{\mathbb P_{n,k}g_{r,k}^2\mid\mathcal F_{-k}\}=\|g_{r,k}\|_{L_2(P_0)}^2=o_p(1)$ by (A1). Conditional Markov's inequality therefore gives $\mathbb P_{n,k}g_{r,k}^2=o_p(1)$.

For $i\in I_k$, $\hat\varphi_{r,i}^{\mathrm{UR}}-\varphi_{r,0}(Z_i)=g_{r,k}(Z_i)-(\hat\theta_r-\theta_r)$. Since there are three folds and both component estimators are consistent by the expansions established in the proof of Theorem~\ref{thm:ur}, $n^{-1}\sum_{i=1}^n\{\hat\varphi_{r,i}^{\mathrm{UR}}-\varphi_{r,0}(Z_i)\}^2=o_p(1)$ for $r\in\{X,XM\}$. The finite second moments of the component influence functions and consistency of $\hat\theta_X$ and $\hat\theta^{\mathrm{UR}}$ then imply $n^{-1}\sum_{i=1}^n\{\hat\varphi_i^{\mathrm{UR}}-\varphi_0(Z_i)\}^2=o_p(1)$. By Cauchy--Schwarz and the law of large numbers, $\hat\sigma_{\mathrm{UR}}^2\overset{p}{\to}\sigma^2$. If $\sigma^2>0$, Theorem~\ref{thm:ur} and Slutsky's theorem give $\sqrt n(\hat\theta^{\mathrm{UR}}-\theta)/{\hat\sigma_{\mathrm{UR}}}\overset{d}{\longrightarrow}N(0,1)$, which proves the stated confidence-interval coverage.
\end{proof}

\begin{proof}[Proof of Corollary~\ref{cor:br-inference}]
For each evaluation fold $I_k$, (B1) and the independence of the evaluation observations from the fitted regressions imply, by conditional Markov's inequality, $n^{-1}\sum_{i=1}^n \|\hat h_i-h_0(Z_i)\|_2^2=o_p(1)$, since $K$ is fixed. Together with $\hat\gamma\overset{p}{\to}\gamma_0$, this gives $n^{-1}\sum_{i=1}^n \|\hat\varphi_{\gamma,i}-\varphi_{\gamma,0}(Z_i)\|_2^2 =o_p(1)$. For the Gram matrix, $\hat\varphi_{\Sigma,i}-\varphi_{\Sigma,0}(Z_i) =\Sigma_0-\hat\Sigma$. Therefore, $n^{-1}\sum_{i=1}^n \|\hat\varphi_{\Sigma,i} -\varphi_{\Sigma,0}(Z_i)\|_{\mathrm F}^2 =\|\hat\Sigma-\Sigma_0\|_{\mathrm F}^2 =o_p(1)$, where $\|\cdot\|_{\mathrm F}$ denotes the Frobenius norm. By Lemma~\ref{lem:eif-br}, $\varphi_{\gamma,0}$ and $\varphi_{\Sigma,0}$ have finite second moments. The preceding convergences imply that the empirical second moments of $\hat\varphi_{\gamma,i}$ and $\hat\varphi_{\Sigma,i}$ are $O_p(1)$.

Since $\hat\beta\overset{p}{\to}\beta_0$, Cauchy--Schwarz and the expression for $\varphi_{XV,0}$ in Lemma~\ref{lem:eif-br} give $n^{-1}\sum_{i=1}^n \{\hat\varphi_{XV,i} -\varphi_{XV,0}(Z_i)\}^2=o_p(1)$. Together with the assumed empirical $L_2$ convergence of $\hat\varphi_{X,i}$ and consistency of $\hat\theta_X$ and $\hat\theta^{\mathrm{BR}}$, this gives $n^{-1}\sum_{i=1}^n \{\hat\varphi_i^{\mathrm{BR}} -\varphi_{V,0}(Z_i)\}^2=o_p(1)$. Consequently, Cauchy--Schwarz and the law of large numbers yield $\hat\sigma_{\mathrm{BR}}^2\overset{p}{\to}\sigma_V^2$.

If $\sigma_V^2>0$, Theorem~\ref{thm:br} and Slutsky's theorem give $\sqrt n(\hat\theta^{\mathrm{BR}}-\theta_V)/{\hat\sigma_{\mathrm{BR}}} \overset{d}{\longrightarrow}N(0,1)$, which establishes the stated two-sided coverage for $\theta_V$. Since $\theta_V\leq\theta$ by Proposition~\ref{prop:br-projection}, $P_0(\theta\geq L_{n,\alpha}) \geq P_0(\theta_V\geq L_{n,\alpha})$, and hence $\liminf_{n\to\infty} P_0(\theta\geq L_{n,\alpha})\geq1-\alpha$. When $\mu_0\in V$, Proposition~\ref{prop:br-projection} gives $\theta_V=\theta$, so the two-sided interval has asymptotic coverage $1-\alpha$ for $\theta$.
\end{proof}

\begin{proof}[Proof of Corollary~\ref{cor:zero-test}]
Under $H_0:\theta=0$ and $\theta_X>0$, we have $\mu_0(M)=0$ almost surely. Since $\gamma_0=E_0\{\mu_0(M)\phi(M)\}$, it follows that $\gamma_0=0$, without requiring $\mu_0\in V$. By the expansion established in the proof of Theorem~\ref{thm:br}, conditions (B1)--(B2) give $\hat\gamma-\gamma_0 =\mathbb P_n\varphi_{\gamma,0}+o_p(n^{-1/2})$. Lemma~\ref{lem:eif-br} ensures that $\varphi_{\gamma,0}$ has mean zero and finite second moments. Thus, under $H_0$, the multivariate central limit theorem gives $\sqrt n\hat\gamma\overset{d}{\to} N_d(0,\Omega_\gamma)$. Since $\hat\Omega_\gamma\overset{p}{\to}\Omega_\gamma$ and $\Omega_\gamma$ is nonsingular, Slutsky's theorem gives $T_{\mathrm{zero}}\overset{d}{\to}\chi_d^2$. Consequently, the test that rejects when $T_{\mathrm{zero}}>\chi^2_{d,1-\alpha}$ has asymptotic rejection probability $\alpha$ under $H_0$.
\end{proof}

\section{Additional theoretical results} \label{sup:additional}

\subsection{Signal recovery beyond prespecified covariates}
\label{sec:supp-covariates}

We use the covariate-adjusted coefficient $\Psi_C$ defined in Section~\ref{sec:definition} in the main text. In this subsection, $\mathcal P$ denotes the nonparametric model for $Z=(X,M,Y,C)$. For $P\in\mathcal P$, let $\rho_P(c):=E_P(Y\mid C=c)$, $\nu_P(x,c):=E_P(Y\mid X=x,C=c)$, and $\mu_P(m,c):=E_P\{\nu_P(X,C)\mid M=m,C=c\}$. As in the main text, write $g_P(x,c):=\nu_P(x,c)-\rho_P(c)$ and $\mu_{P,C}(m,c):=\mu_P(m,c)-\rho_P(c)$. We define
\begin{align*}
    \Theta_{X\mid C}(P) &:= E_P\{g_P(X,C)^2\} = \operatorname{Var}_P\{\nu_P(X,C)\} - \operatorname{Var}_P\{\rho_P(C)\},\\
    \Theta_{XM\mid C}(P) &:= E_P\{\mu_{P,C}(M,C)^2\} = \operatorname{Var}_P\{\mu_P(M,C)\} - \operatorname{Var}_P\{\rho_P(C)\}.
\end{align*}
Thus, $\Psi_C(P)=\Theta_{XM\mid C}(P)/\Theta_{X\mid C}(P)$ when $\Theta_{X\mid C}(P)>0$. We denote the values at $P_0$ by $\theta_{X\mid C}$, $\theta_{XM\mid C}$, and $\theta_C$, respectively. For $P$ with $E_P(Y^4)<\infty$, let $\xi_P(x,c):=E_P\{\mu_{P,C}(M,C)\mid X=x,C=c\}$. For $z=(x,m,y,c)$, applying Lemma~\ref{lem:eif} in the main text to the augmented reference $(X,C)$ and candidate $(M,C)$, and subtracting the EIF of $\operatorname{Var}_P\{\rho_P(C)\}$, gives
\begin{align}
    \varphi_{X\mid C,P}(z) &=g_P(x,c)^2 + 2g_P(x,c)\{y-\nu_P(x,c)\} - \Theta_{X\mid C}(P), \label{eq:eif-XC}\\
    \varphi_{XM\mid C,P}(z) &=\mu_{P,C}(m,c)^2 + 2\mu_{P,C}(m,c)\{g_P(x,c)-\mu_{P,C}(m,c)\} \nonumber\\
    &\quad+2\xi_P(x,c)\{y-\nu_P(x,c)\} - \Theta_{XM\mid C}(P). \label{eq:eif-XMC}
\end{align}
For $\Theta_{X\mid C}(P)>0$, the EIF of $\Psi_C$ is
\begin{equation}\label{eq:eif-C}
    \varphi_{C,P}(z) = \frac{\varphi_{XM\mid C,P}(z) - \Psi_C(P)\varphi_{X\mid C,P}(z)}{\Theta_{X\mid C}(P)}.
\end{equation}

We extend the unrestricted estimator in Section~\ref{sec:ur} in the main text to the covariate-adjusted coefficient by taking $(X,C)$ as the reference and $(M,C)$ as the candidate. For each evaluation fold $I_k$, let $a$ and $b$ index the two training folds, and let $\hat\nu^j,\hat\mu^j,\hat\eta^j$, $j\in\{a,b\}$, denote the corresponding crossed fits with $C$ included among the predictors. We estimate $\rho_0$ separately on the two training folds by regressing $Y$ on $C$, obtaining $\hat\rho^a$ and $\hat\rho^b$, and set $\bar\rho=(\hat\rho^a+\hat\rho^b)/2$.

We subtract the crossed estimator of $E_0\{\rho_0(C)^2\}$ from both augmented component estimators:
\begin{align}
    \hat\theta_{X\mid C} &= \frac1n\sum_{k=1}^3\sum_{i\in I_k}\Big[2\{\bar\nu(X_i,C_i)-\bar\rho(C_i)\}Y_i-\hat\nu^a(X_i,C_i)\hat\nu^b(X_i,C_i)+\hat\rho^a(C_i)\hat\rho^b(C_i)\Big], \label{eq:ur-adjusted-X}\\
    \hat\theta_{XM\mid C}^{\mathrm{UR}} &=\frac1n\sum_{k=1}^3\sum_{i\in I_k} \Big[2\{\bar\eta(X_i,C_i)-\bar\rho(C_i)\}Y_i-\hat\mu^a(M_i,C_i)\hat\mu^b(M_i,C_i) \nonumber\\
    &\qquad\qquad+2\bar\nu(X_i,C_i)\{\bar\mu(M_i,C_i)-\bar\eta(X_i,C_i)\}+\hat\rho^a(C_i)\hat\rho^b(C_i)\Big]. \label{eq:ur-adjusted-XM}
\end{align}
The adjusted unrestricted estimator is $\hat\theta_C^{\mathrm{UR}} := \hat\theta_{XM\mid C}^{\mathrm{UR}} / \hat\theta_{X\mid C}$.

For each evaluation fold $I_k$, we retain the error notation $\delta_\nu^j$, $\delta_\mu^j$, and $\bar\delta_\nu$ from Section~\ref{sec:ur} in the main text, now with the augmented predictors. Define $\delta_\rho^j:=\hat\rho^j-\rho_0$ for $j\in\{a,b\}$ and $\bar u_\eta(x,c):=\bar\eta(x,c)-E_0\{\bar\mu(M,C)\mid X=x,C=c\}$. Let $\langle\cdot,\cdot\rangle_{XC}$, $\langle\cdot,\cdot\rangle_{MC}$, and $\langle\cdot,\cdot\rangle_C$ denote the corresponding $L_2(P_0)$ inner products. The component remainders are
\begin{align*}
    R_{X\mid C,n}^{(k),\mathrm{UR}} &= -\langle\delta_\nu^a,\delta_\nu^b\rangle_{XC} + \langle\delta_\rho^a,\delta_\rho^b\rangle_C,\\ R_{XM\mid C,n}^{(k),\mathrm{UR}} &=-\langle\delta_\mu^a,\delta_\mu^b\rangle_{MC} - 2\langle\bar\delta_\nu,\bar u_\eta\rangle_{XC} +\langle\delta_\rho^a,\delta_\rho^b\rangle_C.
\end{align*}
Both remainders contain an additional crossed error term from estimating $\rho_0$. A sufficient rate condition, analogous to (A2), is $|\langle\delta_\nu^a,\delta_\nu^b\rangle_{XC}| +|\langle\delta_\mu^a,\delta_\mu^b\rangle_{MC}| +|\langle\bar\delta_\nu,\bar u_\eta\rangle_{XC}| +|\langle\delta_\rho^a,\delta_\rho^b\rangle_C| =o_p(n^{-1/2})$ for each evaluation fold.

For the basis-restricted estimator, let $\phi(M,C)=(\phi_1(M,C),\ldots,\phi_d(M,C))^\top$ be a fixed, prespecified vector of basis functions, and let $V=\operatorname{span}\{\phi_1,\ldots,\phi_d\}$. We take $d$ to be fixed and assume $E_0\{\|\phi(M,C)\|_2^4\}<\infty$ and $\Sigma_0:=E_0\{\phi(M,C)\phi(M,C)^\top\}$ to be nonsingular. For $P\in\mathcal P$, define $\gamma_P:=E_P\{g_P(X,C)\phi(M,C)\}$ and $\Sigma_P:=E_P\{\phi(M,C)\phi(M,C)^\top\}$. By iterated expectation, $\gamma_0=E_0\{\mu_{0,C}(M,C)\phi(M,C)\}$, so the projection of $\mu_{0,C}$ onto $V$ is $\Pi_V\mu_{0,C}(M,C)=\beta_0^\top\phi(M,C)$, where $\beta_0:=\Sigma_0^{-1}\gamma_0$. We define
$$\theta_{XV\mid C} := \gamma_0^\top\Sigma_0^{-1}\gamma_0, \qquad \theta_{C,V} := \frac{\theta_{XV\mid C}}{\theta_{X\mid C}}.$$
Orthogonality of the projection gives
$$\theta_C-\theta_{C,V} = \frac{\|\mu_{0,C}-\Pi_V\mu_{0,C}\|_{MC}^2}{\theta_{X\mid C}} \geq 0.$$
The projected coefficient satisfies $\theta_{C,V}\leq\theta_C$, with equality if and only if $\mu_{0,C}\in V$. A valid lower confidence bound for $\theta_{C,V}$ is also a lower confidence bound for $\theta_C$, even when $\mu_{0,C}\notin V$.

For $P$ with $\Sigma_P$ nonsingular, define $\Theta_{XV\mid C}(P):=\gamma_P^\top\Sigma_P^{-1}\gamma_P$. When $\Theta_{X\mid C}(P)>0$, let $\Psi_{C,V}(P):=\Theta_{XV\mid C}(P)/\Theta_{X\mid C}(P)$. Define $\alpha_P(x,c):=E_P\{\phi(M,C)\mid X=x,C=c\}$ and $\zeta_P(c):=E_P\{\phi(M,C)\mid C=c\}$. The EIFs of $\gamma_P$ and $\Sigma_P$ are
\begin{align*}
    \varphi_{\gamma,P}(z) &= g_P(x,c)\phi(m,c) + \alpha_P(x,c)\{y-\nu_P(x,c)\}-\zeta_P(c)\{y-\rho_P(c)\} - \gamma_P,\\
    \varphi_{\Sigma,P}(z) &=\phi(m,c)\phi(m,c)^\top-\Sigma_P.
\end{align*}
Writing $\beta_P:=\Sigma_P^{-1}\gamma_P$, the EIF of $\Theta_{XV\mid C}$ is $\varphi_{XV\mid C,P}=2\beta_P^\top\varphi_{\gamma,P}-\beta_P^\top\varphi_{\Sigma,P}\beta_P$. The quotient rule gives the EIF of $\Psi_{C,V}$ as
$$\varphi_{C,V,P}(z) = \frac{\varphi_{XV\mid C,P}(z) - \Psi_{C,V}(P)\varphi_{X\mid C,P}(z)}{\Theta_{X\mid C}(P)}.$$

The regressions for $\nu_0$ and $\rho_0$ use $Y$ as the response, whereas those for $\alpha_0$ and $\zeta_0$ use the observed vector $\phi(M,C)$. We estimate $\gamma_0$ using $K$-fold cross-fitting, with $K$ fixed. For $i\in I_k$, let the hatted functions denote nuisance estimates fitted without using $I_k$, and define
$$\hat\ell_{\gamma,i}=\{\hat\nu(X_i,C_i)-\hat\rho(C_i)\}\phi(M_i,C_i)+\hat\alpha(X_i,C_i)\{Y_i-\hat\nu(X_i,C_i)\}-\hat\zeta(C_i)\{Y_i-\hat\rho(C_i)\}.$$
Set $\hat\gamma:=n^{-1}\sum_{i=1}^n\hat\ell_{\gamma,i}$. With the fitted regressions held fixed, iterated expectation gives the foldwise remainder $R_{\gamma,n}^{(k)}=-E_0[\{\hat\alpha(X,C)-\alpha_0(X,C)\}\{\hat\nu(X,C)-\nu_0(X,C)\}]+E_0[\{\hat\zeta(C)-\zeta_0(C)\}\{\hat\rho(C)-\rho_0(C)\}]$, where the fold indices on the fitted functions are suppressed. By Cauchy--Schwarz, $\|R_{\gamma,n}^{(k)}\|_2=o_p(n^{-1/2})$ if $\|\hat\alpha-\alpha_0\|_{XC}\|\hat\nu-\nu_0\|_{XC}+\|\hat\zeta-\zeta_0\|_C\|\hat\rho-\rho_0\|_C=o_p(n^{-1/2})$ on each evaluation fold, where the norms for vector-valued functions use the Euclidean norm.

We estimate $\Sigma_0$ by $\hat\Sigma:=\mathbb P_n\{\phi(M,C)\phi(M,C)^\top\}$ and set $\hat\beta:=\hat\Sigma^{-1}\hat\gamma$. Following the construction in Section~\ref{sec:br} in the main text, define
$$\hat g_i:=\hat\ell_{\gamma,i} - \phi(M_i,C_i)\phi(M_i,C_i)^\top\hat\beta, \qquad \hat\Omega_g:=\frac1n\sum_{i=1}^n\hat g_i\hat g_i^\top.$$
The covariate-adjusted BR estimators are
$$\hat\theta_{XV\mid C}^{\mathrm{BR}} := \hat\gamma^\top\hat\Sigma^{-1}\hat\gamma - \frac1n\operatorname{tr}(\hat\Sigma^{-1}\hat\Omega_g), \qquad \hat\theta_C^{\mathrm{BR}} := \frac{\hat\theta_{XV\mid C}^{\mathrm{BR}}}{\hat\theta_{X\mid C}}.$$
The trace correction estimates the leading expectation of the quadratic term arising from $\hat\gamma^\top\hat\Sigma^{-1}\hat\gamma$. Under the conditions below, it is $O_p(n^{-1})$ and does not affect the first-order asymptotic distribution.

For UR, let $\hat\varphi_{X\mid C,i}^{\mathrm{UR}}$ and $\hat\varphi_{XM\mid C,i}^{\mathrm{UR}}$ denote the bracketed summands in \eqref{eq:ur-adjusted-X} and \eqref{eq:ur-adjusted-XM}, centered by $\hat\theta_{X\mid C}$ and $\hat\theta_{XM\mid C}^{\mathrm{UR}}$, respectively. For BR, the estimated influence function of the projected numerator is $\hat\varphi_{XV\mid C,i}^{\mathrm{BR}} := 2\hat\beta^\top(\hat\ell_{\gamma,i}-\hat\gamma) - \hat\beta^\top \{\phi(M_i,C_i)\phi(M_i,C_i)^\top-\hat\Sigma\}\hat\beta$.
The estimated influence functions for $\theta_C$ under UR and $\theta_{C,V}$ under BR are
$$\hat\varphi_{C,i}^{\mathrm{UR}} :=\frac{\hat\varphi_{XM\mid C,i}^{\mathrm{UR}} - \hat\theta_C^{\mathrm{UR}}\hat\varphi_{X\mid C,i}^{\mathrm{UR}}}{\hat\theta_{X\mid C}}, \qquad \hat\varphi_{C,i}^{\mathrm{BR}}:=\frac{\hat\varphi_{XV\mid C,i}^{\mathrm{BR}}-\hat\theta_C^{\mathrm{BR}}\hat\varphi_{X\mid C,i}^{\mathrm{UR}}}{\hat\theta_{X\mid C}}.$$
For $t\in\{\mathrm{UR},\mathrm{BR}\}$, we estimate the asymptotic variance by $\hat\sigma_{C,t}^2 := n^{-1}\sum_{i=1}^n( \hat\varphi_{C,i}^t)^2$.

We impose the following sufficient conditions for asymptotic linearity. For the common denominator, assume that the summand in \eqref{eq:ur-adjusted-X} converges in $L_2(P_0)$ to $\theta_{X\mid C}+\varphi_{X\mid C,0}$ on each evaluation fold and that $|\langle\delta_\nu^a,\delta_\nu^b\rangle_{XC}|+|\langle\delta_\rho^a,\delta_\rho^b\rangle_C|=o_p(n^{-1/2})$. For UR, assume that the numerator summand in \eqref{eq:ur-adjusted-XM} converges in $L_2(P_0)$ to $\theta_{XM\mid C}+\varphi_{XM\mid C,0}$ on each evaluation fold and that the four-term remainder condition above holds. For BR, assume that the fitted summand defining $\hat\ell_{\gamma,i}$ converges in $L_2(P_0;\mathbb R^d)$ to $\gamma_0+\varphi_{\gamma,0}$ on each evaluation fold and that the product-rate condition above holds.

\begin{proposition}[Inference for covariate-adjusted signal recovery]\label{prop:supp-covariates}
Suppose $E_0(Y^4)<\infty$, $\theta_{X\mid C}>0$, and the numbers of folds are fixed. Under the conditions stated above for the common denominator and the respective numerator estimators,
$$\hat\theta_C^{\mathrm{UR}}-\theta_C = \mathbb P_n\varphi_{C,0}+o_p(n^{-1/2}), \qquad \hat\theta_C^{\mathrm{BR}}-\theta_{C,V}
    = \mathbb P_n\varphi_{C,V,0}+o_p(n^{-1/2}).$$
Writing $\sigma_C^2:=\operatorname{Var}_0\{\varphi_{C,0}(Z)\}$ and $\sigma_{C,V}^2:=\operatorname{Var}_0\{\varphi_{C,V,0}(Z)\}$, the variance estimators satisfy $\hat\sigma_{C,\mathrm{UR}}^2\overset{p}{\to}\sigma_C^2$ and $\hat\sigma_{C,\mathrm{BR}}^2\overset{p}{\to}\sigma_{C,V}^2$.
\end{proposition}

\begin{proof}
The cross-fitting argument in the proof of Theorem~\ref{thm:ur} applies to the covariate-adjusted UR component estimators. Their foldwise $L_2(P_0)$ convergence and the remainder conditions give $\hat\theta_{X\mid C}-\theta_{X\mid C} =\mathbb P_n\varphi_{X\mid C,0}+o_p(n^{-1/2})$ and $\hat\theta_{XM\mid C}^{\mathrm{UR}}-\theta_{XM\mid C} =\mathbb P_n\varphi_{XM\mid C,0}+o_p(n^{-1/2})$. The ratio expansion gives $\hat\theta_C^{\mathrm{UR}}-\theta_C=\mathbb P_n\varphi_{C,0}+o_p(n^{-1/2})$.

For BR, the foldwise $L_2(P_0)$ convergence and the product-rate condition give $\hat\gamma-\gamma_0=\mathbb P_n\varphi_{\gamma,0}+o_p(n^{-1/2})$. Since $d$ is fixed, $\hat\Sigma-\Sigma_0=\mathbb P_n\varphi_{\Sigma,0}=O_p(n^{-1/2})$. Let $\beta_0=\Sigma_0^{-1}\gamma_0$. As in the proof of Theorem~\ref{thm:br}, the quadratic-form identity in Section~\ref{sec:br} in the main text gives $\hat\gamma^\top\hat\Sigma^{-1}\hat\gamma -\theta_{XV\mid C} =\mathbb P_n\varphi_{XV\mid C,0} +o_p(n^{-1/2})$. The foldwise $L_2(P_0)$ convergence of $\hat\ell_\gamma$ and the fourth-moment condition on $\phi$ imply $\operatorname{tr}(\hat\Omega_g)=O_p(1)$. Since $\hat\Sigma^{-1}=O_p(1)$, the trace correction is $O_p(n^{-1})$. We obtain $\hat\theta_{XV\mid C}^{\mathrm{BR}}-\theta_{XV\mid C}=\mathbb P_n\varphi_{XV\mid C,0}+o_p(n^{-1/2})$. Combining this expansion with that of the common denominator gives $\hat\theta_C^{\mathrm{BR}}-\theta_{C,V}=\mathbb P_n\varphi_{C,V,0}+o_p(n^{-1/2})$.

For variance estimation, the foldwise $L_2(P_0)$ convergence and conditional Markov's inequality imply empirical $L_2$ convergence of the UR component influence-function estimates. The same argument applied to $\hat\ell_{\gamma,i}$, together with consistency of $\hat\gamma$, $\hat\Sigma$, and $\hat\beta$, gives empirical $L_2$ convergence of the BR numerator influence-function estimate to $\varphi_{XV\mid C,0}$. Using the consistency of the common denominator and the corresponding influence-function estimates, we obtain
$$\frac1n\sum_{i=1}^n \{\hat\varphi_{C,i}^{\mathrm{UR}} -\varphi_{C,0}(Z_i)\}^2 =o_p(1), \qquad \frac1n\sum_{i=1}^n \{\hat\varphi_{C,i}^{\mathrm{BR}} -\varphi_{C,V,0}(Z_i)\}^2 =o_p(1).$$
Cauchy--Schwarz and the law of large numbers give $\hat\sigma_{C,\mathrm{UR}}^2\overset{p}{\to}\sigma_C^2$ and $\hat\sigma_{C,\mathrm{BR}}^2\overset{p}{\to}\sigma_{C,V}^2$.
\end{proof}

When the corresponding asymptotic variance is positive, the usual Wald intervals have asymptotic coverage $1-\alpha$ for $\theta_C$ under UR and for $\theta_{C,V}$ under BR. Since $\theta_{C,V}\leq\theta_C$, the lower endpoint $\hat\theta_C^{\mathrm{BR}}-z_{1-\alpha}\hat\sigma_{C,\mathrm{BR}}/\sqrt n$ is also an asymptotically valid lower confidence bound for $\theta_C$ when $\sigma_{C,V}^2>0$. If $\mu_{0,C}\in V$, then $\theta_{C,V}=\theta_C$ and $\varphi_{C,V,0}=\varphi_{C,0}$, so BR attains the nonparametric efficiency bound for $\theta_C$.

\subsection{OLS series regression for unrestricted estimation}
\label{sec:supp-ur}

In the UR estimator, the first-stage estimates $\hat\nu^a$ and $\hat\nu^b$ are fitted on independent training samples. To quantify the effect of independent fitting, consider identically distributed estimation errors $\delta_a=b_\nu+e_a$ and $\delta_b=b_\nu+e_b$ in $L_2(P_X)$, where $b_\nu$ is their common bias and $e_a,e_b$ are independent, mean-zero random elements with covariance operator $\mathcal K$. For square-integrable errors,
$$E\langle\delta_a,\delta_b\rangle_X=\|b_\nu\|_X^2, \qquad \operatorname{Var}\{\langle\delta_a,\delta_b\rangle_X\} = 2\langle b_\nu,\mathcal K b_\nu\rangle_X + \operatorname{tr}(\mathcal K^2).$$
In contrast, $E\|\delta_a\|_X^2=\|b_\nu\|_X^2+\operatorname{tr}(\mathcal K)$. The expectation of the crossed product contains no integrated estimation-variance term, although its stochastic variation must still be controlled. For training samples of size $m$, suppose $\|\mathcal K\|_{\mathrm{op}}=O(m^{-1})$ and $\operatorname{tr}(\mathcal K)=O(d_n/m)$, where $d_n$ bounds the series dimension. The centered crossed product is then $O_p\{\|b_\nu\|_X/\sqrt m+\sqrt{d_n}/m\}$, whereas $E\|\delta_a\|_X^2=\|b_\nu\|_X^2+O(d_n/m)$. Such covariance bounds can hold for stable series regressions under suitable regularity conditions; see \citet{Newey2018} and \citet{mcclean2026} for related independent-fitting arguments.

The second- and third-stage estimates, however, depend on both training folds through their estimated responses, so the independence argument does not apply to their crossed errors. We study the full three-stage construction under OLS series regression, identifying the approximation errors and covariance terms that determine whether the UR estimator attains its efficient root-$n$ expansion.

\subsubsection{Asymptotic expansion}\label{sec:supp-ur-series}

For simplicity, suppose $n=3m$, so that each of the three folds contains $m$ observations. Let $p_n:\mathcal X\to\mathbb R^{d_X}$ and $q_n:\mathcal M\to\mathbb R^{d_M}$ be nonrandom vectors of basis functions, where $d_X$ and $d_M$ may grow with $n$. Set $d_n=\max(d_X,d_M)$, and let $\mathcal H_n=\operatorname{span}(p_n)$ and $\mathcal G_n=\operatorname{span}(q_n)$. We use OLS in $\mathcal H_n$ for the first and third regressions and in $\mathcal G_n$ for the second, following the fold assignments described in Section~\ref{sec:ur} in the main text. If an empirical Gram matrix is singular, we use its Moore--Penrose pseudoinverse.

Let $Tf(m):=E_0\{f(X)\mid M=m\}$ and $Sg(x):=E_0\{g(M)\mid X=x\}$. We impose the following conditions, with constants independent of $n$.
\begin{enumerate}
    \item[(S1)] $E_0(Y^4)<\infty$, $\operatorname*{ess\,sup}_{x}E_0(Y^2\mid X=x)<\infty$, and $\theta_X>0$.
    \item[(S2)] Both spaces contain the constant function. The bases satisfy $E_0(p_np_n^\top)=I_{d_X}$, $E_0(q_nq_n^\top)=I_{d_M}$, and $\operatorname*{ess\,sup}_x\|p_n(x)\|^2+\operatorname*{ess\,sup}_m\|q_n(m)\|^2\leq Cd_n$.
    \item[(S3)] $T\mathcal H_n\subseteq\mathcal G_n$ and $S\mathcal G_n\subseteq\mathcal H_n$. Writing $\nu_n=\Pi_{\mathcal H_n}\nu_0$ for the $L_2(P_X)$ projection of $\nu_0$ onto $\mathcal H_n$, assume $\|\nu_n-\nu_0\|_X\to0$ and $\sup_n\|\nu_n\|_\infty<\infty$.
    \item[(S4)] $d_n^3\log(2d_n)/n^2\to0$.
\end{enumerate}

Population orthonormalization in (S2) does not restrict OLS, because invertible changes of basis leave fitted values unchanged. The bounds on the basis functions in (S2) and the conditions in (S3), however, impose additional restrictions. In particular, consistency of series regression does not imply that conditional expectations map $\mathcal H_n$ into $\mathcal G_n$ or $\mathcal G_n$ into $\mathcal H_n$.

We set $\mu_n=T\nu_n$, $\eta_n=S\mu_n$, and $\Gamma_n=E_0\{q_n(M)p_n(X)^\top\}$. Under (S3), $\mu_n=\Pi_{\mathcal G_n}\mu_0$ and $\eta_n\in\mathcal H_n$. Define the squared approximation errors $a_n^2:=\|\nu_n-\nu_0\|_X^2$ and $\Delta_n:=\|\mu_n-\mu_0\|_M^2$, and the mean-zero random vectors $A_n:=p_n(X)\{Y-\nu_n(X)\}$, $B_n:=q_n(M)\{\nu_n(X)-\mu_n(M)\}$, and $C_n:=p_n(X)\{\mu_n(M)-\eta_n(X)\}$. The leading covariance contribution from the successive regressions is determined by
\begin{equation}\label{eq:supp-ur-tau}
    \tau_n:=E_0(A_n^\top\Gamma_n^\top B_n)
    +\frac12 E_0(A_n^\top C_n).
\end{equation}

\begin{theorem}[Asymptotic expansion of the unrestricted estimator]\label{thm:supp-ur-series}
Under (S1)--(S4), for each evaluation fold $I_k$ and $r\in\{X,XM\}$, $\|\hat f_r^{(k)}-(\theta_r+\varphi_{r,0})\|_{L_2(P_0)}=o_p(1)$. The component estimators satisfy
\begin{align}
    \hat\theta_X-\theta_X &=\mathbb P_n\varphi_{X,0}-a_n^2 +o_p(n^{-1/2}), \notag\\
    \hat\theta_{XM}^{\mathrm{UR}}-\theta_{XM} &=\mathbb P_n\varphi_{XM,0} - \Delta_n-\frac{6\tau_n}{n}+o_p(n^{-1/2}). \label{eq:supp-ur-series-expansion}
\end{align}
If $\Delta_n+6\tau_n/n-\theta a_n^2=o(n^{-1/2})$, then $\hat\theta^{\mathrm{UR}}-\theta=\mathbb P_n\varphi_0+o_p(n^{-1/2})$. Since $\Delta_n\leq a_n^2$, sufficient conditions are $a_n^2=o(n^{-1/2})$ and $\tau_n=o(\sqrt n)$.
\end{theorem}

\begin{proof}
Throughout the proof, we suppress the subscript $n$ on $p_n$, $q_n$, $\Gamma_n$, and $A_n,B_n,C_n$, and write $d=d_n$, $r=\sqrt{d/m}$, and $t=\sqrt{d\log(2d)/m}$. All constants implicit in the bounds below are independent of $n$.

By population orthonormality, $\nu_n=p^\top\beta$, where $\beta=E_0\{p(X)Y\}$. Set $\gamma=\Gamma\beta$. Condition (S3) gives $\mu_n=q^\top\gamma$ and $\eta_n=p^\top\Gamma^\top\gamma$. For any $g\in\mathcal G_n$, we have $\langle\mu_0-\mu_n,g\rangle_M=\langle\nu_0-\nu_n,Sg\rangle_X=0$, since $Sg\in\mathcal H_n$. Hence $\mu_n=\Pi_{\mathcal G_n}\mu_0$, and the contraction property of conditional expectation gives $\Delta_n\leq a_n^2$. The same property and population orthonormality imply $\|\Gamma\|_{\mathrm{op}}\leq1$. The vectors $A,B,C$ have mean zero. By (S3), $\nu_n$ is uniformly bounded, and the same holds for $\mu_n$ and $\eta_n$ by conditional expectation. Under (S1)--(S2), the covariance matrices of $A,B,C$ have operator norms $O(1)$ and traces $O(d)$, while $E_0\{\|A\|^4+\|B\|^4+\|C\|^4\}=O(d^2)$. Cauchy--Schwarz and $\|\Gamma\|_{\mathrm{op}}\leq1$ give $|\tau_n|=O(d)$.

For $j\in\{1,2,3\}$, define $G_{X,j}=\mathbb P_{n,j}(pp^\top)$ and $G_{M,j}=\mathbb P_{n,j}(qq^\top)$. The stacked vector $(p(X)^\top,q(M)^\top)^\top$ has squared Euclidean norm bounded by $Cd$, and its second-moment matrix has operator norm at most $2$. Since (S4) implies $t=o(1)$, the matrix Bernstein inequality gives
\begin{equation}\label{eq:supp-ur-matrix}
    \|G_{X,j}-I_{d_X}\|_{\mathrm{op}} + \|G_{M,j}-I_{d_M}\|_{\mathrm{op}} + \|\mathbb P_{n,j}(qp^\top)-\Gamma\|_{\mathrm{op}} =O_p(t).
\end{equation}
It follows that all empirical Gram matrices are invertible, with eigenvalues bounded above and away from zero, with probability tending to one. We work on this event for the remainder of the proof.

For each fold $j$, define the empirical OLS operators $\hat T_j:=G_{M,j}^{-1}\mathbb P_{n,j}(qp^\top)$ and $\hat S_j:=G_{X,j}^{-1}\mathbb P_{n,j}(pq^\top)$. Equation~\eqref{eq:supp-ur-matrix} and $\|\Gamma\|_{\mathrm{op}}\leq1$ give $\|\hat T_j-\Gamma\|_{\mathrm{op}}+\|\hat S_j-\Gamma^\top\|_{\mathrm{op}}=O_p(t)$. Write $A_j:=\mathbb P_{n,j}A$, $B_j:=\mathbb P_{n,j}B$, and $C_j:=\mathbb P_{n,j}C$. The second-moment bounds established above imply $\|A_j\|+\|B_j\|+\|C_j\|=O_p(r)$. The OLS normal equations give $\hat\nu^j=p^\top\{\beta+G_{X,j}^{-1}A_j\}$, $\hat T_j\beta=\gamma+G_{M,j}^{-1}B_j$, and $\hat S_j\gamma=\Gamma^\top\gamma+G_{X,j}^{-1}C_j$.

Fix an evaluation fold with training folds $a$ and $b$. Applying these identities to the crossed fitting scheme gives
\begin{align*}
    \hat\nu^j &=p^\top\{\beta+A_j+O_p(tr)\}, \qquad j\in\{a,b\},\\
    \hat\mu^a &=q^\top\{\gamma+\Gamma A_b+B_a+O_p(tr)\},\\
    \hat\mu^b &=q^\top\{\gamma+\Gamma A_a+B_b+O_p(tr)\},\\
    \bar\eta-S\bar\mu&=p^\top\left\{\frac{C_a+C_b}{2}+O_p(tr)\right\}.
\end{align*}
The $O_p(tr)$ terms inside braces denote coefficient vectors whose Euclidean norms are $O_p(tr)$. The last expansion uses $S(q^\top v)=p^\top\Gamma^\top v$ and $(\hat S_j-\Gamma^\top)\gamma=G_{X,j}^{-1}C_j$. Products of the operator errors $\hat S_j-\Gamma^\top=O_p(t)$ and the second-stage coefficient errors $O_p(r)$ are $O_p(tr)$, without requiring independence between the fitted regressions.

To bound the resulting products of fold averages, let $D,E\in\{A,B,C\}$ and let $L$ be a deterministic matrix with $\|L\|_{\mathrm{op}}=O(1)$. The preceding moment bounds give
\begin{equation}\label{eq:supp-ur-products}
\begin{aligned}
    (\mathbb P_{n,a}D)^\top L(\mathbb P_{n,b}E)
    &=O_p(\sqrt d/m),\qquad a\ne b,\\
    (\mathbb P_{n,j}D)^\top L(\mathbb P_{n,j}E)
    &=\frac{E_0(D^\top LE)}{m}
      +O_p(\sqrt d/m+d/m^{3/2}).
\end{aligned}
\end{equation}
For distinct folds, independence and the covariance bounds give a second moment of order $O(d/m^2)$. Within a fold, separating terms with equal and unequal observation indices gives the displayed expectation. The unequal-index terms have variance $O(d/m^2)$, whereas the equal-index terms have variance $O(d^2/m^3)$. These bounds allow $D$ and $E$ to be dependent within an observation. We use them below with $L\in\{I,\Gamma,\Gamma^\top,\Gamma^\top\Gamma\}$, with compatible dimensions.

Projection orthogonality gives $\nu_n-\nu_0\perp\mathcal H_n$ and $\mu_n-\mu_0\perp\mathcal G_n$. Since $\bar\eta-S\bar\mu\in\mathcal H_n$, substituting the preceding regression expansions into the exact remainder identities in \eqref{eq:supp-ur-remainders} yields
\begin{align*}
    R_{X,n}^{(k),\mathrm{UR}} &=-a_n^2-A_a^\top A_b+O_p(tr^2),\\
    R_{XM,n}^{(k),\mathrm{UR}} &=-\Delta_n - (\Gamma A_b+B_a)^\top(\Gamma A_a+B_b)-\frac12(A_a+A_b)^\top(C_a+C_b) + O_p(tr^2).
\end{align*}
The within-fold products in the numerator are $B_a^\top\Gamma A_a$, $A_b^\top\Gamma^\top B_b$, and $(A_a^\top C_a+A_b^\top C_b)/2$. Their combined expectation is $2E_0(A^\top\Gamma^\top B)/m+E_0(A^\top C)/m=2\tau_n/m$. All other leading quadratic products involve averages from distinct folds and have mean zero. By \eqref{eq:supp-ur-products}, and since (S4) implies $d/m=o(1)$, we obtain
\begin{equation}\label{eq:supp-ur-bias}
\begin{aligned}
    R_{X,n}^{(k),\mathrm{UR}} &=-a_n^2+O_p(\sqrt d/m+tr^2),\\
    R_{XM,n}^{(k),\mathrm{UR}} &=-\Delta_n-\frac{2\tau_n}{m} + O_p(\sqrt d/m+tr^2).
\end{aligned}
\end{equation}
Condition (S4) also gives $\sqrt d/m+tr^2=o(n^{-1/2})$. Averaging over the three evaluation folds and using $m=n/3$ yields the remainder terms in \eqref{eq:supp-ur-series-expansion}.

It remains to establish the $L_2(P_0)$ convergence of the fitted summands. The coefficient errors of the first two regressions relative to $\nu_n$ and $\mu_n$ are $O_p(r)$. For the third regression, the coefficient error of $\hat\eta^a$ relative to $\eta_n$ is $G_{X,a}^{-1}C_a +\hat S_a\{\Gamma A_a+B_b+O_p(tr)\} =O_p(r)$. The same bound holds for the regression on fold $b$. For any coefficient vector $v$, (S2) gives $E_0\{(p^\top v)^4\}\leq Cd\|v\|^4$, with an analogous bound for $q$. Each fitted regression therefore has an $L_4$ error of order $O_p(d^{1/4}r)=O_p(d^{3/4}/\sqrt m)=o_p(1)$ relative to its series target, by (S4).

Condition (S1) implies that $\nu_0$ is bounded, while (S3) gives $\sup_n\|\nu_n\|_\infty<\infty$ and $\|\nu_n-\nu_0\|_X\to0$. Hence $\nu_n\to\nu_0$ in $L_4(P_X)$. The contraction property of conditional expectation gives $\mu_n\to\mu_0$ in $L_4(P_M)$ and $\eta_n\to\eta_0$ in $L_4(P_X)$. The fitted regressions consequently converge to their respective true functions in $L_4$. H\"older's inequality and $E_0(Y^4)<\infty$ then give $\|\hat f_r^{(k)}-(\theta_r+\varphi_{r,0})\|_{L_2(P_0)}=o_p(1)$ for each evaluation fold $k$ and $r\in\{X,XM\}$.

Combining the fitted-summand convergence with \eqref{eq:supp-ur-components} and \eqref{eq:supp-ur-bias} gives the component expansions in \eqref{eq:supp-ur-series-expansion}. Since $m=n/3$, the combined remainder is $\bar R_{XM,n}^{\mathrm{UR}}-\theta\bar R_{X,n}^{\mathrm{UR}}=-\Delta_n-6\tau_n/n+\theta a_n^2+o_p(n^{-1/2})$. Also, $\hat\theta_X\overset{p}{\to}\theta_X>0$ by (S1) and (S3). The ratio identity therefore gives $\hat\theta^{\mathrm{UR}}-\theta=\mathbb P_n\varphi_0+o_p(n^{-1/2})$ whenever $\Delta_n+6\tau_n/n-\theta a_n^2=o(n^{-1/2})$. The sufficient conditions $a_n^2=o(n^{-1/2})$ and $\tau_n=o(\sqrt n)$ follow from $\Delta_n\leq a_n^2$.
\end{proof}

When $\nu_0\in\mathcal H_n$, condition (S3) gives $\nu_n=\nu_0$, $\mu_n=\mu_0$, and $\eta_n=\eta_0$. Define $r_0(X,M):=E_0(Y\mid X,M)-\nu_0(X)$. Conditioning on $(X,M)$ in \eqref{eq:supp-ur-tau} yields
$$\tau_n=E_0\Bigl[r_0(X,M)\Bigl\{ \{\nu_0(X)-\mu_0(M)\}p_n(X)^\top\Gamma_n^\top q_n(M)+\frac12\{\mu_0(M)-\eta_0(X)\}\|p_n(X)\|^2\Bigr\}\Bigr].$$
Since $E_0\{r_0(X,M)\mid X\}=0$, this expression represents $\tau_n$ as a covariance. In particular, $r_0=0$ implies $\tau_n=0$, although the converse need not hold. When $\nu_n\ne\nu_0$, the approximation error $\nu_0-\nu_n$ also contributes to $\tau_n$. The examples below illustrate both a vanishing covariance and one that prevents an efficient root-$n$ expansion.

\subsubsection{Examples}\label{sec:supp-ur-examples}

The following examples have zero series approximation error and $d_n\asymp n^{3/5}$, but differ in the size of the covariance contribution $\tau_n$.

\paragraph*{Efficiency with slow first-stage convergence}
Let $U,V,W$ be independent uniform variables on $[0,1]$, and let $\varepsilon\sim N(0,1)$ be independent of them. Define $s(t)=1$ for $t<1/2$ and $s(t)=-1$ otherwise. Set $X=(U,V)$, $M=(U,W)$, and $Y=s(U)+s(V)+s(W)+\varepsilon$. Then $\nu_0=s(U)+s(V)$, $\mu_0=\eta_0=s(U)$, and $\theta=1/2$.

Let $K=K_n$ be even, with $K\asymp n^{3/5}$. Consider additive histogram spaces with $K$ equal-width bins per coordinate, using orthonormal bases consisting of one constant function and $K-1$ centered histogram contrasts for each coordinate. Then $d_X=d_M=2K-1$ and $\|p_n(X)\|^2=\|q_n(M)\|^2=2K-1$. The spaces satisfy (S3), and the true regression functions belong to them because $K$ is even. Hence $a_n^2=\Delta_n=0$. The remaining conditions hold, including (S4), since $d_n^3\log(2d_n)/n^2=O(n^{-1/5}\log n)\to0$.

Only the constant and the histogram contrasts for the shared coordinate $U$ have nonzero cross-moments, giving $p_n(X)^\top\Gamma_n^\top q_n(M)=K$. Also, $C_n=0$ and $Y-\nu_0(X)=s(W)+\varepsilon$. It follows that $\tau_n=K E_0[\{s(W)+\varepsilon\}s(V)]=0$, even though $E_0(Y\mid X,M)-E_0(Y\mid X)=s(W)\ne0$. Theorem~\ref{thm:supp-ur-series} therefore gives the efficient influence-function expansion for the unrestricted estimator.

We next establish the convergence rate of the first-stage OLS fits. Fix a training fold $I_j$ of size $m=n/3$, let $\mathbf P_j$ denote its OLS design matrix, and let $\hat\beta_j$ be the fitted coefficient vector. Since $\nu_0\in\mathcal H_n$, the responses satisfy $Y_i=p_n(X_i)^\top\beta+\xi_i$, where $\xi_i=s(W_i)+\varepsilon_i$. The errors $\xi_i$ are independent of $\mathbf P_j$, with mean zero, variance two, and finite fourth moment. Writing $G_{X,j}=m^{-1}\mathbf P_j^\top\mathbf P_j$, the conditional mean and variance of the squared coefficient error satisfy
$$E_0\{\|\hat\beta_j-\beta\|^2\mid\mathbf P_j\}=\frac{2}{m}\operatorname{tr}(G_{X,j}^{-1}), \qquad \operatorname{Var}_0\{\|\hat\beta_j-\beta\|^2\mid\mathbf P_j\}\leq\frac{C}{m^2}\operatorname{tr}(G_{X,j}^{-2}).$$
Since $\|G_{X,j}-I_{d_X}\|_{\mathrm{op}}=o_p(1)$ and $d_X\to\infty$, conditional Chebyshev's inequality gives $\|\hat\beta_j-\beta\|^2/(d_X/m)\overset{p}{\to}2$. By population orthonormality, $\|\hat\nu^j-\nu_0\|_X=\|\hat\beta_j-\beta\|$. Since $d_X\asymp n^{3/5}$, we have $\|\hat\nu^j-\nu_0\|_X\asymp_p n^{-1/5}$, which is not $o_p(n^{-1/4})$. The unrestricted estimator nevertheless attains its efficient root-$n$ expansion. Its ratio EIF and asymptotic variance are
$$\varphi_0(Z) = \frac12\left[ s(U)s(V)+\{s(U)-s(V)\}\{s(W)+\varepsilon\}\right], \qquad \sigma^2=\frac54>0.$$

\paragraph*{Failure due to a nonnegligible covariance term}
Let $X,U$ be independent uniform variables on $[0,1]$, and let $J\sim\operatorname{Bernoulli}(1/2)$ be independent of them. Set $M=X$ if $J=1$ and $M=U$ otherwise, and let $Y=\frac12s(X)+s(M)+\varepsilon$, where $\varepsilon\sim N(0,1)$ is independent of $(X,U,J)$ and $s$ is defined in the preceding example. Then $\nu_0=s(X)$, $\mu_0=\frac12s(M)$, $\eta_0=\frac14s(X)$, $\theta_X=1$, and $\theta=1/4$. Both conditional-expectation operators map a function $f$ on $[0,1]$ to $\{f+E_0(f(X))\}/2$.

For even $K\asymp n^{3/5}$, let $B_1,\ldots,B_K$ be equal-width bins and use the normalized histogram basis $p_{n,i}(x)=q_{n,i}(x)=\sqrt K\,1\{x\in B_i\}$. The model and spaces satisfy (S1)--(S4), and the true regression functions belong to them, so $a_n^2=\Delta_n=0$. In this case, $\Gamma_n=\frac12I_K+\frac1{2K}\mathbf1_K\mathbf1_K^\top$, giving
$$p_n(X)^\top\Gamma_n^\top q_n(M) =\frac K2\,1\{X,M\text{ belong to the same bin}\} +\frac12.$$
Also, $\|p_n(X)\|^2=K$.

Conditional on $J=1$, we have $M=X$, whereas $X$ and $M$ are independent conditional on $J=0$. Because $K$ is even, $s(X)=s(M)$ whenever $X$ and $M$ belong to the same bin. Using $Y-\nu_0(X)=s(M)-\frac12s(X)+\varepsilon$, direct calculation gives
$$E_0(A_n^\top\Gamma_n^\top B_n\mid J) =
\begin{cases}
(K+1)/8, & J=1,\\
-3/8, & J=0,
\end{cases}
\qquad E_0(A_n^\top C_n\mid J) =
\begin{cases}
K/8, & J=1,\\
5K/8, & J=0.
\end{cases}$$
Substituting these expressions into \eqref{eq:supp-ur-tau} gives $\tau_n=K/4-1/8\asymp K$. Since $a_n^2=\Delta_n=0$ and $\theta_X=1$, Theorem~\ref{thm:supp-ur-series} yields $\sqrt n(\hat\theta^{\mathrm{UR}}-\theta)=\sqrt n\,\mathbb P_n\varphi_0-{6\tau_n}/{\sqrt n}+o_p(1)$. The first term is $O_p(1)$, whereas $\tau_n/\sqrt n\asymp n^{1/10}\to\infty$. Hence $\sqrt n(\hat\theta^{\mathrm{UR}}-\theta)\overset{p}{\to}-\infty$. This example shows that independent first-stage fitting does not by itself control the covariance contribution from the subsequent regressions.

\subsection{Further properties of the estimators}\label{sec:supp-further}

This subsection gives details concerning empirical centering and variance estimation.

\paragraph*{Sample centering}
The main text adopts the convention $E_0(Y)=0$. To justify empirical centering of an outcome with an arbitrary mean, let $\lambda_0:=E_0(Y)$ denote its population mean before centering. For fixed regression functions $\nu,\mu,\eta$, define
\begin{align}
    \psi_X^\lambda(z) &:= 2\{\nu(x)-\lambda\}\{y-\lambda\} - \{\nu(x)-\lambda\}^2, \notag\\
    \psi_{XM}^\lambda(z) &:= 2\{\eta(x)-\lambda\}\{y-\lambda\} - \{\mu(m)-\lambda\}^2 + 2\{\nu(x)-\lambda\}\{\mu(m)-\eta(x)\}.
    \label{eq:sup-uncentered-scores}
\end{align}
At $\lambda=\lambda_0$, these are the component estimating expressions for the centered outcome $Y-\lambda_0$. For $r\in\{X,XM\}$, direct calculation gives $\psi_r^\lambda(z)-\psi_r^{\lambda_0}(z)=-2(\lambda-\lambda_0)(y-\lambda_0)+(\lambda-\lambda_0)^2$. With $\bar Y:=\mathbb P_nY$, we obtain $\mathbb P_n\psi_r^{\bar Y} - \mathbb P_n\psi_r^{\lambda_0} =-(\bar Y-\lambda_0)^2 =O_p(n^{-1})$. The crossed UR summands in \eqref{eq:supp-ur-summands} satisfy the same identity when $Y$ and all fitted regression functions are shifted by the same constant. The OLS series regressions in Section~\ref{sec:supp-ur} have this property because their regression spaces contain constants. Empirical outcome centering therefore changes each UR component estimator by $O_p(n^{-1})$ and leaves its first-order expansion unchanged.

For BR, let $c_0:=E_0\{b(M)\}$ and $\hat c:=\mathbb P_n b(M)$, and write $\phi_0(M):=b(M)-c_0$ and $\hat\phi(M):=b(M)-\hat c$. Denote by $\hat\gamma(\lambda,c)$ the cross-fitted moment estimator constructed using the outcome $Y-\lambda$ and the basis $b(M)-c$, with the corresponding nuisance regressions fitted on these shifted responses. Suppose these regressions are translation-equivariant, so that a constant shift in their responses produces the same shift in their fitted values. The definition of the BR moment estimator then gives
$$\hat\gamma(\bar Y,\hat c) -\hat\gamma(\lambda_0,c_0) =-(\bar Y-\lambda_0)(\hat c-c_0), \qquad \hat\Sigma(\hat c)-\hat\Sigma(c_0)=-(\hat c-c_0)(\hat c-c_0)^\top,$$
where $\hat\Sigma(c):=\mathbb P_n\{[b(M)-c][b(M)-c]^\top\}$. Since $d$ is fixed, both differences are $O_p(n^{-1})$. In particular, when $Y$ is empirically centered, replacing $\phi_0$ by $\hat\phi$ leaves $\hat\gamma$ unchanged.

Under the consistency and nonsingularity conditions for BR, these differences change the quadratic-form estimator $\hat\gamma^\top\hat\Sigma^{-1}\hat\gamma$ by $O_p(n^{-1})$. The trace correction is itself $O_p(n^{-1})$ under the same conditions. Combined with the result for the common denominator, empirical centering leaves the first-order expansion of the BR estimator unchanged, without requiring $\mu_0\in V$. For learners that are not translation-equivariant, the effect of empirical centering must be controlled separately.

\paragraph*{Variance estimation}
The influence functions targeted by the UR and BR variance estimators are $\varphi_0$ and $\varphi_{V,0}$, respectively. We establish $n^{-1}\sum_{i=1}^n\{\hat\varphi_i^{\mathrm{UR}}-\varphi_0(Z_i)\}^2=o_p(1)$ and $n^{-1}\sum_{i=1}^n\{\hat\varphi_i^{\mathrm{BR}}-\varphi_{V,0}(Z_i)\}^2=o_p(1)$. For each evaluation fold, conditional Markov's inequality converts foldwise $L_2(P_0)$ convergence of the uncentered estimating summands, constructed from nuisance fits trained outside that fold, into empirical $L_2$ convergence. Since the number of folds is fixed, the corresponding full-sample averages also converge.

For UR, the component-summand consistency condition, together with consistency of $\hat\theta_X$ and $\hat\theta_{XM}^{\mathrm{UR}}$, gives the first result. For BR, foldwise $L_2(P_0;\mathbb R^d)$ convergence of $\hat h^{(-k)}$, consistency of $\hat\gamma$, $\hat\Sigma$, and $\hat\beta$, and $E_0\{\|\phi(M)\|_2^4\}<\infty$ give empirical $L_2$ convergence of the projected numerator influence-function estimates. Combined with empirical $L_2$ consistency of the estimated denominator influence function, this gives the second result. The latter condition follows from the UR argument when the shared denominator is estimated by UR; it must be verified separately for another denominator estimator. Under the translation-equivariance condition discussed above, empirical centering does not change these limits. Cauchy--Schwarz and the law of large numbers give $\hat\sigma_{\mathrm{UR}}^2\overset{p}{\to}\sigma^2$ and $\hat\sigma_{\mathrm{BR}}^2\overset{p}{\to}\sigma_V^2$.

\paragraph*{Covariance estimation for the zero-recovery test}
In the zero-recovery experiment of Section~\ref{sec:simulation} in the main text, $\hat\alpha^{(-k)}(x)=\hat B_k^\top z_k(x)$ is a ridge regression fit, where $z_k(x)$ consists of an intercept and the main effects and pairwise products of $x$, standardized using the observations outside $I_k$. Let
$$\hat G_k:=\frac{1}{n-n_k}\sum_{i\notin I_k}z_k(X_i)z_k(X_i)^\top+\Lambda_k,\qquad \hat B_k:=\hat G_k^{-1}\frac{1}{n-n_k}\sum_{i\notin I_k}z_k(X_i)\phi(M_i)^\top,$$
where $\Lambda_k$ is a diagonal penalty matrix that leaves the intercept unpenalized. We estimate $\Omega_\gamma$ by the two-step sandwich estimator, which also accounts for the estimation of the ridge coefficients \citep{murphytopel1985,newey1994large}. Define $\hat s_k:=n_k^{-1}\sum_{j\in I_k}z_k(X_j)\{Y_j-\hat\nu^{(-k)}(X_j)\}$ and
$$\hat u_i:=\sum_{k:\,i\notin I_k}\frac{n_k}{n-n_k}\{z_k(X_i)^\top\hat G_k^{-1}\hat s_k\}\{\phi(M_i)-\hat B_k^\top z_k(X_i)\},$$
which is the contribution of observation $i$ to $\hat\gamma$ through $\hat B_1,\ldots,\hat B_K$. With $\hat h_i^{\mathrm{SW}}:=\hat h_i+\hat u_i$ and $\bar h^{\mathrm{SW}}:=n^{-1}\sum_{i=1}^n\hat h_i^{\mathrm{SW}}$, we set
$$\hat\Omega_\gamma^{\mathrm{SW}}:=\frac1n\sum_{i=1}^n(\hat h_i^{\mathrm{SW}}-\bar h^{\mathrm{SW}})(\hat h_i^{\mathrm{SW}}-\bar h^{\mathrm{SW}})^\top.$$
The estimator $\hat\gamma$ is unchanged. Since $E_0[z_k(X)\{Y-\nu_0(X)\}]=0$, $\hat s_k\overset{p}{\to}0$ whenever $\|\hat\nu^{(-k)}-\nu_0\|_X\overset{p}{\to}0$, reflecting the orthogonality of $h_\gamma$ with respect to $\alpha$. Hence, if $\hat G_k^{-1}=O_p(1)$, then $\hat\Omega_\gamma^{\mathrm{SW}}-\hat\Omega_\gamma=o_p(1)$, and Corollary~\ref{cor:zero-test} in the main text continues to hold with $\hat\Omega_\gamma^{\mathrm{SW}}$ in place of $\hat\Omega_\gamma$.

\subsection{Estimation algorithms}\label{sec:supp-algorithms}

Algorithms~\ref{alg:ur} and~\ref{alg:br} summarize the implementation procedures for the unrestricted and basis-restricted estimators developed in Sections~\ref{sec:ur} and~\ref{sec:br} of the main text, respectively.

\begin{algorithm}[htp!]
\caption{Estimating $\theta$ by the unrestricted estimator}
\label{alg:ur}
\begin{enumerate}
\item Partition $\{1,\ldots,n\}$ into three folds $I_1,I_2,I_3$ of approximately equal size.
\item For $j=1,2,3$, fit $\hat\nu^j$ on $I_j$ by regressing $Y$ on $X$.
\item For each $k=1,2,3$, let $\{a,b\}=\{1,2,3\}\setminus\{k\}$ and carry out Steps 4--5.
\item Fit $\hat\mu^a$ on $I_a$ by regressing $\hat\nu^b(X)$ on $M$, and $\hat\mu^b$ on $I_b$ by regressing $\hat\nu^a(X)$ on $M$. Then fit $\hat\eta^a$ on $I_a$ by regressing $\hat\mu^b(M)$ on $X$, and $\hat\eta^b$ on $I_b$ by regressing $\hat\mu^a(M)$ on $X$.
\item Set $\bar\nu=(\hat\nu^a+\hat\nu^b)/2$, $\bar\mu=(\hat\mu^a+\hat\mu^b)/2$, and $\bar\eta=(\hat\eta^a+\hat\eta^b)/2$. For each $i\in I_k$, evaluate the summands $\hat f_X^{(k)}(Z_i)$ and $\hat f_{XM}^{(k)}(Z_i)$ defined in \eqref{eq:supp-ur-summands}.
\item Compute
\begin{align*}
	\hat\theta_X&=\frac1n\sum_{k=1}^3\sum_{i\in I_k}\hat f_X^{(k)}(Z_i),\\
	\hat\theta_{XM}^{\mathrm{UR}}&=\frac1n\sum_{k=1}^3\sum_{i\in I_k}\hat f_{XM}^{(k)}(Z_i).
\end{align*}
Set $\hat\theta^{\mathrm{UR}}=\hat\theta_{XM}^{\mathrm{UR}}/\hat\theta_X$.
\end{enumerate}
\end{algorithm}

\begin{algorithm}[htp!]
\caption{Estimation using a finite-dimensional basis}
\label{alg:br}
\begin{enumerate}
\item Choose $b=(b_1,\ldots,b_d)^\top$ and regression methods for $\nu_0$ and $\alpha_0$. Set $\phi(M_i):=b(M_i)-\bar b$, where $\bar b:=\mathbb P_n b(M)$.
\item Partition the observations into $K$ folds $I_1,\ldots,I_K$. For each $k$, fit $\hat\nu^{(-k)}$ by regressing $Y$ on $X$ and $\hat\alpha^{(-k)}$ by regressing $\phi(M)$ on $X$, using observations outside $I_k$.
\item For each $i\in I_k$, compute
$$ \hat h_i=\hat\nu^{(-k)}(X_i)\phi(M_i)+\hat\alpha^{(-k)}(X_i)\{Y_i-\hat\nu^{(-k)}(X_i)\}. $$
Set
\begin{align*}
	\hat\gamma&:=\frac1n\sum_{i=1}^n\hat h_i,\\
	\hat\Sigma&:=\frac1n\sum_{i=1}^n\phi(M_i)\phi(M_i)^\top,\\
	\hat\beta&:=\hat\Sigma^{-1}\hat\gamma.
\end{align*}
\item Set
\begin{align*}
	\hat\xi_i&:=\hat h_i-\phi(M_i)\phi(M_i)^\top\hat\beta,\\
	\hat\Omega_\xi&:=\frac1n\sum_{i=1}^n\hat\xi_i\hat\xi_i^\top.
\end{align*}
\item Estimate $\theta_X$ using the unrestricted denominator estimator or another efficient estimator. Compute
\begin{align*}
	\hat\theta_{XV}^{\mathrm{BR}}&:=\hat\gamma^\top\hat\Sigma^{-1}\hat\gamma-\frac1n\operatorname{tr}(\hat\Sigma^{-1}\hat\Omega_\xi),\\
	\hat\theta^{\mathrm{BR}}&:=\frac{\hat\theta_{XV}^{\mathrm{BR}}}{\hat\theta_X}.
\end{align*}
\end{enumerate}
\end{algorithm}

\section{Simulation Studies}\label{sec:supp-simulation}

\subsection{Comparison with plug-in estimators}\label{sec:sim-accuracy}
We examine the finite-sample performance of the unrestricted (UR) and basis-restricted (BR) estimators from Sections~\ref{sec:ur} and~\ref{sec:br} of the main text, respectively. We compare each with a plug-in estimator that uses the same regression fits without any bias correction.

For each observation, let $X,U\sim N_3(0,I_3)$ and $\varepsilon\sim N(0,1)$ be mutually independent, and set
\begin{equation}\label{eq:sim-3d}
Y=\sqrt{0.75}\,L(X)+\sqrt{0.25}\,Q(X)+\varepsilon,\qquad M_j=rX_j+\sqrt{1-r^2}\,U_j\ (j=1,2),\quad M_3=U_3,
\end{equation}
where $L(x)=(x_1+x_2)/\sqrt{2}$, $Q(x)=\sin(1.5x_3)/[\{1-\exp(-4.5)\}/2]^{1/2}$, and $0<r<1$. The candidate measures the first two coordinates of $X$ with correlation $r$ and carries no information about the third. The resulting regression functions are $\nu_0(x)=\sqrt{0.75}L(x)+\sqrt{0.25}Q(x)$ and $\mu_0(m)=\sqrt{0.75}\,rL(m)$, so that $\theta_X=1$ and $\theta=0.75r^2$. We set $r=(\theta/0.75)^{1/2}$ to obtain $\theta\in\{0.1,0.3,0.5,0.7\}$ and consider sample sizes $n\in\{200,500,1000,2000,3000,4000,5000\}$. For each combination of $n$ and $\theta$, we run 500 Monte Carlo replications.

We compute the UR and BR estimators using Algorithms~\ref{alg:ur} and~\ref{alg:br}, respectively. In both procedures, we estimate $\nu_0$ using either local quadratic regression \citep{cleveland1988} or kernel ridge regression with a Matérn-$5/2$ kernel \citep{murphy2012}. Under appropriate smoothness and tuning conditions, standard $L_2$ convergence rates for regression in three dimensions are $n^{-1/3}$ for local quadratic regression under third-order smoothness and $n^{-4/11}$ for Matérn-$5/2$ kernel ridge regression under the corresponding Sobolev model \citep{stone1982,tuo2020}. Both rates are faster than $n^{-1/4}$. For the UR estimator, we use the same regression method to estimate $\mu_0$ and $\eta_0$. Within each training sample, we select the span for local quadratic regression by 5-fold cross-validation and jointly select the length scale of the Matérn kernel and the ridge penalty by minimizing the leave-one-out prediction error. We report results for both regression methods. For the BR estimator, we use the basis $b(M)=(M_1,M_2,M_3,M_1M_2,M_1M_3,M_2M_3)^\top$, whose centered span $V$ contains $\mu_0$, so that $\theta_V=\theta$. We estimate $\alpha_0(x)=E_0\{\phi(M)\mid X=x\}$ by multivariate ridge regression of $\phi(M)$ on the main effects and pairwise products of $X$.

We denote the plug-in estimators by UR-PI and BR-PI. The UR-PI estimator is $\hat\theta^{\mathrm{UR\text{-}PI}} := \mathbb P_n\{\bar\mu(M)^2\} / \mathbb P_n\{\bar\nu(X)^2\}$, where, for $i\in I_k$, $\bar\nu(X_i)$ and $\bar\mu(M_i)$ are the averages of the fits from the two training folds defined in Section~\ref{sec:ur} of the main text. The BR-PI estimator is
$$\hat\theta^{\mathrm{BR\text{-}PI}} := \frac{(\hat\gamma^{\mathrm{naive}})^\top\hat\Sigma^{-1}\hat\gamma^{\mathrm{naive}}}{\mathbb P_n\{\bar\nu(X)^2\}}, \qquad \hat\gamma^{\mathrm{naive}} := \frac{1}{n}\sum_{k=1}^K\sum_{i\in I_k}\hat\nu^{(-k)}(X_i)\phi(M_i),$$
with $\hat\Sigma$ and $\hat\nu^{(-k)}$ from Algorithm~\ref{alg:br}. Relative to the BR estimator, it omits the correction term $\hat\alpha(X)\{Y-\hat\nu(X)\}$ in the estimator of $\gamma_0$ and the trace correction in the BR numerator estimator, and it uses the same denominator as UR-PI.

For each estimator and each combination of $n$ and $\theta$, we report the Monte Carlo bias, variance, and root mean squared error (RMSE) of the estimates. We also report the coverage of nominal 95\% Wald intervals for $\theta$ under both nuisance-regression methods. In each replication, the UR and BR intervals are $\hat\theta^{\mathrm{UR}}\pm z_{0.975}\hat\sigma_{\mathrm{UR}}/\sqrt n$ and $\hat\theta^{\mathrm{BR}}\pm z_{0.975}\hat\sigma_{\mathrm{BR}}/\sqrt n$, where $\hat\sigma_{\mathrm{UR}}^2$ and $\hat\sigma_{\mathrm{BR}}^2$ are the variance estimators in Corollaries~\ref{cor:ur-inference} and~\ref{cor:br-inference} of the main text, respectively. Since the basis contains $\mu_0$ in this experiment, both intervals target $\theta$. Point estimates and interval endpoints are not truncated to $[0,1]$.

\begin{figure}[htp!]
    \centering
    \includegraphics[width=1\linewidth]{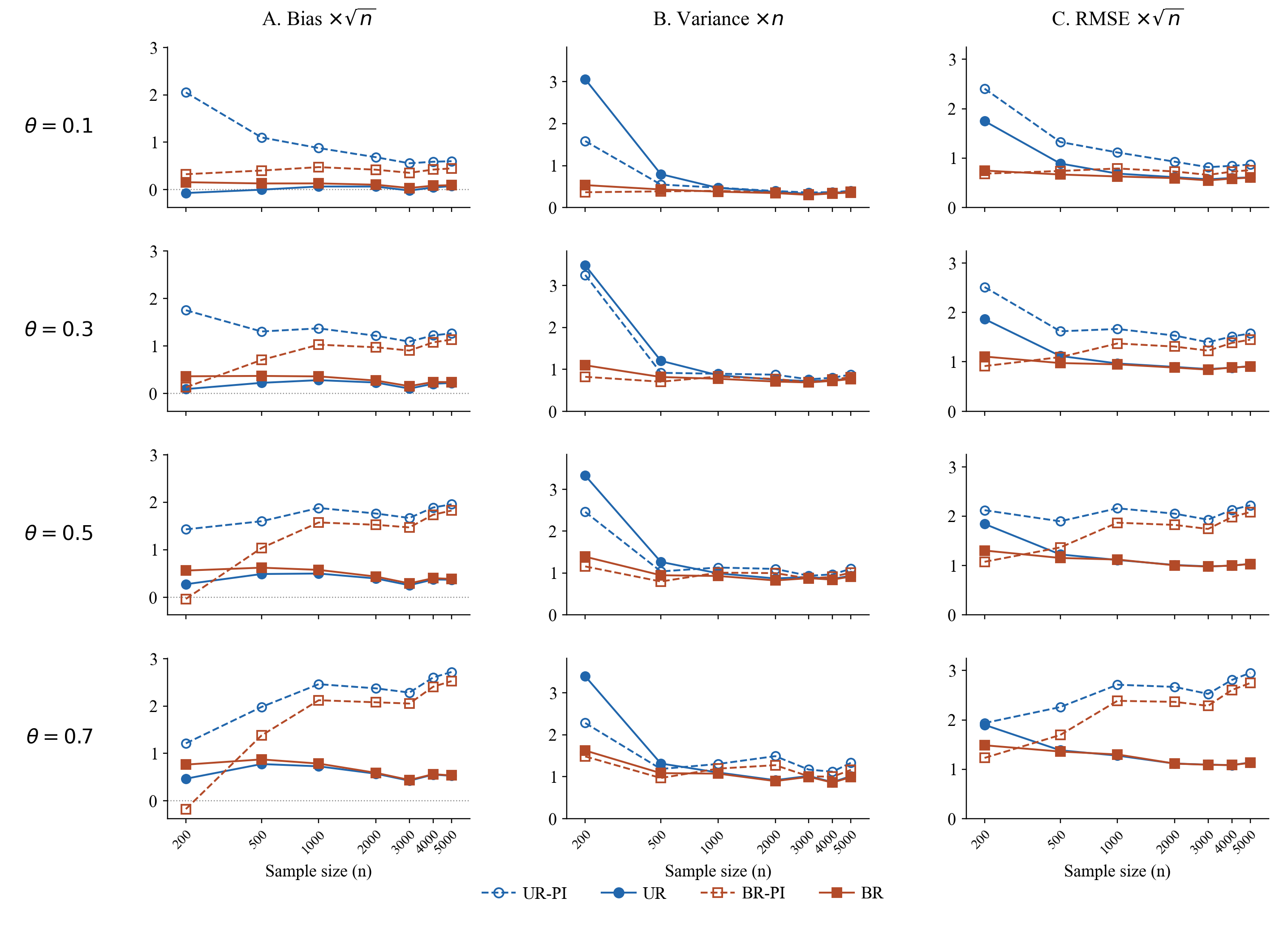}
    \caption{\small Finite-sample performance of the UR and BR estimators and their plug-in counterparts, with regression functions estimated by local quadratic regression. Columns show $\sqrt{n}$ times the Monte Carlo bias, $n$ times the Monte Carlo variance, and $\sqrt{n}$ times the RMSE; rows correspond to values of $\theta$. Horizontal dotted lines indicate zero bias. Results are based on 500 Monte Carlo replications.}
    \label{fig:sim-correction}
\end{figure}

\begin{figure}[htp!]
    \centering
    \includegraphics[width=1\linewidth]{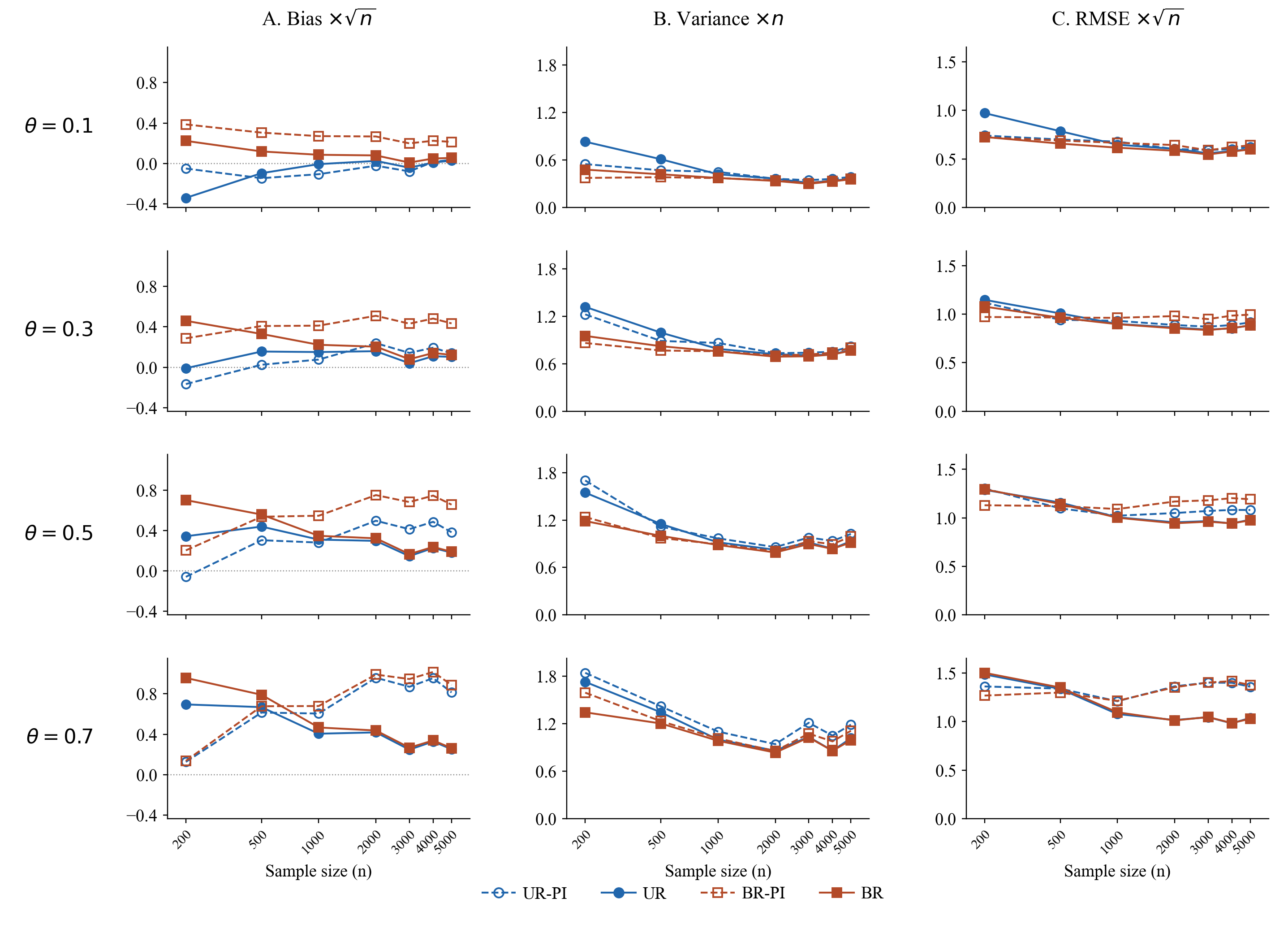}
    \caption{\small Finite-sample performance of the UR and BR estimators and their plug-in counterparts, with regression functions estimated by Mat\'ern-$5/2$ kernel ridge regression. Panel layout, scaling, and Monte Carlo replication counts are as in Figure~\ref{fig:sim-correction}.}
    \label{fig:sim-krr}
\end{figure}

Figures~\ref{fig:sim-correction} and~\ref{fig:sim-krr} show that the bias corrections generally reduce finite-sample bias, particularly at larger sample sizes. With local quadratic regression, for $n\geq500$, the biases of UR-PI and BR-PI are larger than those of the UR and BR estimators, and the difference persists at the largest sample sizes, where the plug-in biases increase with $\theta$. This pattern is consistent with the term in the plug-in errors that is linear in the errors of the fitted regression functions; because UR-PI and BR-PI omit the correction terms, this term remains and is generally not $o_p(n^{-1/2})$. Because the four estimators have comparable variances for $n\geq500$, the UR and BR estimators also have smaller RMSE than their plug-in counterparts at these sample sizes. At $n=200$, BR-PI has a smaller RMSE than BR, whereas the RMSE of UR is comparable to or smaller than that of UR-PI. With kernel ridge regression, the qualitative patterns are similar, although the plug-in biases are smaller than with local quadratic regression. For $n\geq2000$, BR-PI has larger bias than BR for every $\theta$, while UR-PI has larger bias than UR for $\theta\geq0.5$. At $n=200$, however, the plug-in estimators have smaller RMSE, particularly for larger values of $\theta$.

As $n$ increases, the variances of the UR and BR estimators agree with the asymptotic theory. The variances of the two estimators become nearly equal, consistent with Theorems~\ref{thm:ur} and~\ref{thm:br} of the main text, under which both attain the nonparametric efficiency bound. This common variance increases with $\theta$ and is smallest for $\theta=0.1$, in line with Remark~\ref{rem:degenerate} of the main text, under which the bound equals zero at $\theta=0$. When the basis contains $\mu_0$, the BR estimator has lower variance than the UR estimator at small $n$. With local quadratic regression, at the smallest sample sizes, the variance of the UR estimator exceeds that of the BR estimator and is at least as large as that of UR-PI. Those differences may result from the regressions on estimated responses in the UR estimator, which the BR estimator does not require.

\begin{table}[htbp]
\centering
\caption{Empirical coverage probabilities of nominal 95\% Wald confidence intervals for $\theta$ in the three-dimensional simulation. Results are based on 500 Monte Carlo replications per setting.}
\label{tab:sim-coverage}

\begingroup
\renewcommand{\baselinestretch}{1}
\fontsize{9}{11}\selectfont
\setlength{\tabcolsep}{4pt}
\renewcommand{\arraystretch}{1.10}

\begin{tabular*}{\textwidth}{@{\extracolsep{\fill}}rcccccccc@{}}
\toprule
& \multicolumn{2}{c}{$\theta=0.1$}
& \multicolumn{2}{c}{$\theta=0.3$}
& \multicolumn{2}{c}{$\theta=0.5$}
& \multicolumn{2}{c}{$\theta=0.7$} \\
\cmidrule(lr){2-3}
\cmidrule(lr){4-5}
\cmidrule(lr){6-7}
\cmidrule(l){8-9}
$n$ & UR & BR & UR & BR & UR & BR & UR & BR \\
\midrule

\multicolumn{9}{@{}l}{\textit{A. Local quadratic regression}} \\
\addlinespace[2pt]
200  & 0.924 & 0.956 & 0.926 & 0.936 & 0.920 & 0.920 & 0.886 & 0.886 \\
500  & 0.900 & 0.932 & 0.904 & 0.908 & 0.864 & 0.846 & 0.784 & 0.764 \\
1000 & 0.934 & 0.934 & 0.916 & 0.902 & 0.864 & 0.844 & 0.780 & 0.774 \\
2000 & 0.948 & 0.946 & 0.926 & 0.920 & 0.904 & 0.902 & 0.860 & 0.862 \\
3000 & 0.948 & 0.952 & 0.942 & 0.940 & 0.912 & 0.900 & 0.874 & 0.872 \\
4000 & 0.940 & 0.944 & 0.934 & 0.922 & 0.894 & 0.896 & 0.872 & 0.860 \\
5000 & 0.936 & 0.940 & 0.928 & 0.928 & 0.892 & 0.906 & 0.852 & 0.858 \\

\addlinespace[6pt]
\multicolumn{9}{@{}l}{\textit{B. Mat\'ern-$5/2$ kernel ridge regression}} \\
\addlinespace[2pt]
200  & 0.734 & 0.934 & 0.854 & 0.896 & 0.834 & 0.850 & 0.760 & 0.772 \\
500  & 0.830 & 0.924 & 0.878 & 0.924 & 0.858 & 0.858 & 0.800 & 0.802 \\
1000 & 0.902 & 0.934 & 0.900 & 0.914 & 0.888 & 0.912 & 0.876 & 0.882 \\
2000 & 0.934 & 0.950 & 0.936 & 0.940 & 0.928 & 0.920 & 0.906 & 0.914 \\
3000 & 0.944 & 0.954 & 0.938 & 0.948 & 0.912 & 0.914 & 0.902 & 0.896 \\
4000 & 0.936 & 0.948 & 0.938 & 0.938 & 0.926 & 0.928 & 0.916 & 0.918 \\
5000 & 0.932 & 0.942 & 0.934 & 0.942 & 0.918 & 0.934 & 0.914 & 0.914 \\
\bottomrule
\end{tabular*}
\endgroup
\end{table}

Table~\ref{tab:sim-coverage} shows that coverage tends to improve at larger sample sizes, although not monotonically. With local quadratic regression, the coverage of both intervals lies approximately between 0.92 and 0.95 for $\theta\leq0.3$ when $n\geq2000$. For $\theta=0.5$ and $0.7$, coverage remains below the nominal level, at about 0.90 and 0.86 at the largest sample sizes, and is lowest at $n=500$ and $1000$. This pattern is consistent with the bias of the UR and BR estimators in Figure~\ref{fig:sim-correction}, which is larger for larger $\theta$ and, relative to the standard deviation, largest at these sample sizes. With kernel ridge regression, coverage generally increases with $n$ and lies between 0.91 and 0.95 at $n=5000$ for all values of $\theta$. At $n=200$, the BR intervals have coverage at least as high as the UR intervals in every setting. The difference is largest with kernel ridge regression at $\theta=0.1$, where the coverage is 0.934 for BR and 0.734 for UR; in this setting, the UR estimator also exhibits particularly large scaled bias and variance in Figure~\ref{fig:sim-krr}.

We next examine the sensitivity of UR and BR to nuisance-regression methods in a 20-dimensional setting with irrelevant predictors and interactions. Let $X,U\sim N_{20}(0,I_{20})$ and $\varepsilon\sim N(0,1)$ be mutually independent, and set
$$Y=\sqrt{0.4}\,L_{20}(X)+\sqrt{0.6}\,H_{20}(X)+\varepsilon, \qquad M=rX+\sqrt{1-r^2}\,U,$$
where $L_{20}(x):=\sum_{j=1}^{10}x_j/\sqrt{10}$, $H_{20}(x):=\sum_{k=1}^{5}x_{2k-1}x_{2k}/\sqrt{5}$, and $0<r<1$. The outcome depends on the first ten coordinates of $X$ through ten linear terms and five disjoint pairwise interactions; the remaining ten coordinates are irrelevant. The regression functions are $\nu_0(x)=\sqrt{0.4}\,L_{20}(x)+\sqrt{0.6}\,H_{20}(x)$ and $\mu_0(m)=\sqrt{0.4}\,rL_{20}(m)+\sqrt{0.6}\,r^2H_{20}(m)$. Here $\theta_X=1$ and $\theta=0.4r^2+0.6r^4$. We choose $r$ to obtain $\theta=0.5$ and consider $n\in\{1000,2000,\ldots,8000\}$, with 500 Monte Carlo replications at each sample size.

We compare four regression methods: ordinary least squares (OLS), a generalized additive model (GAM), XGBoost, and a multilayer perceptron (MLP). For UR, we use the same method for all three sequential regressions. OLS includes an intercept and the 30 features $z_1,\ldots,z_{20},z_1z_2,z_3z_4,\ldots,z_{19}z_{20}$ of an input $z\in\mathbb R^{20}$. Their span contains $\nu_0$, $\mu_0$, and $\eta_0$, while the main effects and interactions involving the last ten coordinates introduce irrelevant predictors. OLS is therefore correctly specified and serves as a benchmark. The GAM allows smooth univariate main effects and bivariate interactions. Within each training sample, we select terms by fitting a lasso to spline expansions of the candidate terms, with the penalty chosen by 5-fold cross-validation. We then fit the selected main effects using cubic regression splines and the interactions using tensor-product smooths. Smoothing parameters, including shrinkage penalties for the selected terms, are estimated by restricted maximum likelihood. To avoid overparameterized fits at smaller sample sizes, we limit the total number of basis functions according to the training sample size. XGBoost uses depth-three boosted trees with a learning rate of 0.01. The MLP has two hidden layers with 128 and 64 units, SiLU activations, and a linear output. The XGBoost and MLP configurations are selected in pilot simulations conducted separately from the reported replications and held fixed across sample sizes and regression stages.

For BR, we estimate $\nu_0$ using the same four regression methods and take the 30 OLS features evaluated at $M$ as the basis $b(M)$. The centered basis spans $\mu_0$, so $\theta_V=\theta$ and $\theta_{XV}=\theta_{XM}$. We estimate $\alpha_0(x)=E_0\{\phi(M)\mid X=x\}$ by multivariate ridge regression of $\phi(M)$ on the 30 OLS features of $X$.

Unlike the three-dimensional experiment, we focus on bias in the numerator, denominator, and their ratio. We also consider the corresponding plug-in estimators, UR-PI and BR-PI. For each evaluation fold, let $\bar\nu$ and $\bar\mu$ denote the averages of the fitted regressions from the two training folds. UR-PI uses $\mathbb P_n\{\bar\mu(M)^2\}$ and $\mathbb P_n\{\bar\nu(X)^2\}$ as its numerator and denominator. BR-PI uses the quadratic form based on the uncorrected cross-fitted moment $\mathbb P_n\{\hat\nu(X)\phi(M)\}$, with $\hat\nu$ evaluated out of fold, and omits the moment and trace corrections. It uses the same plug-in denominator as UR-PI.

\begin{figure}[htp!]
    \centering
    \includegraphics[width=\linewidth]{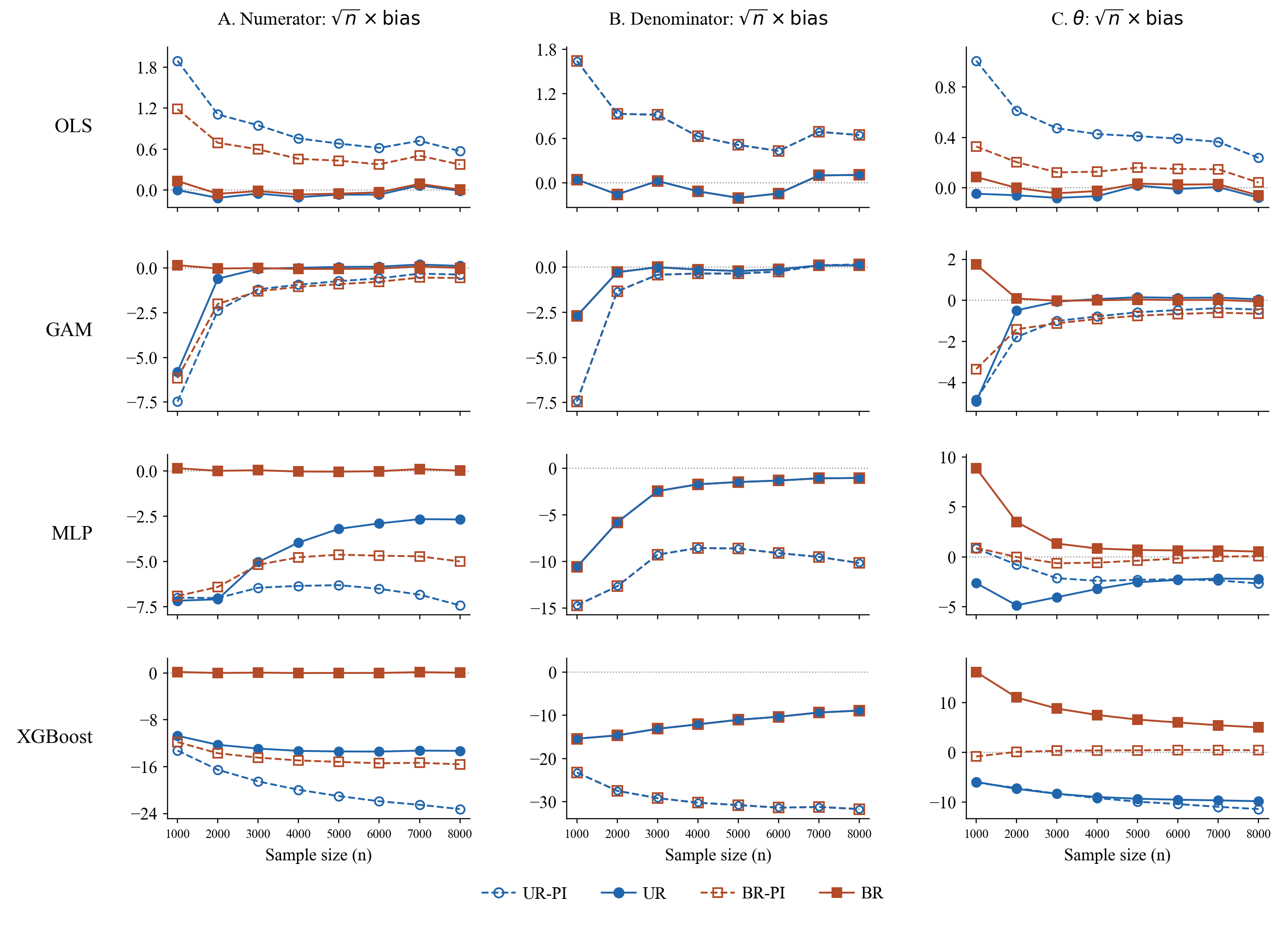}
    \caption{Bias of the unrestricted (UR) and basis-restricted (BR) estimators and their plug-in counterparts (UR-PI and BR-PI) in the 20-dimensional simulation with $\theta=0.5$. Rows correspond to the four regression methods. Columns show $\sqrt n$ times the Monte Carlo bias of the estimated numerator $\theta_{XM}$, denominator $\theta_X$, and signal recovery coefficient $\theta$, respectively. The BR numerator targets $\theta_{XV}=\theta_{XM}$ under this simulation design. Results are based on 500 Monte Carlo replications at each sample size.}
    \label{fig:sim-nuisance}
\end{figure}

Figure~\ref{fig:sim-nuisance} reports the Monte Carlo biases of the estimators of $\theta_{XM}$, $\theta_X$, and $\theta$, each multiplied by $\sqrt n$. For BR and BR-PI, the estimated numerator is the projected numerator $\theta_{XV}$, which equals $\theta_{XM}$ in this experiment. UR and BR use the same corrected denominator $\hat\theta_X$, obtained by averaging the crossed summand $\hat f_X^{(k)}$ in \eqref{eq:supp-ur-summands}. UR-PI and BR-PI share the plug-in denominator $\mathbb P_n\{\bar\nu(X)^2\}$. The corresponding curves therefore coincide in the denominator column.

The BR numerator has little bias across the four regression methods and sample sizes. This pattern is consistent with the orthogonalized moment used to estimate $\gamma_0$, whose conditional bias involves a product of nuisance-regression errors. Since the BR numerator bias is small, the bias of the resulting coefficient is largely associated with estimation of the common denominator. With OLS, and with GAM for $n\geq3000$, the denominator and both corrected coefficient estimators have small biases. Under XGBoost and MLP, $\hat\theta_X$ underestimates $\theta_X$, while the BR numerator remains nearly unbiased. The resulting BR coefficient exhibits positive bias, which decreases with sample size.

The crossed denominator remainder in \eqref{eq:supp-ur-remainders} has expectation $-\langle b_\nu^a,b_\nu^b\rangle_X$, where $b_\nu^j(x):=E\{\hat\nu^j(x)\}-\nu_0(x)$ is the bias of the first-stage regression fitted on fold $j$. This expectation is negative when the two fits have similar nonzero biases, providing a possible explanation for the observed denominator bias. Under XGBoost and MLP, the UR numerator also exhibits bias, suggesting that the remainder terms involving regressions on estimated responses may be nonnegligible.

The plug-in estimators exhibit bias in both the numerator and denominator under all four methods. Even with correctly specified OLS, the scaled biases of the plug-in numerators decrease slowly and remain away from zero at the largest sample sizes. Under XGBoost and MLP, BR-PI has relatively small bias for $\theta$ because its numerator and denominator are both underestimated and the errors partly offset each other. This cancellation is not guaranteed by the construction of BR-PI and does not occur in the three-dimensional experiment above, where BR-PI overestimates $\theta$ at larger sample sizes. The component-wise results illustrate how a small bias in the estimated ratio can conceal appreciable biases in its numerator and denominator.

\subsection{Testing zero recovery}

We next examine the type I error and power of the test based on $T_{\mathrm{zero}}$ from Section~\ref{sec:br} of the main text. We consider two settings that differ in the dependence between $X$ and $M$ under $H_0$. In both settings, $X,U\sim N_3(0,I_3)$ and $\varepsilon\sim N(0,1)$ are mutually independent. The sample sizes are $n\in\{1000,2000,5000\}$, and $\theta\in\{0,0.001,0.005,0.01,0.02,0.05,0.1\}$. For each setting and each combination of $n$ and $\theta$, we use 10,000 Monte Carlo replications.

The first setting uses the model in \eqref{eq:sim-3d}, allowing $r=0$. Under $H_0$, $r=0$, so $M=U$ is independent of both $X$ and $Y$. In contrast, the second setting allows $X$ and $M$ to be dependent even under $H_0$. We set
$$ Y = X_1\{\sqrt{0.4}+\sqrt{0.3}\,X_2+\sqrt{0.3}\,X_3\} +\varepsilon, $$
$M_1=tX_1+\sqrt{1-t^2}\,U_1$, and $M_j=aX_j+\sqrt{1-a^2}\,U_j$ for $j=2,3$, where $a=0.7$ and $0\leq t<1$. Here, $\theta_X=1$ and $\mu_0(m) = t m_1\{\sqrt{0.4}+\sqrt{0.3}\,a(m_2+m_3)\}$, so $\theta = t^2(0.4+0.6a^2) = 0.694t^2$, and we set $t=\sqrt{\theta/0.694}$ to attain each value of $\theta$. At $t=0$, $\mu_0(M)=0$, but $M$ depends on $X$ through its second and third coordinates and on $Y$ through the conditional variance of $Y$ given $M$.

In both settings, we use the basis $b(M)=(M_1,M_2,M_3,M_1M_2,M_1M_3,M_2M_3)^\top$ from the preceding three-dimensional experiment, whose centered span contains $\mu_0$ for all values of $\theta$. We compute $T_{\mathrm{zero}}$ using the BR procedure of Section~\ref{sec:br} of the main text, with $K=3$ folds and $Y$ centered at its sample mean. We estimate $\nu_0$ using either local quadratic regression or Mat\'ern-$5/2$ kernel ridge regression, taking $\hat\nu^{(-k)}$ as the average of the two fits on the folds other than $I_k$. For the test statistic, we replace $\hat\Omega_\gamma$ by a two-step sandwich estimator that also accounts for the estimation of the ridge coefficients in $\hat\alpha^{(-k)}$ \citep{murphytopel1985,newey1994large}; this estimator is asymptotically equivalent to $\hat\Omega_\gamma$. Within each replication, the same draws of $(X,U,\varepsilon)$, fold assignments, and fits of $\nu_0$ are used for all values of $\theta$ under each regression method. We reject $H_0$ when $T_{\mathrm{zero}}$ exceeds the $0.95$ quantile of $\chi^2_6$, so the rejection rate estimates the type I error at $\theta=0$ and the power at $\theta>0$.

\begin{table}[bp]
\centering
\caption{Rejection rates of the test based on $T_{\mathrm{zero}}$ at the nominal 5\% level, using local quadratic regression or Mat\'ern-$5/2$ kernel ridge regression for $\nu_0$ and the two-step sandwich covariance estimator. Under $H_0$, $M$ is independent of $(X,Y)$ in the first setting and depends on both $X$ and $Y$ in the second. Results are based on 10,000 Monte Carlo replications per setting. Monte Carlo standard errors, $\{\hat p(1-\hat p)/10{,}000\}^{1/2}$ for a rejection rate $\hat p$, are at most 0.005 and about 0.002 at the nominal level.}
\label{tab:zero-recovery}

\begingroup
\renewcommand{\baselinestretch}{1}
\fontsize{9}{11}\selectfont
\setlength{\tabcolsep}{4pt}
\renewcommand{\arraystretch}{1.10}

\begin{tabular*}{\textwidth}{@{\extracolsep{\fill}}rcccccc@{}}
\toprule
& \multicolumn{3}{c}{Independence-null setting}
& \multicolumn{3}{c}{Dependent-null setting} \\
\cmidrule(lr){2-4}
\cmidrule(l){5-7}
$\theta$ & $n=1000$ & $n=2000$ & $n=5000$
& $n=1000$ & $n=2000$ & $n=5000$ \\
\midrule

\multicolumn{7}{@{}l}{\textit{A. Local quadratic regression}} \\
\addlinespace[2pt]
0     & 0.0450 & 0.0494 & 0.0502 & 0.0410 & 0.0433 & 0.0471 \\
0.001 & 0.0862 & 0.1445 & 0.3413 & 0.0638 & 0.0958 & 0.1979 \\
0.005 & 0.3253 & 0.6476 & 0.9809 & 0.1874 & 0.3856 & 0.8304 \\
0.010 & 0.6411 & 0.9435 & 0.9999 & 0.3698 & 0.7211 & 0.9935 \\
0.020 & 0.9410 & 0.9999 & 1.0000 & 0.7018 & 0.9698 & 1.0000 \\
0.050 & 0.9999 & 1.0000 & 1.0000 & 0.9901 & 1.0000 & 1.0000 \\
0.100 & 1.0000 & 1.0000 & 1.0000 & 1.0000 & 1.0000 & 1.0000 \\

\addlinespace[6pt]
\multicolumn{7}{@{}l}{\textit{B. Mat\'ern-$5/2$ kernel ridge regression}} \\
\addlinespace[2pt]
0     & 0.0455 & 0.0501 & 0.0498 & 0.0410 & 0.0446 & 0.0505 \\
0.001 & 0.0856 & 0.1460 & 0.3386 & 0.0633 & 0.0954 & 0.1983 \\
0.005 & 0.3209 & 0.6517 & 0.9797 & 0.1881 & 0.3875 & 0.8333 \\
0.010 & 0.6335 & 0.9442 & 0.9999 & 0.3694 & 0.7218 & 0.9926 \\
0.020 & 0.9348 & 0.9998 & 1.0000 & 0.7020 & 0.9700 & 1.0000 \\
0.050 & 0.9999 & 1.0000 & 1.0000 & 0.9905 & 1.0000 & 1.0000 \\
0.100 & 1.0000 & 1.0000 & 1.0000 & 1.0000 & 1.0000 & 1.0000 \\
\bottomrule
\end{tabular*}
\endgroup
\end{table}

Table~\ref{tab:zero-recovery} shows that the empirical type I error rates are close to the nominal level in both settings under either nuisance-regression method, including the second setting, in which $M$ depends on both $X$ and $Y$ under $H_0$. With Monte Carlo standard errors of about 0.002 at the nominal level, the rejection rates of 0.0410--0.0505 in the second setting indicate that the test is slightly conservative in some cases. Power increases with $n$ and $\theta$ and is generally lower in the second setting for the same $\theta$. At $n=5000$, the test rejects in more than 80\% of replications for $\theta\geq0.005$ in both settings, but its power at $\theta=0.001$ is at most about 0.34. The rejection rates are nearly identical under local quadratic regression and kernel ridge regression, indicating that the results are not sensitive to the choice between these two nuisance-regression methods.

\section{ADNI Application}\label{sec:supp-adni}

\subsection{Measurements and analysis procedures}\label{sec:supp-adni-methods}

We provide details of the measurements, analytic samples, and estimation procedures for the ADNI application in Section~\ref{sec:applications} of the main text. Table~\ref{tab:adni-measurements} summarizes the four biological reference panels and eight individual candidate measurements. The amyloid PET and FDG-PET references are univariate, whereas the tau PET and CSF references each contain two measurements. Plasma p-tau217, A$\beta$42, and A$\beta$40 were measured using Fujirebio assays; plasma GFAP and NfL were measured using Quanterix assays; and CSF biomarkers were measured using Roche Elecsys assays. FAQ assesses instrumental activities of daily living through informant report.

\begin{table}[htbp]
\centering
\caption{\small Reference panels and eight individual candidate measurements in ADNI. Boldface indicates the reference components used in the AUC and Spearman correlation benchmarks.}
\label{tab:adni-measurements}
\footnotesize
\setlength{\tabcolsep}{2pt}
\begin{tabularx}{\columnwidth}{
    @{}
    >{\raggedright\arraybackslash}p{0.05\columnwidth}
    >{\raggedright\arraybackslash}p{0.14\columnwidth}
    >{\raggedright\arraybackslash}p{0.35\columnwidth}
    Y
    @{}
}
\toprule
Role & Panel       & Measurement                               & Definition                                                                                                                                       \\ \midrule
$X$  & Amyloid PET & \textbf{Centiloid}                        & Cortical amyloid burden on the Centiloid scale.                                                                                                  \\
     & Tau PET     & \textbf{Meta-temporal flortaucipir SUVR}  & Non-PVC meta-temporal SUVR.                                                                                                                      \\
     &             & Entorhinal flortaucipir SUVR              & Non-PVC entorhinal SUVR.                                                                                                                         \\
     & CSF         & \textbf{A$\beta$42}                       & $\log(\mathrm{A}\beta42)$.                                                                                                                       \\
     &             & p-tau181/A$\beta$42                       & $\log(\mathrm{p\text{-}tau181}/\mathrm{A}\beta42)$.                                                                                              \\
     & FDG-PET     & \textbf{Normalized meta-ROI SUVR}         & FDG uptake in the AD-signature composite region normalized by pons/vermis uptake.                                                                \\ \midrule
$M$  & Plasma      & p-tau217/A$\beta$42                       & $\log(\mathrm{p\text{-}tau217}/\mathrm{A}\beta42)$.                                                                                              \\
     &             & p-tau217                                  & $\log(\mathrm{p\text{-}tau217})$.                                                                                                                \\
     &             & A$\beta$42/A$\beta$40                     & $\log(\mathrm{A}\beta42/\mathrm{A}\beta40)$.                                                                                                     \\
     &             & GFAP                                      & $\log(\mathrm{GFAP})$.                                                                                                                           \\
     &             & NfL                                       & $\log(\mathrm{NfL})$.                                                                                                                            \\
     & MRI         & ICV-adjusted bilateral hippocampal volume & Sum of left and right hippocampal volumes divided by ICV.                                                                                        \\
     &             & AD-signature cortical-thickness meta-ROI  & Equally weighted mean of left and right cortical thickness in the entorhinal, middle temporal, and inferior parietal regions (six measurements). \\
     & FAQ         & FAQ total score                           & Functional Activities Questionnaire total score on its original scale.                                                                           \\ \bottomrule
\end{tabularx}
\vspace{3pt}
\begin{minipage}{\linewidth}
\footnotesize
A$\beta$42 and A$\beta$40 denote amyloid-$\beta$42 and amyloid-$\beta$40; p-tau181 and p-tau217, phosphorylated tau 181 and 217; GFAP, glial fibrillary acidic protein; NfL, neurofilament light; ICV, intracranial volume; AD, Alzheimer's disease; ROI, region of interest; PVC, partial volume correction; and SUVR, standardized uptake value ratio.
\end{minipage}
\end{table}

We conduct cross-sectional analyses using baseline reference measurements from ADNI-1, ADNI-GO, ADNI-2, ADNI-3, and ADNI-4, with at most one observation per participant in each analysis. For each candidate, we use the assessment closest to the reference date within $\pm 6$ months and the CDR-SB score from the screening visit within the same window. Within each reference analysis, we evaluate all eight candidates in the same complete-case sample. The resulting samples include 512 participants for amyloid PET, 433 for tau PET, 341 for CSF, and 268 for FDG-PET.

We estimate signal recovery using the unrestricted (UR) and basis-restricted (BR) estimators, following Algorithms~\ref{alg:ur} and~\ref{alg:br}, respectively. For the UR estimator, we fit each nuisance regression using Super Learner \citep{vanderlaan2007}, implemented with the \texttt{SuperLearner} R package. Our learner library consists of highly adaptive lasso, a generalized additive model with smooth terms, elastic-net regression on spline-expanded predictors, and support vector regression with a radial basis function kernel, implemented using the \texttt{hal9001}, \texttt{gam}, \texttt{glmnet}, and \texttt{e1071} packages, respectively. Within each training sample, we select the convex combination of learners minimizing squared-error loss by 5-fold cross-validation. For the BR estimator, we use the same Super Learner library to estimate $\nu_0$. We specify a cubic B-spline basis with three degrees of freedom for each plasma or MRI candidate and use $b(M)=(\mathbf{1}\{M>0\},\log(1+M))^\top$ for FAQ, centering the basis functions by their sample means. We estimate $\alpha_0(x)=E_0\{\phi(M)\mid X=x\}$ by multivariate ridge regression on the original components of $X$, with an intercept.

For comparison, we evaluate each candidate using two reference-prediction benchmarks, AUC and Spearman correlation, and the outcome-prediction benchmark $R^2(Y\mid M)$. As AUC analyses require a binary reference state, we define the abnormal reference state $X^+$ using prespecified thresholds reported in clinical biomarker studies: Centiloid $>20$ for amyloid PET \citep{amadoru2020}, meta-temporal flortaucipir SUVR $>1.27$ for tau PET \citep{ossenkoppele2018}, Elecsys A$\beta$42 $<977$ pg/mL for CSF \citep{hansson2018}, and composite-region SUVR $<1.21$ for FDG-PET \citep{landau2010}. We orient each candidate so that higher values indicate greater abnormality and compute the empirical AUC for discriminating $X^+$, with 95\% confidence intervals obtained using DeLong's method \citep{delong1988}, implemented in the \texttt{pROC} R package \citep{robin2011}. We compute Spearman rank correlation between each candidate and the prespecified continuous reference component \citep{Schindler2024}, orienting the reference component in the same direction. We estimate $R^2(Y\mid M)$ from held-out Super Learner predictions using the same learner library and three outer folds as in the UR analysis. We estimate $R^2(Y\mid X)$ as $\hat\theta_X/\hat{\operatorname{Var}}(Y)$, using the UR estimate of $\theta_X$ and the sample variance of $Y$. The primary results are presented in Figure~\ref{fig:adni-individual-candidates} of the main text.

\subsection{Sensitivity to outcome specification}
\label{sec:supp-adni-outcomes}

\paragraph*{Alternative outcomes and follow-up assessment}
We first assess whether the ADNI results depend on the outcome used to define the reference signal. We repeat the analysis using baseline 13-item Alzheimer's Disease Assessment Scale--Cognitive Subscale (ADAS-Cog13), baseline ADNI-modified Preclinical Alzheimer's Cognitive Composite (modified PACC), and 12-month CDR-SB in place of baseline CDR-SB. Apart from the outcome and the resulting complete-case samples, the estimators, nuisance-learning procedures, basis specifications, and prediction benchmarks are the same as in the primary ADNI analysis described in the preceding subsection.

Tables~\ref{tab:adni-marker-cog13} and~\ref{tab:adni-marker-pacc} show the results for the two alternative baseline outcomes. The qualitative patterns are similar to those for CDR-SB. For amyloid PET, tau PET, and CSF, p-tau217/A$\beta$42 and p-tau217 remain the leading candidates by signal recovery, whereas FAQ has the largest recovery for FDG-PET. FAQ and the structural MRI measures often predict the clinical outcome well without recovering a comparably large fraction of the signal in the biological references.

Table~\ref{tab:adni-marker-cdrsb12m} uses CDR-SB measured 12 months after the reference and candidate measurements. This analysis asks whether the candidates preserve the component of each reference associated with subsequent clinical severity. The broad pattern remains similar: p-tau217/A$\beta$42 and p-tau217 have the largest recovery estimates for amyloid PET, tau PET, and CSF, while FAQ has the largest recovery for FDG-PET. FAQ is also a strong predictor of 12-month CDR-SB but has substantially lower recovery than the p-tau217 measures for the first three references. The available samples are smaller than in the baseline analyses, particularly for tau PET, and the recovery intervals are correspondingly wider. UR and BR also differ more for some candidate--reference pairs. The prospective analysis therefore supports the main qualitative conclusions, but fine differences among recovery estimates are less precisely determined.

\begin{table}[htp!]
\centering
\caption{ADNI sensitivity analysis with ADAS-Cog13 as the outcome. Entries are estimates with 95\% confidence intervals.}
\label{tab:adni-marker-cog13}
\begingroup
\fontsize{9}{11}\selectfont
\setlength{\tabcolsep}{2.5pt}
\renewcommand{\arraystretch}{1.13}
\begin{tabular}{@{}lccccc@{}}
\toprule
Candidate
& AUC
& Spearman $\rho$
& $R^2(Y\mid M)$
& $\hat\theta^{\mathrm{UR}}$
& $\hat\theta^{\mathrm{BR}}$ \\
\midrule

\multicolumn{6}{@{}l}{
\textbf{Amyloid PET} ($n=511$)\qquad
$R^2(Y\mid X)=0.31\,(0.24,0.39)$
} \\
p-tau217/A$\beta$42 & $0.93\,(0.91,0.95)$ & $0.70\,(0.64,0.75)$ & $0.31\,(0.24,0.39)$ & $0.62\,(0.53,0.72)$ & $0.61\,(0.54,0.68)$ \\
p-tau217 & $0.91\,(0.88,0.94)$ & $0.67\,(0.61,0.72)$ & $0.36\,(0.29,0.43)$ & $0.60\,(0.51,0.70)$ & $0.59\,(0.52,0.66)$ \\
A$\beta$42/A$\beta$40 & $0.86\,(0.83,0.90)$ & $0.60\,(0.54,0.65)$ & $0.10\,(0.06,0.15)$ & $0.26\,(0.18,0.34)$ & $0.28\,(0.22,0.34)$ \\
GFAP & $0.77\,(0.73,0.81)$ & $0.42\,(0.35,0.49)$ & $0.16\,(0.10,0.23)$ & $0.16\,(0.09,0.23)$ & $0.17\,(0.11,0.23)$ \\
NfL & $0.71\,(0.66,0.75)$ & $0.32\,(0.24,0.40)$ & $0.16\,(0.11,0.22)$ & $0.11\,(0.07,0.15)$ & $0.11\,(0.07,0.16)$ \\
Hippocampus/ICV & $0.72\,(0.67,0.76)$ & $0.37\,(0.28,0.44)$ & $0.31\,(0.23,0.39)$ & $0.19\,(0.11,0.27)$ & $0.21\,(0.14,0.29)$ \\
AD-signature thickness & $0.67\,(0.62,0.72)$ & $0.31\,(0.23,0.39)$ & $0.37\,(0.29,0.46)$ & $0.15\,(0.08,0.22)$ & $0.16\,(0.09,0.24)$ \\
FAQ total & $0.69\,(0.65,0.73)$ & $0.37\,(0.28,0.45)$ & $0.51\,(0.43,0.59)$ & $0.19\,(0.10,0.29)$ & $0.24\,(0.16,0.32)$ \\

\midrule
\multicolumn{6}{@{}l}{
\textbf{Tau PET} ($n=433$)\qquad
$R^2(Y\mid X)=0.45\,(0.37,0.53)$
} \\
p-tau217/A$\beta$42 & $0.89\,(0.86,0.93)$ & $0.57\,(0.49,0.64)$ & $0.31\,(0.22,0.39)$ & $0.68\,(0.58,0.77)$ & $0.62\,(0.52,0.72)$ \\
p-tau217 & $0.89\,(0.86,0.93)$ & $0.57\,(0.49,0.64)$ & $0.36\,(0.27,0.45)$ & $0.68\,(0.58,0.77)$ & $0.61\,(0.51,0.71)$ \\
A$\beta$42/A$\beta$40 & $0.79\,(0.75,0.84)$ & $0.43\,(0.35,0.51)$ & $0.09\,(0.04,0.15)$ & $0.23\,(0.16,0.30)$ & $0.21\,(0.14,0.27)$ \\
GFAP & $0.77\,(0.73,0.82)$ & $0.40\,(0.32,0.48)$ & $0.21\,(0.13,0.29)$ & $0.19\,(0.12,0.26)$ & $0.18\,(0.10,0.25)$ \\
NfL & $0.76\,(0.71,0.81)$ & $0.38\,(0.30,0.46)$ & $0.21\,(0.14,0.28)$ & $0.15\,(0.10,0.20)$ & $0.13\,(0.07,0.18)$ \\
Hippocampus/ICV & $0.75\,(0.70,0.80)$ & $0.37\,(0.28,0.45)$ & $0.36\,(0.28,0.44)$ & $0.20\,(0.12,0.27)$ & $0.17\,(0.11,0.24)$ \\
AD-signature thickness & $0.71\,(0.65,0.77)$ & $0.36\,(0.27,0.44)$ & $0.44\,(0.35,0.53)$ & $0.27\,(0.17,0.38)$ & $0.26\,(0.17,0.36)$ \\
FAQ total & $0.75\,(0.70,0.80)$ & $0.39\,(0.29,0.47)$ & $0.53\,(0.45,0.62)$ & $0.26\,(0.17,0.36)$ & $0.27\,(0.18,0.36)$ \\

\midrule
\multicolumn{6}{@{}l}{
\textbf{CSF} ($n=342$)\qquad
$R^2(Y\mid X)=0.27\,(0.19,0.34)$
} \\
p-tau217/A$\beta$42 & $0.89\,(0.85,0.92)$ & $0.68\,(0.63,0.73)$ & $0.29\,(0.19,0.39)$ & $0.74\,(0.65,0.83)$ & $0.69\,(0.59,0.78)$ \\
p-tau217 & $0.86\,(0.82,0.90)$ & $0.64\,(0.58,0.69)$ & $0.33\,(0.23,0.43)$ & $0.69\,(0.59,0.78)$ & $0.65\,(0.56,0.73)$ \\
A$\beta$42/A$\beta$40 & $0.82\,(0.78,0.87)$ & $0.59\,(0.51,0.65)$ & $0.16\,(0.11,0.22)$ & $0.47\,(0.35,0.58)$ & $0.31\,(0.21,0.42)$ \\
GFAP & $0.73\,(0.68,0.79)$ & $0.41\,(0.32,0.50)$ & $0.11\,(0.04,0.18)$ & $0.27\,(0.18,0.35)$ & $0.26\,(0.17,0.34)$ \\
NfL & $0.66\,(0.60,0.72)$ & $0.28\,(0.18,0.37)$ & $0.14\,(0.08,0.21)$ & $0.12\,(0.05,0.18)$ & $0.12\,(0.05,0.19)$ \\
Hippocampus/ICV & $0.70\,(0.65,0.76)$ & $0.35\,(0.26,0.45)$ & $0.33\,(0.24,0.41)$ & $0.16\,(0.09,0.23)$ & $0.14\,(0.06,0.21)$ \\
AD-signature thickness & $0.69\,(0.63,0.74)$ & $0.34\,(0.25,0.43)$ & $0.37\,(0.27,0.46)$ & $0.15\,(0.07,0.23)$ & $0.16\,(0.08,0.23)$ \\
FAQ total & $0.70\,(0.65,0.75)$ & $0.41\,(0.32,0.49)$ & $0.55\,(0.47,0.64)$ & $0.20\,(0.12,0.29)$ & $0.23\,(0.15,0.31)$ \\

\midrule
\multicolumn{6}{@{}l}{
\textbf{FDG-PET} ($n=269$)\qquad
$R^2(Y\mid X)=0.27\,(0.18,0.35)$
} \\
p-tau217/A$\beta$42 & $0.70\,(0.64,0.76)$ & $0.38\,(0.28,0.49)$ & $0.22\,(0.11,0.32)$ & $0.19\,(0.10,0.28)$ & $0.15\,(0.07,0.24)$ \\
p-tau217 & $0.73\,(0.67,0.79)$ & $0.43\,(0.33,0.53)$ & $0.27\,(0.18,0.37)$ & $0.20\,(0.12,0.28)$ & $0.18\,(0.09,0.27)$ \\
A$\beta$42/A$\beta$40 & $0.60\,(0.53,0.68)$ & $0.21\,(0.10,0.31)$ & $0.02\,(-0.09,0.13)$ & $-0.02\,(-0.10,0.06)$ & $0.02\,(-0.02,0.05)$ \\
GFAP & $0.66\,(0.59,0.72)$ & $0.30\,(0.19,0.41)$ & $0.15\,(0.07,0.24)$ & $0.01\,(-0.06,0.09)$ & $0.07\,(0.01,0.12)$ \\
NfL & $0.64\,(0.58,0.71)$ & $0.25\,(0.13,0.36)$ & $0.07\,(0.00,0.14)$ & $0.00\,(-0.07,0.07)$ & $0.04\,(-0.01,0.09)$ \\
Hippocampus/ICV & $0.74\,(0.68,0.80)$ & $0.41\,(0.31,0.50)$ & $0.19\,(0.11,0.28)$ & $0.02\,(-0.09,0.12)$ & $0.11\,(0.04,0.17)$ \\
AD-signature thickness & $0.73\,(0.67,0.79)$ & $0.44\,(0.34,0.54)$ & $0.28\,(0.19,0.38)$ & $0.20\,(0.10,0.30)$ & $0.20\,(0.10,0.30)$ \\
FAQ total & $0.75\,(0.69,0.80)$ & $0.51\,(0.41,0.59)$ & $0.40\,(0.30,0.50)$ & $0.23\,(0.11,0.34)$ & $0.26\,(0.16,0.36)$ \\
\bottomrule
\end{tabular}
\endgroup
\end{table}

\begin{table}[htp!]
\centering
\caption{
ADNI sensitivity analysis with modified PACC as the outcome.
Entries are estimates with 95\% confidence intervals.
}
\label{tab:adni-marker-pacc}
\begingroup
\fontsize{9}{11}\selectfont
\setlength{\tabcolsep}{2.5pt}
\renewcommand{\arraystretch}{1.13}
\begin{tabular}{@{}lccccc@{}}
\toprule
Candidate
& AUC
& Spearman $\rho$
& $R^2(Y\mid M)$
& $\hat\theta^{\mathrm{UR}}$
& $\hat\theta^{\mathrm{BR}}$ \\
\midrule

\multicolumn{6}{@{}l}{
\textbf{Amyloid PET} ($n=517$)\qquad
$R^2(Y\mid X)=0.36\,(0.28,0.43)$
} \\
p-tau217/A$\beta$42 & $0.93\,(0.91,0.95)$ & $0.70\,(0.64,0.75)$ & $0.34\,(0.26,0.42)$ & $0.66\,(0.58,0.73)$ & $0.63\,(0.56,0.69)$ \\
p-tau217 & $0.91\,(0.88,0.93)$ & $0.67\,(0.61,0.72)$ & $0.36\,(0.28,0.44)$ & $0.64\,(0.57,0.71)$ & $0.60\,(0.54,0.67)$ \\
A$\beta$42/A$\beta$40 & $0.86\,(0.83,0.89)$ & $0.60\,(0.54,0.65)$ & $0.09\,(0.04,0.15)$ & $0.26\,(0.18,0.34)$ & $0.28\,(0.22,0.34)$ \\
GFAP & $0.77\,(0.73,0.81)$ & $0.42\,(0.35,0.49)$ & $0.17\,(0.10,0.24)$ & $0.20\,(0.14,0.27)$ & $0.19\,(0.13,0.25)$ \\
NfL & $0.71\,(0.66,0.75)$ & $0.32\,(0.24,0.40)$ & $0.15\,(0.10,0.20)$ & $0.14\,(0.09,0.18)$ & $0.12\,(0.07,0.16)$ \\
Hippocampus/ICV & $0.72\,(0.67,0.76)$ & $0.37\,(0.28,0.44)$ & $0.33\,(0.26,0.40)$ & $0.21\,(0.14,0.28)$ & $0.21\,(0.14,0.28)$ \\
AD-signature thickness & $0.67\,(0.62,0.72)$ & $0.31\,(0.23,0.39)$ & $0.37\,(0.29,0.45)$ & $0.18\,(0.10,0.25)$ & $0.17\,(0.10,0.25)$ \\
FAQ total & $0.69\,(0.64,0.73)$ & $0.37\,(0.28,0.45)$ & $0.56\,(0.49,0.64)$ & $0.26\,(0.19,0.33)$ & $0.24\,(0.17,0.32)$ \\

\midrule
\multicolumn{6}{@{}l}{
\textbf{Tau PET} ($n=440$)\qquad
$R^2(Y\mid X)=0.44\,(0.35,0.53)$
} \\
p-tau217/A$\beta$42 & $0.89\,(0.85,0.92)$ & $0.57\,(0.50,0.65)$ & $0.32\,(0.23,0.41)$ & $0.68\,(0.58,0.79)$ & $0.66\,(0.55,0.77)$ \\
p-tau217 & $0.89\,(0.85,0.93)$ & $0.57\,(0.49,0.65)$ & $0.36\,(0.27,0.44)$ & $0.71\,(0.61,0.81)$ & $0.65\,(0.55,0.75)$ \\
A$\beta$42/A$\beta$40 & $0.80\,(0.75,0.84)$ & $0.44\,(0.36,0.51)$ & $0.12\,(0.06,0.18)$ & $0.25\,(0.18,0.32)$ & $0.26\,(0.19,0.33)$ \\
GFAP & $0.77\,(0.72,0.82)$ & $0.40\,(0.32,0.48)$ & $0.21\,(0.14,0.29)$ & $0.20\,(0.12,0.27)$ & $0.21\,(0.13,0.29)$ \\
NfL & $0.75\,(0.70,0.80)$ & $0.38\,(0.30,0.46)$ & $0.19\,(0.13,0.25)$ & $0.11\,(0.06,0.17)$ & $0.13\,(0.08,0.19)$ \\
Hippocampus/ICV & $0.75\,(0.70,0.80)$ & $0.38\,(0.29,0.46)$ & $0.34\,(0.26,0.43)$ & $0.20\,(0.10,0.29)$ & $0.21\,(0.13,0.29)$ \\
AD-signature thickness & $0.72\,(0.66,0.77)$ & $0.36\,(0.27,0.45)$ & $0.37\,(0.28,0.46)$ & $0.23\,(0.13,0.33)$ & $0.24\,(0.15,0.34)$ \\
FAQ total & $0.75\,(0.70,0.80)$ & $0.40\,(0.30,0.48)$ & $0.56\,(0.48,0.63)$ & $0.24\,(0.13,0.36)$ & $0.29\,(0.20,0.39)$ \\

\midrule
\multicolumn{6}{@{}l}{
\textbf{CSF} ($n=344$)\qquad
$R^2(Y\mid X)=0.32\,(0.25,0.40)$
} \\
p-tau217/A$\beta$42 & $0.89\,(0.85,0.92)$ & $0.69\,(0.63,0.73)$ & $0.34\,(0.25,0.43)$ & $0.68\,(0.59,0.76)$ & $0.65\,(0.57,0.73)$ \\
p-tau217 & $0.86\,(0.83,0.90)$ & $0.65\,(0.59,0.70)$ & $0.36\,(0.26,0.46)$ & $0.61\,(0.53,0.70)$ & $0.61\,(0.53,0.70)$ \\
A$\beta$42/A$\beta$40 & $0.82\,(0.78,0.87)$ & $0.59\,(0.52,0.65)$ & $0.18\,(0.11,0.25)$ & $0.43\,(0.33,0.53)$ & $0.30\,(0.20,0.40)$ \\
GFAP & $0.73\,(0.68,0.79)$ & $0.41\,(0.32,0.50)$ & $0.16\,(0.08,0.24)$ & $0.26\,(0.18,0.35)$ & $0.24\,(0.15,0.32)$ \\
NfL & $0.66\,(0.60,0.72)$ & $0.27\,(0.17,0.37)$ & $0.16\,(0.08,0.23)$ & $0.12\,(0.05,0.18)$ & $0.11\,(0.05,0.18)$ \\
Hippocampus/ICV & $0.70\,(0.65,0.76)$ & $0.36\,(0.26,0.45)$ & $0.33\,(0.24,0.42)$ & $0.16\,(0.09,0.23)$ & $0.14\,(0.07,0.21)$ \\
AD-signature thickness & $0.69\,(0.63,0.75)$ & $0.35\,(0.25,0.44)$ & $0.38\,(0.28,0.47)$ & $0.15\,(0.08,0.22)$ & $0.16\,(0.09,0.23)$ \\
FAQ total & $0.71\,(0.66,0.76)$ & $0.42\,(0.32,0.50)$ & $0.61\,(0.54,0.68)$ & $0.24\,(0.15,0.32)$ & $0.23\,(0.15,0.32)$ \\

\midrule
\multicolumn{6}{@{}l}{
\textbf{FDG-PET} ($n=272$)\qquad
$R^2(Y\mid X)=0.32\,(0.22,0.41)$
} \\
p-tau217/A$\beta$42 & $0.70\,(0.64,0.77)$ & $0.39\,(0.28,0.49)$ & $0.27\,(0.17,0.37)$ & $0.17\,(0.10,0.25)$ & $0.15\,(0.07,0.23)$ \\
p-tau217 & $0.73\,(0.68,0.79)$ & $0.44\,(0.34,0.53)$ & $0.34\,(0.25,0.44)$ & $0.19\,(0.11,0.27)$ & $0.16\,(0.08,0.25)$ \\
A$\beta$42/A$\beta$40 & $0.61\,(0.54,0.68)$ & $0.22\,(0.11,0.32)$ & $0.12\,(0.05,0.19)$ & $0.09\,(0.01,0.17)$ & $0.02\,(-0.02,0.06)$ \\
GFAP & $0.66\,(0.59,0.72)$ & $0.31\,(0.20,0.42)$ & $0.18\,(0.09,0.27)$ & $0.07\,(0.00,0.13)$ & $0.06\,(0.00,0.12)$ \\
NfL & $0.64\,(0.57,0.71)$ & $0.24\,(0.12,0.35)$ & $0.08\,(0.02,0.14)$ & $0.03\,(-0.03,0.09)$ & $0.03\,(-0.01,0.07)$ \\
Hippocampus/ICV & $0.74\,(0.68,0.80)$ & $0.41\,(0.31,0.50)$ & $0.20\,(0.11,0.28)$ & $0.14\,(0.06,0.21)$ & $0.14\,(0.07,0.21)$ \\
AD-signature thickness & $0.73\,(0.67,0.79)$ & $0.44\,(0.34,0.53)$ & $0.28\,(0.18,0.38)$ & $0.23\,(0.14,0.31)$ & $0.20\,(0.11,0.28)$ \\
FAQ total & $0.75\,(0.70,0.81)$ & $0.51\,(0.42,0.60)$ & $0.51\,(0.42,0.60)$ & $0.30\,(0.19,0.41)$ & $0.29\,(0.20,0.38)$ \\
\bottomrule
\end{tabular}
\endgroup
\end{table}

\begin{table}[htp!]
\centering
\caption{ADNI sensitivity analysis with 12-month CDR-SB as the outcome. Entries are estimates with 95\% confidence intervals.}
\label{tab:adni-marker-cdrsb12m}
\begingroup
\fontsize{9}{11}\selectfont
\setlength{\tabcolsep}{2.2pt}
\renewcommand{\arraystretch}{1.13}
\begin{tabular}{@{}lccccc@{}}
\toprule
Candidate
& AUC
& Spearman $\rho$
& $R^2(Y\mid M)$
& $\hat\theta^{\mathrm{UR}}$
& $\hat\theta^{\mathrm{BR}}$ \\
\midrule

\multicolumn{6}{@{}l}{
\textbf{Amyloid PET} ($n=198$)\qquad
$R^2(Y\mid X)=0.16\,(0.08,0.25)$
} \\
p-tau217/A$\beta$42 & $0.93\,(0.89,0.97)$ & $0.75\,(0.67,0.80)$ & $0.14\,(0.06,0.22)$ & $0.38\,(0.27,0.49)$ & $0.51\,(0.36,0.66)$ \\
p-tau217 & $0.91\,(0.87,0.95)$ & $0.72\,(0.64,0.78)$ & $0.16\,(0.06,0.25)$ & $0.34\,(0.23,0.45)$ & $0.48\,(0.32,0.63)$ \\
A$\beta$42/A$\beta$40 & $0.90\,(0.85,0.95)$ & $0.68\,(0.60,0.74)$ & $0.07\,(0.02,0.12)$ & $0.27\,(0.14,0.39)$ & $0.36\,(0.24,0.49)$ \\
GFAP & $0.74\,(0.67,0.81)$ & $0.40\,(0.28,0.50)$ & $-0.04\,(-0.12,0.05)$ & $0.01\,(-0.11,0.12)$ & $0.14\,(0.06,0.22)$ \\
NfL & $0.68\,(0.60,0.76)$ & $0.29\,(0.15,0.43)$ & $0.03\,(-0.01,0.08)$ & $0.03\,(-0.07,0.12)$ & $0.11\,(0.06,0.17)$ \\
Hippocampus/ICV & $0.67\,(0.59,0.74)$ & $0.38\,(0.25,0.49)$ & $0.20\,(0.09,0.31)$ & $0.05\,(-0.06,0.17)$ & $0.14\,(0.07,0.21)$ \\
AD-signature thickness & $0.66\,(0.58,0.73)$ & $0.36\,(0.23,0.48)$ & $0.26\,(0.14,0.39)$ & $0.04\,(-0.07,0.15)$ & $0.13\,(0.03,0.23)$ \\
FAQ total & $0.66\,(0.59,0.73)$ & $0.37\,(0.25,0.48)$ & $0.70\,(0.59,0.80)$ & $-0.03\,(-0.21,0.16)$ & $0.13\,(0.02,0.23)$ \\

\midrule
\multicolumn{6}{@{}l}{
\textbf{Tau PET} ($n=146$)\qquad
$R^2(Y\mid X)=0.27\,(0.06,0.49)$
} \\
p-tau217/A$\beta$42 & $0.86\,(0.80,0.92)$ & $0.70\,(0.57,0.79)$ & $0.12\,(0.01,0.22)$ & $0.42\,(0.09,0.75)$ & $0.59\,(0.23,0.95)$ \\
p-tau217 & $0.86\,(0.80,0.93)$ & $0.70\,(0.58,0.79)$ & $0.12\,(-0.02,0.26)$ & $0.40\,(0.04,0.77)$ & $0.62\,(0.24,1.00)$ \\
A$\beta$42/A$\beta$40 & $0.81\,(0.74,0.89)$ & $0.54\,(0.43,0.64)$ & $0.07\,(0.03,0.12)$ & $0.14\,(0.00,0.29)$ & $0.20\,(0.02,0.37)$ \\
GFAP & $0.74\,(0.66,0.82)$ & $0.45\,(0.32,0.58)$ & $0.05\,(0.00,0.10)$ & $0.08\,(-0.04,0.20)$ & $0.10\,(0.00,0.20)$ \\
NfL & $0.70\,(0.61,0.78)$ & $0.41\,(0.27,0.53)$ & $0.10\,(0.04,0.17)$ & $0.03\,(-0.06,0.12)$ & $0.08\,(0.00,0.16)$ \\
Hippocampus/ICV & $0.72\,(0.64,0.81)$ & $0.43\,(0.28,0.56)$ & $0.19\,(0.10,0.28)$ & $-0.02\,(-0.18,0.14)$ & $0.12\,(-0.02,0.25)$ \\
AD-signature thickness & $0.77\,(0.69,0.85)$ & $0.51\,(0.38,0.61)$ & $0.27\,(0.13,0.42)$ & $-0.04\,(-0.46,0.37)$ & $0.25\,(0.01,0.48)$ \\
FAQ total & $0.72\,(0.64,0.81)$ & $0.40\,(0.25,0.54)$ & $0.59\,(0.46,0.73)$ & $0.15\,(0.02,0.29)$ & $0.26\,(0.07,0.46)$ \\

\midrule
\multicolumn{6}{@{}l}{
\textbf{CSF} ($n=182$)\qquad
$R^2(Y\mid X)=0.16\,(0.10,0.22)$
} \\
p-tau217/A$\beta$42 & $0.89\,(0.83,0.94)$ & $0.67\,(0.58,0.74)$ & $0.20\,(0.13,0.28)$ & $0.61\,(0.50,0.73)$ & $0.59\,(0.43,0.75)$ \\
p-tau217 & $0.86\,(0.80,0.91)$ & $0.63\,(0.55,0.71)$ & $0.28\,(0.20,0.37)$ & $0.57\,(0.46,0.67)$ & $0.56\,(0.40,0.71)$ \\
A$\beta$42/A$\beta$40 & $0.83\,(0.76,0.89)$ & $0.54\,(0.42,0.64)$ & $0.04\,(0.02,0.06)$ & $0.31\,(0.19,0.43)$ & $0.05\,(-0.08,0.18)$ \\
GFAP & $0.68\,(0.61,0.76)$ & $0.36\,(0.23,0.48)$ & $0.09\,(0.03,0.15)$ & $0.13\,(0.02,0.24)$ & $0.15\,(0.06,0.25)$ \\
NfL & $0.64\,(0.56,0.72)$ & $0.25\,(0.12,0.38)$ & $0.11\,(0.04,0.19)$ & $0.10\,(0.00,0.20)$ & $0.10\,(0.01,0.19)$ \\
Hippocampus/ICV & $0.64\,(0.56,0.73)$ & $0.26\,(0.12,0.39)$ & $0.13\,(0.03,0.23)$ & $0.03\,(-0.07,0.13)$ & $0.08\,(0.00,0.16)$ \\
AD-signature thickness & $0.67\,(0.59,0.75)$ & $0.29\,(0.16,0.42)$ & $0.26\,(0.16,0.35)$ & $0.08\,(-0.02,0.17)$ & $0.09\,(0.01,0.17)$ \\
FAQ total & $0.72\,(0.65,0.79)$ & $0.41\,(0.28,0.51)$ & $0.72\,(0.62,0.82)$ & $0.11\,(0.00,0.22)$ & $0.16\,(0.05,0.27)$ \\

\midrule
\multicolumn{6}{@{}l}{
\textbf{FDG-PET} ($n=189$)\qquad
$R^2(Y\mid X)=0.37\,(0.25,0.48)$
} \\
p-tau217/A$\beta$42 & $0.70\,(0.63,0.78)$ & $0.39\,(0.26,0.51)$ & $0.07\,(0.00,0.15)$ & $0.06\,(-0.05,0.17)$ & $0.11\,(0.04,0.18)$ \\
p-tau217 & $0.73\,(0.66,0.80)$ & $0.43\,(0.31,0.54)$ & $0.13\,(0.04,0.23)$ & $0.08\,(-0.02,0.19)$ & $0.12\,(0.05,0.19)$ \\
A$\beta$42/A$\beta$40 & $0.61\,(0.52,0.69)$ & $0.23\,(0.10,0.35)$ & $0.06\,(0.02,0.10)$ & $-0.02\,(-0.11,0.06)$ & $0.03\,(0.00,0.06)$ \\
GFAP & $0.66\,(0.58,0.73)$ & $0.32\,(0.19,0.45)$ & $0.06\,(0.00,0.12)$ & $-0.03\,(-0.13,0.06)$ & $0.05\,(-0.01,0.11)$ \\
NfL & $0.66\,(0.58,0.74)$ & $0.28\,(0.14,0.40)$ & $0.03\,(-0.03,0.10)$ & $-0.06\,(-0.16,0.05)$ & $0.04\,(0.00,0.08)$ \\
Hippocampus/ICV & $0.78\,(0.71,0.85)$ & $0.47\,(0.35,0.58)$ & $0.13\,(0.07,0.18)$ & $0.06\,(-0.03,0.15)$ & $0.11\,(0.03,0.19)$ \\
AD-signature thickness & $0.73\,(0.65,0.80)$ & $0.44\,(0.32,0.55)$ & $0.17\,(0.08,0.26)$ & $0.11\,(-0.01,0.23)$ & $0.17\,(0.05,0.29)$ \\
FAQ total & $0.74\,(0.67,0.81)$ & $0.51\,(0.39,0.61)$ & $0.67\,(0.58,0.76)$ & $0.29\,(0.20,0.37)$ & $0.30\,(0.19,0.41)$ \\
\bottomrule
\end{tabular}
\endgroup
\end{table}

\clearpage

\paragraph*{Recovery across cognitive domains}

We next examine whether the ADNI results depend on the cognitive domain used as the outcome. We repeat the analysis with the ADNI memory (MEM), two executive-function composites (EF and EF2), language (LAN), and visuospatial (VS) scores as separate outcomes. Within each reference, all five outcomes and all candidates are evaluated in the same complete-case sample, and estimation and inference otherwise follow the primary ADNI analysis.

\begingroup
\fontsize{7.8}{9.4}\selectfont
\setlength{\tabcolsep}{1.4pt}
\renewcommand{\arraystretch}{1.08}
\setlength{\LTleft}{\fill}
\setlength{\LTright}{\fill}

\begin{longtable}{@{}llccccc@{}}
\caption{ADNI sensitivity analysis across cognitive domains. Entries are signal recovery estimates with 95\% confidence intervals. MEM denotes memory; EF and EF2, executive-function composites; LAN, language; and VS, visuospatial function. Within each reference, all outcomes and candidates use the same complete-case sample; estimation and inference otherwise follow the primary ADNI analysis.}
\label{tab:adni-marker-cognitive-ur-br} \\

\toprule
Candidate & Est. & MEM & EF & EF2 & LAN & VS \\
\midrule
\endfirsthead

\multicolumn{7}{@{}l}{\tablename\ \thetable\ (continued)} \\
\toprule
Candidate & Est. & MEM & EF & EF2 & LAN & VS \\
\midrule
\endhead

\bottomrule
\endfoot

\bottomrule
\endlastfoot

\multicolumn{7}{@{}l}{\textbf{Amyloid PET} ($n=419$)} \\
p-tau217/A$\beta$42 & UR & $0.63\,(0.54,0.72)$ & $0.66\,(0.57,0.74)$ & $0.66\,(0.58,0.75)$ & $0.67\,(0.57,0.77)$ & $0.46\,(0.25,0.67)$ \\
& BR & $0.64\,(0.56,0.72)$ & $0.66\,(0.57,0.74)$ & $0.65\,(0.58,0.72)$ & $0.67\,(0.51,0.83)$ & $0.51\,(0.23,0.79)$ \\
p-tau217 & UR & $0.65\,(0.57,0.72)$ & $0.66\,(0.57,0.74)$ & $0.67\,(0.59,0.74)$ & $0.68\,(0.58,0.78)$ & $0.49\,(0.29,0.68)$ \\
& BR & $0.62\,(0.54,0.70)$ & $0.63\,(0.55,0.71)$ & $0.62\,(0.55,0.70)$ & $0.65\,(0.49,0.81)$ & $0.51\,(0.24,0.78)$ \\
A$\beta$42/A$\beta$40 & UR & $0.28\,(0.19,0.37)$ & $0.30\,(0.20,0.41)$ & $0.31\,(0.21,0.41)$ & $0.27\,(0.15,0.40)$ & $0.17\,(0.02,0.33)$ \\
& BR & $0.33\,(0.25,0.40)$ & $0.37\,(0.29,0.45)$ & $0.37\,(0.30,0.44)$ & $0.34\,(0.24,0.45)$ & $0.26\,(0.09,0.43)$ \\
GFAP & UR & $0.17\,(0.12,0.23)$ & $0.17\,(0.11,0.24)$ & $0.18\,(0.12,0.24)$ & $0.17\,(0.09,0.25)$ & $0.14\,(0.07,0.21)$ \\
& BR & $0.18\,(0.12,0.24)$ & $0.19\,(0.13,0.25)$ & $0.19\,(0.12,0.25)$ & $0.20\,(0.12,0.27)$ & $0.16\,(0.06,0.26)$ \\
NfL & UR & $0.11\,(0.07,0.15)$ & $0.09\,(0.03,0.15)$ & $0.10\,(0.04,0.15)$ & $0.10\,(0.03,0.16)$ & $0.07\,(0.00,0.15)$ \\
& BR & $0.11\,(0.06,0.15)$ & $0.11\,(0.07,0.16)$ & $0.11\,(0.07,0.16)$ & $0.11\,(0.05,0.16)$ & $0.10\,(0.03,0.17)$ \\
Hippocampus/ICV & UR & $0.19\,(0.13,0.24)$ & $0.14\,(0.08,0.21)$ & $0.16\,(0.10,0.23)$ & $0.16\,(0.09,0.23)$ & $0.17\,(0.09,0.24)$ \\
& BR & $0.17\,(0.10,0.24)$ & $0.18\,(0.11,0.25)$ & $0.18\,(0.11,0.25)$ & $0.17\,(0.09,0.24)$ & $0.17\,(0.06,0.27)$ \\
AD-signature thickness & UR & $0.14\,(0.08,0.21)$ & $0.11\,(0.04,0.19)$ & $0.13\,(0.06,0.21)$ & $0.12\,(0.04,0.20)$ & $0.09\,(0.02,0.15)$ \\
& BR & $0.14\,(0.07,0.22)$ & $0.14\,(0.07,0.21)$ & $0.15\,(0.08,0.22)$ & $0.13\,(0.05,0.20)$ & $0.13\,(0.04,0.23)$ \\
FAQ total & UR & $0.22\,(0.14,0.30)$ & $0.19\,(0.10,0.28)$ & $0.20\,(0.11,0.29)$ & $0.21\,(0.13,0.30)$ & $0.18\,(0.07,0.29)$ \\
& BR & $0.22\,(0.14,0.30)$ & $0.21\,(0.13,0.29)$ & $0.21\,(0.13,0.29)$ & $0.21\,(0.12,0.31)$ & $0.19\,(0.08,0.31)$ \\
\midrule
\multicolumn{7}{@{}l}{\textbf{Tau PET} ($n=384$)} \\
p-tau217/A$\beta$42 & UR & $0.68\,(0.58,0.78)$ & $0.73\,(0.56,0.89)$ & $0.75\,(0.57,0.93)$ & $0.72\,(0.61,0.83)$ & $0.61\,(0.00,1.21)$ \\
& BR & $0.63\,(0.52,0.73)$ & $0.60\,(0.48,0.72)$ & $0.62\,(0.49,0.74)$ & $0.69\,(0.55,0.82)$ & $0.47\,(0.12,0.82)$ \\
p-tau217 & UR & $0.68\,(0.56,0.79)$ & $0.68\,(0.54,0.83)$ & $0.68\,(0.52,0.84)$ & $0.69\,(0.57,0.82)$ & $0.52\,(0.02,1.02)$ \\
& BR & $0.62\,(0.52,0.72)$ & $0.58\,(0.46,0.71)$ & $0.60\,(0.46,0.73)$ & $0.67\,(0.54,0.81)$ & $0.43\,(0.10,0.75)$ \\
A$\beta$42/A$\beta$40 & UR & $0.26\,(0.18,0.33)$ & $0.21\,(0.11,0.31)$ & $0.20\,(0.09,0.30)$ & $0.16\,(0.06,0.26)$ & $0.10\,(-0.05,0.24)$ \\
& BR & $0.26\,(0.18,0.33)$ & $0.19\,(0.12,0.26)$ & $0.19\,(0.11,0.27)$ & $0.26\,(0.16,0.35)$ & $0.07\,(-0.04,0.19)$ \\
GFAP & UR & $0.20\,(0.13,0.27)$ & $0.13\,(0.04,0.22)$ & $0.11\,(0.02,0.20)$ & $0.17\,(0.09,0.25)$ & $0.07\,(-0.05,0.18)$ \\
& BR & $0.19\,(0.12,0.27)$ & $0.15\,(0.07,0.23)$ & $0.15\,(0.07,0.23)$ & $0.18\,(0.09,0.27)$ & $0.07\,(-0.03,0.16)$ \\
NfL & UR & $0.13\,(0.08,0.19)$ & $0.07\,(0.00,0.14)$ & $0.05\,(-0.02,0.12)$ & $0.09\,(0.02,0.16)$ & $0.06\,(-0.05,0.17)$ \\
& BR & $0.13\,(0.07,0.18)$ & $0.09\,(0.04,0.14)$ & $0.09\,(0.04,0.14)$ & $0.12\,(0.06,0.18)$ & $0.04\,(-0.02,0.10)$ \\
Hippocampus/ICV & UR & $0.22\,(0.14,0.30)$ & $0.10\,(0.00,0.20)$ & $0.10\,(0.00,0.19)$ & $0.17\,(0.09,0.26)$ & $0.05\,(-0.06,0.16)$ \\
& BR & $0.20\,(0.12,0.27)$ & $0.15\,(0.07,0.23)$ & $0.15\,(0.07,0.23)$ & $0.18\,(0.09,0.26)$ & $0.09\,(-0.02,0.20)$ \\
AD-signature thickness & UR & $0.27\,(0.17,0.36)$ & $0.22\,(0.10,0.35)$ & $0.20\,(0.07,0.32)$ & $0.26\,(0.14,0.38)$ & $0.12\,(-0.02,0.26)$ \\
& BR & $0.25\,(0.16,0.35)$ & $0.25\,(0.15,0.36)$ & $0.25\,(0.14,0.35)$ & $0.28\,(0.18,0.38)$ & $0.15\,(0.01,0.30)$ \\
FAQ total & UR & $0.26\,(0.17,0.35)$ & $0.18\,(0.07,0.28)$ & $0.16\,(0.05,0.27)$ & $0.20\,(0.08,0.32)$ & $0.06\,(-0.08,0.20)$ \\
& BR & $0.26\,(0.17,0.35)$ & $0.23\,(0.13,0.32)$ & $0.22\,(0.13,0.32)$ & $0.27\,(0.17,0.38)$ & $0.14\,(0.01,0.27)$ \\

\midrule
\multicolumn{7}{@{}l}{\textbf{CSF} ($n=342$)} \\
p-tau217/A$\beta$42 & UR & $0.73\,(0.63,0.83)$ & $0.67\,(0.58,0.76)$ & $0.67\,(0.59,0.75)$ & $0.62\,(0.47,0.76)$ & $0.73\,(0.34,1.13)$ \\
& BR & $0.68\,(0.58,0.78)$ & $0.66\,(0.57,0.76)$ & $0.64\,(0.56,0.73)$ & $0.67\,(0.52,0.83)$ & $0.73\,(0.30,1.16)$ \\
p-tau217 & UR & $0.65\,(0.54,0.75)$ & $0.56\,(0.46,0.66)$ & $0.56\,(0.48,0.65)$ & $0.44\,(0.25,0.63)$ & $0.69\,(0.31,1.07)$ \\
& BR & $0.64\,(0.55,0.73)$ & $0.63\,(0.53,0.72)$ & $0.60\,(0.52,0.69)$ & $0.63\,(0.49,0.78)$ & $0.73\,(0.30,1.16)$ \\
A$\beta$42/A$\beta$40 & UR & $0.47\,(0.35,0.59)$ & $0.51\,(0.39,0.62)$ & $0.49\,(0.39,0.60)$ & $0.45\,(0.29,0.60)$ & $0.40\,(0.06,0.74)$ \\
& BR & $0.31\,(0.20,0.42)$ & $0.35\,(0.25,0.45)$ & $0.32\,(0.22,0.42)$ & $0.36\,(0.24,0.49)$ & $0.40\,(0.12,0.67)$ \\
GFAP & UR & $0.25\,(0.17,0.34)$ & $0.23\,(0.15,0.31)$ & $0.24\,(0.17,0.31)$ & $0.19\,(0.07,0.31)$ & $0.30\,(0.09,0.51)$ \\
& BR & $0.25\,(0.17,0.34)$ & $0.25\,(0.17,0.34)$ & $0.24\,(0.16,0.32)$ & $0.27\,(0.17,0.37)$ & $0.31\,(0.09,0.53)$ \\
NfL & UR & $0.10\,(0.03,0.17)$ & $0.08\,(0.01,0.15)$ & $0.09\,(0.04,0.15)$ & $0.02\,(-0.10,0.13)$ & $0.08\,(-0.08,0.23)$ \\
& BR & $0.12\,(0.05,0.19)$ & $0.13\,(0.06,0.19)$ & $0.11\,(0.05,0.18)$ & $0.13\,(0.06,0.21)$ & $0.15\,(0.02,0.28)$ \\
Hippocampus/ICV & UR & $0.17\,(0.10,0.24)$ & $0.14\,(0.07,0.21)$ & $0.15\,(0.10,0.21)$ & $0.14\,(0.03,0.24)$ & $0.17\,(0.01,0.32)$ \\
& BR & $0.13\,(0.06,0.21)$ & $0.14\,(0.07,0.21)$ & $0.14\,(0.08,0.21)$ & $0.14\,(0.06,0.22)$ & $0.15\,(0.03,0.28)$ \\
AD-signature thickness & UR & $0.12\,(0.03,0.21)$ & $0.11\,(0.04,0.19)$ & $0.13\,(0.07,0.19)$ & $0.05\,(-0.09,0.19)$ & $0.14\,(-0.02,0.31)$ \\
& BR & $0.15\,(0.08,0.22)$ & $0.15\,(0.08,0.22)$ & $0.15\,(0.09,0.22)$ & $0.15\,(0.07,0.23)$ & $0.16\,(0.04,0.28)$ \\
FAQ total & UR & $0.19\,(0.09,0.29)$ & $0.16\,(0.07,0.26)$ & $0.19\,(0.12,0.27)$ & $0.07\,(-0.08,0.22)$ & $0.19\,(0.00,0.39)$ \\
& BR & $0.22\,(0.14,0.31)$ & $0.22\,(0.14,0.30)$ & $0.22\,(0.14,0.30)$ & $0.20\,(0.11,0.30)$ & $0.26\,(0.11,0.41)$ \\

\midrule
\multicolumn{7}{@{}l}{\textbf{FDG-PET} ($n=270$)} \\
p-tau217/A$\beta$42 & UR & $0.10\,(0.01,0.19)$ & $0.16\,(0.06,0.25)$ & $0.15\,(0.05,0.25)$ & $0.12\,(0.03,0.21)$ & $0.12\,(0.03,0.21)$ \\
& BR & $0.12\,(0.04,0.20)$ & $0.15\,(0.06,0.24)$ & $0.17\,(0.07,0.26)$ & $0.13\,(0.04,0.23)$ & $0.13\,(0.03,0.22)$ \\
p-tau217 & UR & $0.12\,(0.02,0.22)$ & $0.13\,(0.04,0.22)$ & $0.13\,(0.04,0.23)$ & $0.12\,(0.01,0.23)$ & $0.10\,(0.01,0.19)$ \\
& BR & $0.15\,(0.07,0.23)$ & $0.17\,(0.08,0.26)$ & $0.19\,(0.09,0.29)$ & $0.16\,(0.06,0.25)$ & $0.14\,(0.04,0.25)$ \\
A$\beta$42/A$\beta$40 & UR & $-0.04\,(-0.13,0.06)$ & $0.01\,(-0.05,0.08)$ & $0.03\,(-0.05,0.10)$ & $0.03\,(-0.05,0.12)$ & $0.00\,(-0.07,0.08)$ \\
& BR & $0.01\,(-0.02,0.04)$ & $0.01\,(-0.02,0.04)$ & $0.01\,(-0.02,0.04)$ & $0.01\,(-0.02,0.05)$ & $0.01\,(-0.02,0.03)$ \\
GFAP & UR & $0.01\,(-0.07,0.09)$ & $0.08\,(0.03,0.14)$ & $0.09\,(0.02,0.15)$ & $0.07\,(0.01,0.14)$ & $0.07\,(0.00,0.14)$ \\
& BR & $0.05\,(0.00,0.10)$ & $0.07\,(0.01,0.13)$ & $0.07\,(0.01,0.14)$ & $0.07\,(0.00,0.13)$ & $0.06\,(0.00,0.12)$ \\
NfL & UR & $-0.01\,(-0.08,0.06)$ & $0.05\,(0.01,0.09)$ & $0.05\,(0.00,0.10)$ & $0.04\,(-0.01,0.08)$ & $0.03\,(-0.02,0.09)$ \\
& BR & $0.03\,(-0.01,0.07)$ & $0.05\,(-0.01,0.10)$ & $0.05\,(0.00,0.11)$ & $0.04\,(-0.01,0.10)$ & $0.05\,(-0.01,0.10)$ \\
Hippocampus/ICV & UR & $0.09\,(0.00,0.18)$ & $0.11\,(0.04,0.18)$ & $0.11\,(0.04,0.19)$ & $0.11\,(0.03,0.20)$ & $0.07\,(0.00,0.14)$ \\
& BR & $0.12\,(0.05,0.19)$ & $0.12\,(0.05,0.19)$ & $0.13\,(0.06,0.20)$ & $0.14\,(0.06,0.22)$ & $0.09\,(0.02,0.17)$ \\
AD-signature thickness & UR & $0.10\,(-0.01,0.21)$ & $0.03\,(-0.10,0.16)$ & $0.02\,(-0.12,0.17)$ & $0.05\,(-0.09,0.19)$ & $0.01\,(-0.14,0.17)$ \\
& BR & $0.20\,(0.11,0.28)$ & $0.19\,(0.10,0.28)$ & $0.20\,(0.11,0.29)$ & $0.19\,(0.09,0.28)$ & $0.15\,(0.05,0.26)$ \\
FAQ total & UR & $0.28\,(0.18,0.38)$ & $0.34\,(0.25,0.42)$ & $0.33\,(0.25,0.41)$ & $0.33\,(0.22,0.43)$ & $0.27\,(0.17,0.36)$ \\
& BR & $0.29\,(0.19,0.38)$ & $0.27\,(0.17,0.37)$ & $0.28\,(0.18,0.38)$ & $0.27\,(0.16,0.38)$ & $0.21\,(0.08,0.34)$ \\
\end{longtable}
\endgroup

Table~\ref{tab:adni-marker-cognitive-ur-br} shows that the qualitative patterns are stable across cognitive domains. For amyloid PET, tau PET, and CSF, p-tau217/A$\beta$42 and p-tau217 generally have the largest recovery estimates. For FDG-PET, FAQ has the largest recovery across all five domains. UR and BR give similar qualitative rankings, although their point estimates differ more for some CSF and tau-PET analyses. Estimates for the visuospatial outcome are also less precise in several reference groups. Overall, the candidate rankings that drive the main ADNI conclusions are not specific to a single cognitive outcome.

\subsection{Covariate-adjusted signal recovery}\label{sec:supp-adni-covariates}

We assess the sensitivity of the ADNI results to covariate adjustment. The first adjustment set contains age, sex, and education. The full set additionally includes APOE $\varepsilon4$ carrier status and indicators for the study phase of the reference measurement. Amyloid-PET analyses also include tracer indicators, and analyses with MRI candidates include the signed MRI--reference time interval and MRI field strength. Within each reference, the same complete-case sample is used across candidates and adjustment sets. Estimation and inference use the covariate-adjusted UR and BR procedures described in Section~\ref{sec:supp-covariates}, with nuisance-learning methods otherwise as in the primary ADNI analysis.

\begin{table}[htbp]
\centering
\caption{Covariate-adjusted signal recovery for individual candidate measurements in ADNI with baseline CDR-SB as the outcome. The first adjustment set includes age, sex, and education. Full adjustment additionally includes APOE $\varepsilon4$ carrier status and indicators for the study phase of the reference measurement; amyloid-PET analyses also include tracer indicators, and analyses with MRI candidates include the signed MRI--reference time interval and MRI field strength. UR estimates target $\theta_C$, whereas BR estimates target $\theta_{C,V}$. Entries are estimates with 95\% Wald confidence intervals, without truncation to $[0,1]$.}
\label{tab:adni-cdrsb-marker-covariates}

\begingroup
\fontsize{9}{11}\selectfont
\setlength{\tabcolsep}{4pt}
\renewcommand{\arraystretch}{1.05}

\begin{tabular}{@{}lcccc@{}}
\toprule
& \multicolumn{2}{c}{Age, sex, education}
& \multicolumn{2}{c}{Full adjustment} \\
\cmidrule(lr){2-3}\cmidrule(l){4-5}
Candidate & UR & BR & UR & BR \\
\midrule

\multicolumn{5}{@{}l}{\textbf{Amyloid PET} ($n=512$)} \\
\addlinespace[2pt]
p-tau217/A$\beta$42 & $0.50\,(0.38,0.62)$ & $0.60\,(0.49,0.70)$ & $0.65\,(0.47,0.84)$ & $0.57\,(0.44,0.71)$ \\
p-tau217 & $0.50\,(0.38,0.62)$ & $0.57\,(0.47,0.67)$ & $0.67\,(0.49,0.86)$ & $0.56\,(0.43,0.68)$ \\
A$\beta$42/A$\beta$40 & $0.21\,(0.12,0.29)$ & $0.24\,(0.17,0.31)$ & $0.36\,(0.18,0.54)$ & $0.16\,(0.09,0.23)$ \\
GFAP & $0.11\,(0.05,0.17)$ & $0.12\,(0.06,0.17)$ & $0.33\,(0.15,0.51)$ & $0.09\,(0.04,0.15)$ \\
NfL & $0.06\,(0.01,0.11)$ & $0.06\,(0.02,0.09)$ & $0.29\,(0.11,0.46)$ & $0.06\,(0.03,0.10)$ \\
Hippocampus/ICV & $0.18\,(0.10,0.26)$ & $0.18\,(0.11,0.25)$ & $0.30\,(0.16,0.43)$ & $0.16\,(0.09,0.22)$ \\
AD-signature thickness & $0.10\,(0.03,0.17)$ & $0.11\,(0.04,0.17)$ & $0.18\,(0.06,0.30)$ & $0.12\,(0.04,0.19)$ \\
FAQ total & $0.14\,(0.04,0.24)$ & $0.19\,(0.11,0.26)$ & $0.37\,(0.19,0.54)$ & $0.19\,(0.12,0.26)$ \\

\addlinespace[5pt]
\multicolumn{5}{@{}l}{\textbf{Tau PET} ($n=433$)} \\
\addlinespace[2pt]
p-tau217/A$\beta$42 & $0.78\,(0.58,0.97)$ & $0.72\,(0.55,0.89)$ & $0.85\,(0.59,1.12)$ & $0.71\,(0.51,0.90)$ \\
p-tau217 & $0.82\,(0.61,1.04)$ & $0.72\,(0.55,0.88)$ & $0.86\,(0.60,1.12)$ & $0.70\,(0.51,0.89)$ \\
A$\beta$42/A$\beta$40 & $0.32\,(0.17,0.47)$ & $0.21\,(0.14,0.28)$ & $0.27\,(0.09,0.45)$ & $0.10\,(0.04,0.17)$ \\
GFAP & $0.34\,(0.17,0.52)$ & $0.16\,(0.08,0.24)$ & $0.38\,(0.13,0.63)$ & $0.15\,(0.07,0.23)$ \\
NfL & $0.27\,(0.13,0.41)$ & $0.11\,(0.06,0.16)$ & $0.30\,(0.12,0.48)$ & $0.11\,(0.06,0.17)$ \\
Hippocampus/ICV & $0.31\,(0.17,0.45)$ & $0.19\,(0.11,0.26)$ & $0.27\,(0.16,0.38)$ & $0.15\,(0.09,0.22)$ \\
AD-signature thickness & $0.42\,(0.29,0.55)$ & $0.27\,(0.16,0.38)$ & $0.37\,(0.28,0.47)$ & $0.25\,(0.15,0.35)$ \\
FAQ total & $0.33\,(0.20,0.47)$ & $0.26\,(0.17,0.35)$ & $0.32\,(0.19,0.46)$ & $0.22\,(0.12,0.31)$ \\

\addlinespace[5pt]
\multicolumn{5}{@{}l}{\textbf{CSF} ($n=341$)} \\
\addlinespace[2pt]
p-tau217/A$\beta$42 & $0.97\,(0.70,1.24)$ & $0.82\,(0.62,1.02)$ & $0.80\,(0.55,1.05)$ & $0.61\,(0.44,0.77)$ \\
p-tau217 & $0.86\,(0.62,1.10)$ & $0.78\,(0.59,0.97)$ & $0.70\,(0.47,0.93)$ & $0.58\,(0.42,0.73)$ \\
A$\beta$42/A$\beta$40 & $0.63\,(0.37,0.89)$ & $0.38\,(0.25,0.51)$ & $0.42\,(0.20,0.64)$ & $0.23\,(0.12,0.34)$ \\
GFAP & $0.46\,(0.24,0.68)$ & $0.27\,(0.16,0.38)$ & $0.45\,(0.19,0.70)$ & $0.20\,(0.11,0.30)$ \\
NfL & $0.22\,(0.02,0.42)$ & $0.10\,(0.03,0.17)$ & $0.20\,(-0.03,0.42)$ & $0.08\,(0.02,0.14)$ \\
Hippocampus/ICV & $0.27\,(0.09,0.45)$ & $0.14\,(0.05,0.23)$ & $0.40\,(0.05,0.75)$ & $0.08\,(0.01,0.15)$ \\
AD-signature thickness & $0.36\,(0.15,0.56)$ & $0.15\,(0.07,0.24)$ & $0.42\,(0.06,0.79)$ & $0.11\,(0.04,0.19)$ \\
FAQ total & $0.35\,(0.18,0.52)$ & $0.25\,(0.17,0.34)$ & $0.28\,(0.07,0.49)$ & $0.16\,(0.08,0.24)$ \\

\addlinespace[5pt]
\multicolumn{5}{@{}l}{\textbf{FDG-PET} ($n=268$)} \\
\addlinespace[2pt]
p-tau217/A$\beta$42 & $0.21\,(0.08,0.34)$ & $0.12\,(0.04,0.20)$ & $0.29\,(0.16,0.41)$ & $0.10\,(0.03,0.18)$ \\
p-tau217 & $0.25\,(0.12,0.39)$ & $0.16\,(0.08,0.25)$ & $0.31\,(0.19,0.44)$ & $0.13\,(0.06,0.21)$ \\
A$\beta$42/A$\beta$40 & $0.21\,(0.06,0.35)$ & $0.03\,(-0.01,0.07)$ & $0.29\,(0.13,0.44)$ & $0.01\,(-0.02,0.04)$ \\
GFAP & $0.19\,(0.07,0.32)$ & $0.06\,(0.00,0.13)$ & $0.32\,(0.18,0.46)$ & $0.05\,(0.00,0.10)$ \\
NfL & $0.19\,(0.06,0.33)$ & $0.04\,(-0.01,0.10)$ & $0.28\,(0.14,0.42)$ & $0.03\,(-0.01,0.08)$ \\
Hippocampus/ICV & $0.24\,(0.10,0.38)$ & $0.12\,(0.04,0.19)$ & $0.36\,(0.23,0.49)$ & $0.10\,(0.03,0.17)$ \\
AD-signature thickness & $0.29\,(0.16,0.42)$ & $0.18\,(0.08,0.28)$ & $0.34\,(0.22,0.46)$ & $0.15\,(0.06,0.24)$ \\
FAQ total & $0.38\,(0.26,0.50)$ & $0.27\,(0.18,0.36)$ & $0.48\,(0.36,0.60)$ & $0.23\,(0.13,0.32)$ \\

\bottomrule
\end{tabular}
\endgroup
\end{table}

Table~\ref{tab:adni-cdrsb-marker-covariates} shows that the main candidate rankings are largely preserved after adjustment. p-tau217/A$\beta$42 and p-tau217 remain the leading candidates for amyloid PET, tau PET, and CSF, whereas FAQ has the largest recovery for FDG-PET. The richer adjustment set produces larger changes in some point estimates and greater separation between UR and BR, with wider UR intervals in several analyses. Because the adjustment set changes the target $\theta_C$, differences across the two adjustment sets need not reflect estimation error. Within a fixed adjustment set, however, the larger UR--BR discrepancies under full adjustment may reflect differences between the unrestricted and projected coefficients, as well as finite-sample effects from estimating additional nuisance functions.

\subsection{Sensitivity to estimation of \texorpdfstring{$\alpha_0$}{alpha0}}\label{sec:supp-alpha}

To assess sensitivity to the regression used to estimate $\alpha_0(x)=E_0\{\phi(M)\mid X=x\}$, we replace the primary $\alpha_0$ learner with multiresponse kernel ridge regression using a Gaussian kernel. All other analysis components, including the samples, basis functions, cross-fitting splits, outcome nuisance fits, and denominator estimates, are held fixed.

Table~\ref{tab:adni-alpha-kernel-ridge} shows the results. The candidate rankings are essentially unchanged: p-tau217/A$\beta$42 and p-tau217 remain the leading candidates for amyloid PET, tau PET, and CSF, whereas FAQ has the largest recovery estimate for FDG-PET. These results indicate that the ADNI conclusions are not sensitive to replacing the primary regression method for $\alpha_0$ with Gaussian kernel ridge regression. This sensitivity analysis concerns estimation of $\alpha_0$ and does not assess the basis restriction itself.

\begin{table}[htp!]
\centering
\caption{ADNI sensitivity analysis for estimation of $\alpha_0(x)=E_0\{\phi(M)\mid X=x\}$. BR estimates use multiresponse kernel ridge regression with a Gaussian kernel for $\alpha_0$; all other analysis choices match the primary analysis. Entries are estimates with 95\% Wald confidence intervals.}
\label{tab:adni-alpha-kernel-ridge}
\begingroup\renewcommand{\baselinestretch}{1}\fontsize{9}{11}\selectfont
\setlength{\tabcolsep}{3pt}\renewcommand{\arraystretch}{1.13}
\begin{tabular*}{\textwidth}{@{\extracolsep{\fill}}lcccc@{}}
\toprule
Candidate & Amyloid PET & Tau PET & CSF & FDG-PET \\
& $n=512$ & $n=433$ & $n=341$ & $n=268$ \\
\midrule
p-tau217/A$\beta$42 & $0.58\,(0.48,0.69)$ & $0.68\,(0.57,0.79)$ & $0.69\,(0.60,0.78)$ & $0.16\,(0.08,0.25)$ \\
p-tau217 & $0.58\,(0.48,0.67)$ & $0.68\,(0.56,0.79)$ & $0.65\,(0.56,0.74)$ & $0.19\,(0.10,0.27)$ \\
A$\beta$42/A$\beta$40 & $0.22\,(0.14,0.30)$ & $0.23\,(0.15,0.31)$ & $0.32\,(0.23,0.42)$ & $0.03\,(-0.01,0.07)$ \\
GFAP & $0.15\,(0.09,0.22)$ & $0.18\,(0.11,0.26)$ & $0.24\,(0.16,0.32)$ & $0.08\,(0.01,0.14)$ \\
NfL & $0.11\,(0.06,0.16)$ & $0.13\,(0.07,0.18)$ & $0.10\,(0.04,0.16)$ & $0.06\,(0.00,0.11)$ \\
Hippocampus/ICV & $0.21\,(0.14,0.29)$ & $0.21\,(0.14,0.28)$ & $0.15\,(0.08,0.22)$ & $0.14\,(0.06,0.21)$ \\
AD-signature thickness & $0.16\,(0.09,0.22)$ & $0.27\,(0.17,0.37)$ & $0.16\,(0.10,0.23)$ & $0.21\,(0.11,0.30)$ \\
FAQ total & $0.20\,(0.12,0.28)$ & $0.28\,(0.18,0.37)$ & $0.22\,(0.14,0.30)$ & $0.24\,(0.14,0.33)$ \\
\bottomrule
\end{tabular*}
\endgroup
\end{table}

\clearpage

\section{Mobilise-D Application}\label{sec:supp-mobilised}

\subsection{Measurements and analysis procedures}\label{sec:supp-mobilised-methods}

We provide details of the measurements, analytic samples, and estimation procedures for the Mobilise-D application in Section~\ref{sec:applications} of the main text. The Mobilise-D Clinical Validation Study is an observational study comprising four clinical cohorts: multiple sclerosis (MS), Parkinson's disease (PD), chronic obstructive pulmonary disease (COPD), and proximal femoral fracture (PFF) \citep{mikolaizak2022,Becker2026}.

We use measurements obtained at the baseline visit (T1) for all six analyses. In each analysis, $Y$ is a patient- or caregiver-reported outcome, whereas $X$ comprises five clinic-based assessments of mobility capacity and physical function. In all four cohorts, we use the Function Component total score of the Late-Life Function and Disability Instrument (LLFDI), a measure of self-reported physical functioning, as an outcome \citep{haley2002}. We additionally consider the 12-item Multiple Sclerosis Walking Scale (MSWS-12), which measures the impact of MS on walking ability, in MS \citep{hobart2003}, and MDS-UPDRS Part II (Motor Experiences of Daily Living) in PD \citep{goetz2008}. Table~\ref{tab:mobilised-measurements} summarizes the outcomes, clinical reference measurements, and sample sizes for each analysis.

\begin{table}[htbp]
\centering
\caption{Outcomes, clinical reference measurements, and final sample sizes in the six Mobilise-D analyses. All measurements are obtained at baseline (T1).}
\label{tab:mobilised-measurements}
\footnotesize
\begin{tabular}{@{}
  >{\raggedright\arraybackslash}p{0.10\linewidth}
  >{\raggedright\arraybackslash}p{0.22\linewidth}
  >{\raggedright\arraybackslash}p{\dimexpr0.68\linewidth-2em-6\tabcolsep\relax}
  >{\raggedleft\arraybackslash}p{2em}
  @{}}
\toprule
Cohort & Outcome $Y$ & Clinical reference measurements $X$ & $n$ \\
\midrule
MS & MSWS-12 & EDSS, T25FW mean time, 6MWD, SPPB total, dominant-hand grip strength & 479 \\
\addlinespace[0.25em]
PD & MDS-UPDRS Part II & MDS-UPDRS Part III, TUG, 6MWD, SPPB total, Mini-BESTest total & 514 \\
\addlinespace[0.25em]
MS & LLFDI Function Total & EDSS, T25FW mean time, 6MWD, SPPB total, dominant-hand grip strength & 489 \\
\addlinespace[0.25em]
PD & LLFDI Function Total & MDS-UPDRS Part III, TUG, 6MWD, SPPB total, Mini-BESTest total & 513 \\
\addlinespace[0.25em]
COPD & LLFDI Function Total & Best 6MWD, SPPB total, QMVC torque, dominant-hand grip strength, percent-predicted FEV$_1$ & 502 \\
\addlinespace[0.25em]
PFF & LLFDI Function Total & SPPB total, TUG, 6MWD, dominant-hand grip strength, Barthel Index total & 316 \\
\bottomrule
\end{tabular}
\vspace{3pt}
\begin{minipage}{\linewidth}
\footnotesize
EDSS, Expanded Disability Status Scale; T25FW, Timed 25-Foot Walk; 6MWD, 6-minute walk distance; SPPB, Short Physical Performance Battery; TUG, Timed Up and Go; Mini-BESTest, Mini-Balance Evaluation Systems Test; QMVC, quadriceps maximum voluntary contraction; FEV$_1$, forced expiratory volume in one second. MSWS-12, LLFDI, and MDS-UPDRS are defined in the text.
\end{minipage}
\end{table}

The 24 DMOs describe walking amount, walking pattern, pace, rhythm, and gait variability \citep{brittain2026}. We use the baseline weekly summaries included in the Mobilise-D dataset. Walking duration, step count, and walking-bout count are averaged across valid monitoring days. For measures based on the 90th percentile, the percentile is calculated separately for the specified walking bouts on each day, and the daily values are then averaged. Following \citet{buekers2025}, we require three to seven valid monitoring days, with more than 12 hours of waking wear time on each day. Within each analysis, all candidate and benchmark evaluations use the same analytic sample, restricted to participants with observed $Y$, all five components of $X$, and all 24 DMOs.

We estimate signal recovery using the UR and BR estimators with the same nuisance-learning procedures and cross-fitting schemes as in the ADNI analyses described in Section~\ref{sec:supp-adni-methods}. For the BR estimator, we use an additive quadratic B-spline basis with two degrees of freedom per DMO, yielding 48 basis functions for the panel and two for each individual DMO. As in the ADNI analysis, we estimate $\alpha_0$ by multivariate ridge regression on the original components of $X$, with an intercept. We first treat all 24 DMOs jointly as a single candidate, $M=(M_1,\ldots,M_{24})$. For this analysis, we estimate $R^2(Y\mid M)$ and $R^2(X_k\mid M)$, $k=1,\ldots,5$, from held-out Super Learner predictions using the same learner library and three-fold cross-fitting as for the UR estimator. We summarize reference prediction by the mean $5^{-1}\sum_{k=1}^5\hat R^2(X_k\mid M)$.

We then evaluate the DMOs individually by setting $M=M_j$, $j=1,\ldots,24$, and denote the corresponding recovery coefficient by $\theta_j$. For the individual-DMO rankings in Figure~\ref{fig:mobilised-individual-dmo} of the main text, we compare the UR and BR estimates of $\theta_j$, $R^2(Y\mid M_j)$, and the average absolute Spearman correlation with the five clinical reference measurements, $5^{-1}\sum_{k=1}^5|\hat\rho_S(X_k,M_j)|$, together with AUC. For AUC, we define $X^+$ by thresholding one prespecified component of $X$: EDSS $\geq6.0$ for MS \citep{kurtzke1983}, MDS-UPDRS Part III $\geq33$ for PD \citep{martinezmartin2015}, percent-predicted FEV$_1 <50\%$ for COPD \citep{gold2025}, and SPPB $\leq9$ for PFF \citep{chen2020}.

\subsection{Numerical results}
\label{sec:supp-mobilised-results}

\paragraph*{Joint DMO panel}

Table~\ref{tab:mobilised-complete-numerical-results} gives the numerical results for the joint 24-DMO panel summarized in Section~\ref{sec:applications} of the main text. Across the six analyses, the 24-DMO panel predicts the reported outcome less well than the clinical reference battery. Nevertheless, signal recovery is high in several cohort--outcome analyses even though the individual clinical reference measurements are only moderately predictable from the DMO panel. This pattern is most pronounced in PFF and COPD. The PFF analysis yields the largest estimated signal recovery among the six cohort--outcome analyses. This finding is compatible with previous evidence that real-world walking measures capture clinically relevant dimensions of mobility after PFF and distinguish stages of postoperative recovery \citep{Eckert2026}.

\begin{table}[htbp]
\centering
\caption{Complete numerical results for the joint 24-DMO panel in the six baseline Mobilise-D analyses. UR estimates target $\theta$, whereas BR estimates target the projected coefficient $\theta_V$. Entries are estimates with 95\% confidence intervals. Reference prediction is summarized by the arithmetic mean $5^{-1}\sum_{k=1}^5 R^2(X_k\mid M)$ across the five clinical reference measurements.}
\label{tab:mobilised-complete-numerical-results}

\begingroup
\fontsize{7.5}{9}\selectfont
\setlength{\tabcolsep}{2pt}
\renewcommand{\arraystretch}{1.16}

\begin{tabular}{@{}llrccccc@{}}
\toprule
&&&
\multicolumn{2}{c}{Outcome prediction}
& \multicolumn{1}{c}{Reference prediction}
& \multicolumn{2}{c}{Signal recovery} \\
\cmidrule(lr){4-5}
\cmidrule(lr){6-6}
\cmidrule(l){7-8}
Cohort & Outcome & $n$ & $R^2(Y\mid X)$ & $R^2(Y\mid M)$ & Mean $R^2(X_k\mid M)$ & UR & BR \\
\midrule
MS & MSWS-12 & 479 & $0.540\,(0.475,0.604)$ & $0.346\,(0.270,0.422)$ & $0.371\,(0.328,0.415)$ & $0.603\,(0.555,0.651)$ & $0.623\,(0.570,0.676)$ \\
PD & MDS-UPDRS II & 514 & $0.269\,(0.199,0.339)$ & $0.128\,(0.064,0.193)$ & $0.202\,(0.159,0.245)$ & $0.151\,(0.073,0.229)$ & $0.362\,(0.216,0.508)$ \\
MS & LLFDI & 489 & $0.615\,(0.565,0.665)$ & $0.357\,(0.284,0.430)$ & $0.393\,(0.352,0.434)$ & $0.524\,(0.466,0.581)$ & $0.562\,(0.506,0.617)$ \\
PD & LLFDI & 513 & $0.346\,(0.290,0.402)$ & $0.187\,(0.124,0.250)$ & $0.214\,(0.170,0.257)$ & $0.397\,(0.339,0.455)$ & $0.461\,(0.391,0.531)$ \\
COPD & LLFDI & 502 & $0.390\,(0.324,0.457)$ & $0.208\,(0.140,0.276)$ & $0.204\,(0.170,0.237)$ & $0.613\,(0.537,0.689)$ & $0.645\,(0.571,0.719)$ \\
PFF & LLFDI & 316 & $0.686\,(0.625,0.746)$ & $0.578\,(0.513,0.643)$ & $0.407\,(0.366,0.449)$ & $0.765\,(0.708,0.822)$ & $0.768\,(0.710,0.826)$ \\

\bottomrule
\end{tabular}
\endgroup
\end{table}

The two PD analyses use the same five clinical reference measurements but different outcomes. Both estimators give lower recovery when MDS-UPDRS Part II, rather than LLFDI Function Total, defines $Y$, although the difference is more pronounced under UR. MDS-UPDRS Part II covers motor experiences beyond walking, including speech, swallowing, dressing, handwriting, and tremor \citep{goetz2008}, which may partly explain the weaker recovery by walking-based DMOs. These results suggest that the degree of recovery depends on the outcome used to define the reference signal, even when the reference measurements and candidate panel remain unchanged.

\paragraph*{Individual DMOs}

Tables~\ref{tab:mobilised-marker-ms-msws12-t1}--\ref{tab:mobilised-marker-pff-llfdi-t1} give numerical results for the 24 individual DMOs in the six baseline Mobilise-D analyses. For each DMO, we report outcome prediction, the average of the five component-specific reference-prediction coefficients, and the UR and BR estimates of signal recovery. The reference-prediction measure reported here is the mean $R^2(X_k\mid M_j)$, rather than the AUC and average absolute Spearman correlation used in Figure~\ref{fig:mobilised-individual-dmo} of the main text. Estimation and inference otherwise follow the procedures described in Section~\ref{sec:supp-mobilised-methods}.

The numerical estimates support the outcome-prediction and recovery rankings shown in Figure~\ref{fig:mobilised-individual-dmo} of the main text. Upper-percentile walking speed has the largest or among the largest recovery estimates in all six analyses, although walking amount is also prominent in COPD. UR and BR generally identify the same high-recovery DMOs, although their estimates and rankings differ more in the PD analysis with MDS-UPDRS Part II. These tables provide the magnitudes and uncertainty underlying the recovery comparisons summarized by the ranking figure.

\begin{table}[htp!]
\centering
\caption{Individual digital mobility outcomes in MS with MSWS-12 as the outcome at baseline (T1; $n=479$). Columns report $R^2(Y\mid M_j)$, mean $R^2(X_k\mid M_j)$ across the five clinical reference measurements, and the UR and BR signal recovery estimates. Entries are estimates (95\% confidence intervals); estimates and intervals are not truncated.}
\label{tab:mobilised-marker-ms-msws12-t1}
\begingroup
\fontsize{7.5}{8.6}\selectfont
\setlength{\tabcolsep}{1.5pt}
\renewcommand{\arraystretch}{1.02}
\begin{tabular}{@{}>{\raggedright\arraybackslash}p{0.255\textwidth}cccc@{}}
\toprule
 & Outcome prediction & Reference prediction & \multicolumn{2}{c}{Signal recovery} \\
\cmidrule(lr){2-2}\cmidrule(lr){3-3}\cmidrule(l){4-5}
DMO & $R^2(Y\mid M_j)$ & Mean $R^2(X_k\mid M_j)$ & UR & BR \\
\midrule
\addlinespace[1pt]
\multicolumn{5}{@{}l}{\textit{Walking amount}} \\
Walking duration & $0.201\,(0.132,\,0.269)$ & $0.220\,(0.171,\,0.269)$ & $0.303\,(0.238,\,0.368)$ & $0.301\,(0.233,\,0.370)$ \\
Steps & $0.244\,(0.171,\,0.317)$ & $0.250\,(0.203,\,0.298)$ & $0.364\,(0.299,\,0.428)$ & $0.366\,(0.297,\,0.434)$ \\
\addlinespace[1pt]
\multicolumn{5}{@{}l}{\textit{Walking pattern}} \\
Total walking bouts & $0.150\,(0.085,\,0.216)$ & $0.161\,(0.113,\,0.210)$ & $0.203\,(0.146,\,0.260)$ & $0.197\,(0.137,\,0.257)$ \\
Bouts $\geq$10 s & $0.133\,(0.060,\,0.205)$ & $0.161\,(0.111,\,0.210)$ & $0.201\,(0.139,\,0.263)$ & $0.209\,(0.147,\,0.270)$ \\
Bouts $\geq$30 s & $0.134\,(0.071,\,0.198)$ & $0.184\,(0.132,\,0.236)$ & $0.245\,(0.178,\,0.311)$ & $0.252\,(0.182,\,0.323)$ \\
Bouts $\geq$60 s & $0.166\,(0.103,\,0.230)$ & $0.190\,(0.142,\,0.239)$ & $0.288\,(0.217,\,0.358)$ & $0.293\,(0.220,\,0.365)$ \\
Mean bout duration & $0.008\,(-0.009,\,0.024)$ & $0.014\,(-0.004,\,0.031)$ & $0.026\,(0.007,\,0.044)$ & $0.020\,(0.000,\,0.040)$ \\
P90 bout duration & $0.054\,(0.014,\,0.093)$ & $0.105\,(0.064,\,0.145)$ & $0.133\,(0.087,\,0.180)$ & $0.146\,(0.090,\,0.201)$ \\
Bout-duration variability & $0.128\,(0.069,\,0.187)$ & $0.207\,(0.160,\,0.253)$ & $0.320\,(0.254,\,0.387)$ & $0.283\,(0.213,\,0.353)$ \\
\addlinespace[1pt]
\multicolumn{5}{@{}l}{\textit{Pace}} \\
Speed (10-30 s) & $0.191\,(0.125,\,0.256)$ & $0.219\,(0.171,\,0.267)$ & $0.354\,(0.291,\,0.417)$ & $0.326\,(0.260,\,0.392)$ \\
Stride length (10-30 s) & $0.011\,(-0.025,\,0.048)$ & $0.079\,(0.038,\,0.120)$ & $0.118\,(0.074,\,0.162)$ & $0.094\,(0.047,\,0.141)$ \\
P90 speed ($\geq$10 s) & $0.274\,(0.196,\,0.351)$ & $0.318\,(0.273,\,0.362)$ & $0.511\,(0.451,\,0.571)$ & $0.485\,(0.423,\,0.546)$ \\
Speed ($\geq$30 s) & $0.271\,(0.199,\,0.344)$ & $0.297\,(0.251,\,0.343)$ & $0.484\,(0.421,\,0.548)$ & $0.467\,(0.403,\,0.530)$ \\
Stride length ($\geq$30 s) & $0.081\,(0.028,\,0.133)$ & $0.168\,(0.118,\,0.218)$ & $0.246\,(0.180,\,0.312)$ & $0.206\,(0.142,\,0.269)$ \\
P90 speed ($\geq$30 s) & $0.297\,(0.219,\,0.374)$ & $0.358\,(0.316,\,0.400)$ & $0.546\,(0.484,\,0.607)$ & $0.513\,(0.449,\,0.578)$ \\
\addlinespace[1pt]
\multicolumn{5}{@{}l}{\textit{Rhythm}} \\
Mean cadence & $0.213\,(0.144,\,0.283)$ & $0.146\,(0.107,\,0.184)$ & $0.253\,(0.189,\,0.317)$ & $0.244\,(0.182,\,0.306)$ \\
Mean stride duration & $0.095\,(0.048,\,0.143)$ & $0.067\,(0.034,\,0.101)$ & $0.138\,(0.097,\,0.179)$ & $0.118\,(0.079,\,0.158)$ \\
Cadence ($\geq$30 s) & $0.309\,(0.235,\,0.382)$ & $0.233\,(0.192,\,0.275)$ & $0.428\,(0.361,\,0.495)$ & $0.413\,(0.344,\,0.481)$ \\
Stride duration ($\geq$30 s) & $0.204\,(0.135,\,0.273)$ & $0.152\,(0.106,\,0.198)$ & $0.293\,(0.233,\,0.354)$ & $0.288\,(0.219,\,0.357)$ \\
P90 cadence ($\geq$30 s) & $0.345\,(0.270,\,0.419)$ & $0.277\,(0.237,\,0.316)$ & $0.470\,(0.410,\,0.531)$ & $0.473\,(0.407,\,0.540)$ \\
\addlinespace[1pt]
\multicolumn{5}{@{}l}{\textit{Gait variability}} \\
Cadence variability & $-0.006\,(-0.030,\,0.019)$ & $-0.009\,(-0.021,\,0.003)$ & $0.028\,(0.009,\,0.047)$ & $0.013\,(-0.004,\,0.030)$ \\
Stride-duration variability & $0.064\,(0.015,\,0.114)$ & $0.058\,(0.019,\,0.098)$ & $0.092\,(0.052,\,0.133)$ & $0.066\,(0.032,\,0.100)$ \\
Speed variability ($\geq$30 s) & $0.082\,(0.032,\,0.132)$ & $0.120\,(0.075,\,0.165)$ & $0.183\,(0.121,\,0.244)$ & $0.195\,(0.138,\,0.251)$ \\
Stride-length variability ($\geq$30 s) & $0.018\,(-0.007,\,0.044)$ & $0.026\,(-0.004,\,0.056)$ & $0.050\,(0.013,\,0.087)$ & $0.061\,(0.023,\,0.098)$ \\
\bottomrule
\end{tabular}
\endgroup
\end{table}

\clearpage

\begin{table}[htp!]
\centering
\caption{Individual digital mobility outcomes in PD with MDS-UPDRS Part II as the outcome at baseline (T1; $n=514$). Columns report $R^2(Y\mid M_j)$, mean $R^2(X_k\mid M_j)$ across the five clinical reference measurements, and the UR and BR signal recovery estimates. Entries are estimates (95\% confidence intervals); estimates and intervals are not truncated.}
\label{tab:mobilised-marker-pd-mdsupdrs2-t1}
\begingroup
\fontsize{7.5}{8.6}\selectfont
\setlength{\tabcolsep}{1.5pt}
\renewcommand{\arraystretch}{1.02}
\begin{tabular}{@{}>{\raggedright\arraybackslash}p{0.255\textwidth}cccc@{}}
\toprule
 & Outcome prediction & Reference prediction & \multicolumn{2}{c}{Signal recovery} \\
\cmidrule(lr){2-2}\cmidrule(lr){3-3}\cmidrule(l){4-5}
DMO & $R^2(Y\mid M_j)$ & Mean $R^2(X_k\mid M_j)$ & UR & BR \\
\midrule
\addlinespace[1pt]
\multicolumn{5}{@{}l}{\textit{Walking amount}} \\
Walking duration & $0.008\,(-0.021,\,0.037)$ & $0.069\,(0.032,\,0.106)$ & $-0.001\,(-0.071,\,0.070)$ & $0.074\,(0.014,\,0.135)$ \\
Steps & $0.005\,(-0.024,\,0.033)$ & $0.076\,(0.036,\,0.116)$ & $0.005\,(-0.067,\,0.078)$ & $0.079\,(0.016,\,0.142)$ \\
\addlinespace[1pt]
\multicolumn{5}{@{}l}{\textit{Walking pattern}} \\
Total walking bouts & $-0.001\,(-0.039,\,0.037)$ & $0.067\,(0.032,\,0.103)$ & $0.012\,(-0.058,\,0.082)$ & $0.116\,(0.052,\,0.180)$ \\
Bouts $\geq$10 s & $-0.004\,(-0.035,\,0.028)$ & $0.061\,(0.029,\,0.093)$ & $0.004\,(-0.060,\,0.067)$ & $0.091\,(0.035,\,0.148)$ \\
Bouts $\geq$30 s & $-0.019\,(-0.042,\,0.003)$ & $0.054\,(0.025,\,0.083)$ & $-0.011\,(-0.068,\,0.045)$ & $0.054\,(0.012,\,0.096)$ \\
Bouts $\geq$60 s & $-0.028\,(-0.046,\,-0.010)$ & $0.010\,(-0.013,\,0.033)$ & $-0.045\,(-0.102,\,0.012)$ & $0.016\,(-0.012,\,0.044)$ \\
Mean bout duration & $-0.015\,(-0.025,\,-0.006)$ & $0.000\,(-0.010,\,0.010)$ & $-0.058\,(-0.105,\,-0.012)$ & $0.006\,(-0.010,\,0.022)$ \\
P90 bout duration & $-0.019\,(-0.033,\,-0.005)$ & $0.040\,(0.004,\,0.076)$ & $-0.009\,(-0.085,\,0.066)$ & $0.110\,(0.024,\,0.196)$ \\
Bout-duration variability & $-0.014\,(-0.028,\,0.001)$ & $0.007\,(-0.011,\,0.025)$ & $-0.061\,(-0.118,\,-0.003)$ & $0.003\,(-0.010,\,0.016)$ \\
\addlinespace[1pt]
\multicolumn{5}{@{}l}{\textit{Pace}} \\
Speed (10-30 s) & $0.082\,(0.028,\,0.136)$ & $0.155\,(0.112,\,0.197)$ & $0.124\,(0.047,\,0.202)$ & $0.207\,(0.108,\,0.305)$ \\
Stride length (10-30 s) & $0.050\,(-0.003,\,0.103)$ & $0.133\,(0.086,\,0.180)$ & $0.102\,(0.028,\,0.177)$ & $0.171\,(0.078,\,0.263)$ \\
P90 speed ($\geq$10 s) & $0.065\,(0.011,\,0.119)$ & $0.184\,(0.138,\,0.231)$ & $0.141\,(0.051,\,0.230)$ & $0.221\,(0.116,\,0.326)$ \\
Speed ($\geq$30 s) & $0.078\,(0.026,\,0.130)$ & $0.151\,(0.107,\,0.195)$ & $0.123\,(0.040,\,0.207)$ & $0.178\,(0.086,\,0.269)$ \\
Stride length ($\geq$30 s) & $0.054\,(0.002,\,0.106)$ & $0.163\,(0.112,\,0.214)$ & $0.122\,(0.035,\,0.209)$ & $0.190\,(0.088,\,0.292)$ \\
P90 speed ($\geq$30 s) & $0.073\,(0.018,\,0.128)$ & $0.198\,(0.152,\,0.244)$ & $0.159\,(0.071,\,0.246)$ & $0.216\,(0.115,\,0.316)$ \\
\addlinespace[1pt]
\multicolumn{5}{@{}l}{\textit{Rhythm}} \\
Mean cadence & $-0.015\,(-0.036,\,0.006)$ & $-0.010\,(-0.018,\,-0.002)$ & $-0.047\,(-0.091,\,-0.003)$ & $0.006\,(-0.010,\,0.023)$ \\
Mean stride duration & $-0.019\,(-0.036,\,-0.002)$ & $-0.002\,(-0.010,\,0.006)$ & $-0.059\,(-0.109,\,-0.010)$ & $0.007\,(-0.012,\,0.027)$ \\
Cadence ($\geq$30 s) & $0.010\,(-0.017,\,0.038)$ & $0.005\,(-0.010,\,0.020)$ & $-0.038\,(-0.089,\,0.013)$ & $0.025\,(-0.003,\,0.052)$ \\
Stride duration ($\geq$30 s) & $0.001\,(-0.023,\,0.026)$ & $0.015\,(-0.005,\,0.035)$ & $-0.023\,(-0.073,\,0.028)$ & $0.032\,(0.000,\,0.063)$ \\
P90 cadence ($\geq$30 s) & $0.007\,(-0.030,\,0.044)$ & $0.037\,(0.011,\,0.063)$ & $-0.016\,(-0.074,\,0.043)$ & $0.044\,(0.007,\,0.080)$ \\
\addlinespace[1pt]
\multicolumn{5}{@{}l}{\textit{Gait variability}} \\
Cadence variability & $-0.004\,(-0.050,\,0.042)$ & $0.004\,(-0.019,\,0.028)$ & $-0.008\,(-0.074,\,0.057)$ & $0.055\,(0.005,\,0.105)$ \\
Stride-duration variability & $-0.019\,(-0.029,\,-0.009)$ & $-0.013\,(-0.024,\,-0.002)$ & $-0.037\,(-0.091,\,0.017)$ & $0.013\,(-0.012,\,0.039)$ \\
Speed variability ($\geq$30 s) & $0.015\,(-0.013,\,0.044)$ & $0.107\,(0.072,\,0.141)$ & $0.071\,(0.010,\,0.132)$ & $0.117\,(0.052,\,0.182)$ \\
Stride-length variability ($\geq$30 s) & $-0.007\,(-0.026,\,0.011)$ & $0.066\,(0.036,\,0.096)$ & $0.033\,(-0.028,\,0.094)$ & $0.096\,(0.037,\,0.154)$ \\
\bottomrule
\end{tabular}
\endgroup
\end{table}

\clearpage

\begin{table}[htp!]
\centering
\caption{Individual digital mobility outcomes in MS with LLFDI Function Total as the outcome at baseline (T1; $n=489$). Columns report $R^2(Y\mid M_j)$, mean $R^2(X_k\mid M_j)$ across the five clinical reference measurements, and the UR and BR signal recovery estimates. Entries are estimates (95\% confidence intervals); estimates and intervals are not truncated.}
\label{tab:mobilised-marker-ms-llfdi-t1}
\begingroup
\fontsize{7.5}{8.6}\selectfont
\setlength{\tabcolsep}{1.5pt}
\renewcommand{\arraystretch}{1.02}
\begin{tabular}{@{}>{\raggedright\arraybackslash}p{0.255\textwidth}cccc@{}}
\toprule
 & Outcome prediction & Reference prediction & \multicolumn{2}{c}{Signal recovery} \\
\cmidrule(lr){2-2}\cmidrule(lr){3-3}\cmidrule(l){4-5}
DMO & $R^2(Y\mid M_j)$ & Mean $R^2(X_k\mid M_j)$ & UR & BR \\
\midrule
\addlinespace[1pt]
\multicolumn{5}{@{}l}{\textit{Walking amount}} \\
Walking duration & $0.201\,(0.136,\,0.266)$ & $0.232\,(0.183,\,0.282)$ & $0.278\,(0.211,\,0.345)$ & $0.290\,(0.224,\,0.355)$ \\
Steps & $0.253\,(0.177,\,0.330)$ & $0.264\,(0.216,\,0.312)$ & $0.339\,(0.272,\,0.405)$ & $0.347\,(0.280,\,0.413)$ \\
\addlinespace[1pt]
\multicolumn{5}{@{}l}{\textit{Walking pattern}} \\
Total walking bouts & $0.106\,(0.047,\,0.165)$ & $0.170\,(0.121,\,0.218)$ & $0.150\,(0.089,\,0.210)$ & $0.184\,(0.128,\,0.240)$ \\
Bouts $\geq$10 s & $0.126\,(0.068,\,0.183)$ & $0.177\,(0.127,\,0.226)$ & $0.166\,(0.102,\,0.231)$ & $0.198\,(0.143,\,0.254)$ \\
Bouts $\geq$30 s & $0.157\,(0.089,\,0.225)$ & $0.176\,(0.124,\,0.228)$ & $0.221\,(0.153,\,0.290)$ & $0.241\,(0.176,\,0.306)$ \\
Bouts $\geq$60 s & $0.212\,(0.132,\,0.293)$ & $0.196\,(0.147,\,0.246)$ & $0.284\,(0.213,\,0.356)$ & $0.281\,(0.208,\,0.354)$ \\
Mean bout duration & $0.007\,(-0.008,\,0.021)$ & $0.011\,(-0.007,\,0.029)$ & $0.025\,(0.005,\,0.046)$ & $0.026\,(0.005,\,0.047)$ \\
P90 bout duration & $0.093\,(0.054,\,0.133)$ & $0.107\,(0.066,\,0.147)$ & $0.101\,(0.045,\,0.157)$ & $0.142\,(0.091,\,0.194)$ \\
Bout-duration variability & $0.179\,(0.120,\,0.238)$ & $0.210\,(0.155,\,0.265)$ & $0.274\,(0.203,\,0.345)$ & $0.265\,(0.196,\,0.334)$ \\
\addlinespace[1pt]
\multicolumn{5}{@{}l}{\textit{Pace}} \\
Speed (10-30 s) & $0.203\,(0.145,\,0.260)$ & $0.219\,(0.169,\,0.269)$ & $0.288\,(0.223,\,0.354)$ & $0.291\,(0.225,\,0.356)$ \\
Stride length (10-30 s) & $0.028\,(-0.015,\,0.072)$ & $0.068\,(0.023,\,0.113)$ & $0.079\,(0.030,\,0.129)$ & $0.086\,(0.044,\,0.128)$ \\
P90 speed ($\geq$10 s) & $0.325\,(0.258,\,0.392)$ & $0.329\,(0.285,\,0.373)$ & $0.466\,(0.401,\,0.530)$ & $0.442\,(0.377,\,0.507)$ \\
Speed ($\geq$30 s) & $0.288\,(0.220,\,0.355)$ & $0.323\,(0.279,\,0.367)$ & $0.436\,(0.363,\,0.508)$ & $0.422\,(0.354,\,0.490)$ \\
Stride length ($\geq$30 s) & $0.109\,(0.055,\,0.162)$ & $0.181\,(0.130,\,0.232)$ & $0.208\,(0.141,\,0.275)$ & $0.202\,(0.137,\,0.266)$ \\
P90 speed ($\geq$30 s) & $0.363\,(0.304,\,0.422)$ & $0.375\,(0.334,\,0.416)$ & $0.506\,(0.445,\,0.568)$ & $0.472\,(0.409,\,0.535)$ \\
\addlinespace[1pt]
\multicolumn{5}{@{}l}{\textit{Rhythm}} \\
Mean cadence & $0.151\,(0.102,\,0.201)$ & $0.150\,(0.112,\,0.188)$ & $0.206\,(0.151,\,0.260)$ & $0.199\,(0.145,\,0.254)$ \\
Mean stride duration & $0.090\,(0.049,\,0.131)$ & $0.056\,(0.024,\,0.089)$ & $0.113\,(0.074,\,0.152)$ & $0.106\,(0.069,\,0.144)$ \\
Cadence ($\geq$30 s) & $0.262\,(0.203,\,0.321)$ & $0.234\,(0.191,\,0.277)$ & $0.353\,(0.287,\,0.420)$ & $0.347\,(0.281,\,0.413)$ \\
Stride duration ($\geq$30 s) & $0.200\,(0.141,\,0.259)$ & $0.152\,(0.105,\,0.200)$ & $0.260\,(0.199,\,0.322)$ & $0.259\,(0.194,\,0.325)$ \\
P90 cadence ($\geq$30 s) & $0.316\,(0.254,\,0.378)$ & $0.278\,(0.238,\,0.319)$ & $0.396\,(0.333,\,0.460)$ & $0.405\,(0.339,\,0.471)$ \\
\addlinespace[1pt]
\multicolumn{5}{@{}l}{\textit{Gait variability}} \\
Cadence variability & $0.013\,(-0.007,\,0.032)$ & $-0.005\,(-0.018,\,0.009)$ & $0.015\,(-0.003,\,0.033)$ & $0.014\,(-0.003,\,0.031)$ \\
Stride-duration variability & $0.023\,(-0.015,\,0.062)$ & $0.063\,(0.025,\,0.101)$ & $0.058\,(0.022,\,0.094)$ & $0.045\,(0.021,\,0.069)$ \\
Speed variability ($\geq$30 s) & $0.117\,(0.065,\,0.169)$ & $0.128\,(0.083,\,0.174)$ & $0.181\,(0.124,\,0.238)$ & $0.199\,(0.147,\,0.251)$ \\
Stride-length variability ($\geq$30 s) & $0.038\,(0.009,\,0.067)$ & $0.035\,(0.004,\,0.065)$ & $0.066\,(0.030,\,0.102)$ & $0.074\,(0.036,\,0.113)$ \\
\bottomrule
\end{tabular}
\endgroup
\end{table}

\clearpage

\begin{table}[htp!]
\centering
\caption{Individual digital mobility outcomes in PD with LLFDI Function Total as the outcome at baseline (T1; $n=513$). Columns report $R^2(Y\mid M_j)$, mean $R^2(X_k\mid M_j)$ across the five clinical reference measurements, and the UR and BR signal recovery estimates. Entries are estimates (95\% confidence intervals); estimates and intervals are not truncated.}
\label{tab:mobilised-marker-pd-llfdi-t1}
\begingroup
\fontsize{7.5}{8.6}\selectfont
\setlength{\tabcolsep}{1.5pt}
\renewcommand{\arraystretch}{1.02}
\begin{tabular}{@{}>{\raggedright\arraybackslash}p{0.255\textwidth}cccc@{}}
\toprule
 & Outcome prediction & Reference prediction & \multicolumn{2}{c}{Signal recovery} \\
\cmidrule(lr){2-2}\cmidrule(lr){3-3}\cmidrule(l){4-5}
DMO & $R^2(Y\mid M_j)$ & Mean $R^2(X_k\mid M_j)$ & UR & BR \\
\midrule
\addlinespace[1pt]
\multicolumn{5}{@{}l}{\textit{Walking amount}} \\
Walking duration & $0.082\,(0.040,\,0.124)$ & $0.079\,(0.042,\,0.117)$ & $0.152\,(0.103,\,0.200)$ & $0.130\,(0.074,\,0.187)$ \\
Steps & $0.091\,(0.047,\,0.136)$ & $0.088\,(0.048,\,0.129)$ & $0.167\,(0.114,\,0.221)$ & $0.150\,(0.090,\,0.210)$ \\
\addlinespace[1pt]
\multicolumn{5}{@{}l}{\textit{Walking pattern}} \\
Total walking bouts & $0.056\,(0.014,\,0.097)$ & $0.065\,(0.033,\,0.098)$ & $0.151\,(0.106,\,0.195)$ & $0.145\,(0.090,\,0.199)$ \\
Bouts $\geq$10 s & $0.065\,(0.025,\,0.104)$ & $0.060\,(0.029,\,0.090)$ & $0.134\,(0.093,\,0.176)$ & $0.121\,(0.072,\,0.170)$ \\
Bouts $\geq$30 s & $0.038\,(0.002,\,0.073)$ & $0.059\,(0.029,\,0.088)$ & $0.110\,(0.072,\,0.149)$ & $0.077\,(0.037,\,0.118)$ \\
Bouts $\geq$60 s & $0.019\,(-0.010,\,0.049)$ & $0.016\,(-0.005,\,0.038)$ & $0.045\,(0.019,\,0.070)$ & $0.036\,(0.004,\,0.068)$ \\
Mean bout duration & $0.004\,(-0.015,\,0.022)$ & $-0.007\,(-0.016,\,0.002)$ & $0.004\,(-0.009,\,0.018)$ & $0.011\,(-0.006,\,0.028)$ \\
P90 bout duration & $0.004\,(-0.022,\,0.031)$ & $0.029\,(-0.009,\,0.067)$ & $0.052\,(0.015,\,0.090)$ & $0.056\,(0.026,\,0.085)$ \\
Bout-duration variability & $0.016\,(-0.015,\,0.046)$ & $0.015\,(-0.003,\,0.032)$ & $0.035\,(0.011,\,0.059)$ & $0.023\,(-0.002,\,0.048)$ \\
\addlinespace[1pt]
\multicolumn{5}{@{}l}{\textit{Pace}} \\
Speed (10-30 s) & $0.093\,(0.044,\,0.143)$ & $0.162\,(0.119,\,0.205)$ & $0.307\,(0.249,\,0.365)$ & $0.310\,(0.241,\,0.378)$ \\
Stride length (10-30 s) & $0.064\,(0.017,\,0.112)$ & $0.123\,(0.076,\,0.170)$ & $0.242\,(0.185,\,0.299)$ & $0.251\,(0.183,\,0.319)$ \\
P90 speed ($\geq$10 s) & $0.153\,(0.102,\,0.204)$ & $0.179\,(0.131,\,0.228)$ & $0.340\,(0.278,\,0.402)$ & $0.342\,(0.273,\,0.411)$ \\
Speed ($\geq$30 s) & $0.137\,(0.089,\,0.186)$ & $0.152\,(0.104,\,0.200)$ & $0.295\,(0.233,\,0.356)$ & $0.290\,(0.222,\,0.357)$ \\
Stride length ($\geq$30 s) & $0.124\,(0.078,\,0.171)$ & $0.160\,(0.108,\,0.211)$ & $0.264\,(0.205,\,0.322)$ & $0.284\,(0.218,\,0.350)$ \\
P90 speed ($\geq$30 s) & $0.187\,(0.134,\,0.240)$ & $0.187\,(0.139,\,0.235)$ & $0.347\,(0.284,\,0.409)$ & $0.359\,(0.292,\,0.427)$ \\
\addlinespace[1pt]
\multicolumn{5}{@{}l}{\textit{Rhythm}} \\
Mean cadence & $0.008\,(-0.007,\,0.023)$ & $-0.007\,(-0.015,\,0.001)$ & $0.013\,(-0.000,\,0.027)$ & $0.011\,(-0.006,\,0.029)$ \\
Mean stride duration & $-0.004\,(-0.015,\,0.007)$ & $-0.007\,(-0.017,\,0.002)$ & $0.013\,(-0.003,\,0.029)$ & $0.013\,(-0.006,\,0.032)$ \\
Cadence ($\geq$30 s) & $0.016\,(-0.006,\,0.038)$ & $0.006\,(-0.009,\,0.021)$ & $0.030\,(0.008,\,0.053)$ & $0.042\,(0.013,\,0.071)$ \\
Stride duration ($\geq$30 s) & $0.030\,(0.001,\,0.059)$ & $0.010\,(-0.010,\,0.031)$ & $0.056\,(0.026,\,0.087)$ & $0.063\,(0.027,\,0.099)$ \\
P90 cadence ($\geq$30 s) & $0.037\,(0.003,\,0.070)$ & $0.034\,(0.008,\,0.059)$ & $0.085\,(0.050,\,0.121)$ & $0.094\,(0.053,\,0.135)$ \\
\addlinespace[1pt]
\multicolumn{5}{@{}l}{\textit{Gait variability}} \\
Cadence variability & $0.012\,(-0.013,\,0.037)$ & $0.021\,(-0.001,\,0.044)$ & $0.045\,(0.016,\,0.074)$ & $0.049\,(0.013,\,0.085)$ \\
Stride-duration variability & $-0.021\,(-0.040,\,-0.002)$ & $-0.006\,(-0.015,\,0.003)$ & $0.007\,(-0.005,\,0.019)$ & $0.007\,(-0.008,\,0.022)$ \\
Speed variability ($\geq$30 s) & $0.110\,(0.058,\,0.162)$ & $0.096\,(0.061,\,0.131)$ & $0.201\,(0.147,\,0.254)$ & $0.204\,(0.147,\,0.261)$ \\
Stride-length variability ($\geq$30 s) & $0.069\,(0.028,\,0.111)$ & $0.067\,(0.037,\,0.097)$ & $0.132\,(0.088,\,0.177)$ & $0.145\,(0.093,\,0.197)$ \\
\bottomrule
\end{tabular}
\endgroup
\end{table}

\clearpage

\begin{table}[htp!]
\centering
\caption{Individual digital mobility outcomes in COPD with LLFDI Function Total as the outcome at baseline (T1; $n=502$). Columns report $R^2(Y\mid M_j)$, mean $R^2(X_k\mid M_j)$ across the five clinical reference measurements, and the UR and BR signal recovery estimates. Entries are estimates (95\% confidence intervals); estimates and intervals are not truncated.}
\label{tab:mobilised-marker-copd-llfdi-t1}
\begingroup
\fontsize{7.5}{8.6}\selectfont
\setlength{\tabcolsep}{1.5pt}
\renewcommand{\arraystretch}{1.02}
\begin{tabular}{@{}>{\raggedright\arraybackslash}p{0.255\textwidth}cccc@{}}
\toprule
 & Outcome prediction & Reference prediction & \multicolumn{2}{c}{Signal recovery} \\
\cmidrule(lr){2-2}\cmidrule(lr){3-3}\cmidrule(l){4-5}
DMO & $R^2(Y\mid M_j)$ & Mean $R^2(X_k\mid M_j)$ & UR & BR \\
\midrule
\addlinespace[1pt]
\multicolumn{5}{@{}l}{\textit{Walking amount}} \\
Walking duration & $0.167\,(0.096,\,0.238)$ & $0.135\,(0.104,\,0.167)$ & $0.457\,(0.379,\,0.536)$ & $0.463\,(0.378,\,0.548)$ \\
Steps & $0.164\,(0.093,\,0.236)$ & $0.139\,(0.107,\,0.171)$ & $0.478\,(0.399,\,0.557)$ & $0.476\,(0.391,\,0.561)$ \\
\addlinespace[1pt]
\multicolumn{5}{@{}l}{\textit{Walking pattern}} \\
Total walking bouts & $0.132\,(0.067,\,0.196)$ & $0.100\,(0.070,\,0.130)$ & $0.325\,(0.249,\,0.402)$ & $0.329\,(0.244,\,0.414)$ \\
Bouts $\geq$10 s & $0.163\,(0.091,\,0.235)$ & $0.114\,(0.082,\,0.146)$ & $0.375\,(0.300,\,0.451)$ & $0.385\,(0.303,\,0.467)$ \\
Bouts $\geq$30 s & $0.153\,(0.088,\,0.218)$ & $0.133\,(0.103,\,0.162)$ & $0.446\,(0.376,\,0.517)$ & $0.421\,(0.343,\,0.500)$ \\
Bouts $\geq$60 s & $0.083\,(0.033,\,0.133)$ & $0.103\,(0.076,\,0.130)$ & $0.378\,(0.308,\,0.448)$ & $0.315\,(0.238,\,0.391)$ \\
Mean bout duration & $0.090\,(0.050,\,0.130)$ & $0.034\,(0.009,\,0.058)$ & $0.109\,(0.053,\,0.165)$ & $0.108\,(0.056,\,0.159)$ \\
P90 bout duration & $0.064\,(0.018,\,0.110)$ & $0.069\,(0.042,\,0.096)$ & $0.231\,(0.150,\,0.311)$ & $0.210\,(0.141,\,0.279)$ \\
Bout-duration variability & $0.054\,(0.018,\,0.091)$ & $0.081\,(0.053,\,0.108)$ & $0.282\,(0.214,\,0.351)$ & $0.255\,(0.177,\,0.332)$ \\
\addlinespace[1pt]
\multicolumn{5}{@{}l}{\textit{Pace}} \\
Speed (10-30 s) & $0.074\,(0.026,\,0.122)$ & $0.045\,(0.019,\,0.071)$ & $0.177\,(0.119,\,0.236)$ & $0.166\,(0.104,\,0.227)$ \\
Stride length (10-30 s) & $0.038\,(-0.005,\,0.080)$ & $0.037\,(0.012,\,0.062)$ & $0.113\,(0.064,\,0.161)$ & $0.102\,(0.047,\,0.158)$ \\
P90 speed ($\geq$10 s) & $0.152\,(0.090,\,0.213)$ & $0.128\,(0.096,\,0.160)$ & $0.395\,(0.327,\,0.464)$ & $0.401\,(0.327,\,0.474)$ \\
Speed ($\geq$30 s) & $0.096\,(0.044,\,0.147)$ & $0.095\,(0.067,\,0.123)$ & $0.307\,(0.239,\,0.376)$ & $0.323\,(0.252,\,0.394)$ \\
Stride length ($\geq$30 s) & $0.046\,(0.004,\,0.088)$ & $0.060\,(0.034,\,0.085)$ & $0.177\,(0.120,\,0.235)$ & $0.172\,(0.110,\,0.234)$ \\
P90 speed ($\geq$30 s) & $0.165\,(0.108,\,0.222)$ & $0.148\,(0.119,\,0.177)$ & $0.470\,(0.399,\,0.541)$ & $0.490\,(0.414,\,0.565)$ \\
\addlinespace[1pt]
\multicolumn{5}{@{}l}{\textit{Rhythm}} \\
Mean cadence & $-0.006\,(-0.019,\,0.006)$ & $0.012\,(-0.001,\,0.025)$ & $0.042\,(0.012,\,0.072)$ & $0.032\,(-0.001,\,0.065)$ \\
Mean stride duration & $-0.000\,(-0.013,\,0.012)$ & $-0.011\,(-0.021,\,-0.002)$ & $0.030\,(0.000,\,0.059)$ & $0.023\,(-0.005,\,0.051)$ \\
Cadence ($\geq$30 s) & $0.032\,(-0.005,\,0.069)$ & $0.044\,(0.023,\,0.065)$ & $0.178\,(0.119,\,0.238)$ & $0.177\,(0.114,\,0.239)$ \\
Stride duration ($\geq$30 s) & $0.051\,(0.016,\,0.086)$ & $0.036\,(0.016,\,0.056)$ & $0.142\,(0.083,\,0.200)$ & $0.160\,(0.100,\,0.220)$ \\
P90 cadence ($\geq$30 s) & $0.068\,(0.022,\,0.114)$ & $0.082\,(0.058,\,0.106)$ & $0.306\,(0.236,\,0.377)$ & $0.312\,(0.237,\,0.387)$ \\
\addlinespace[1pt]
\multicolumn{5}{@{}l}{\textit{Gait variability}} \\
Cadence variability & $0.030\,(-0.004,\,0.064)$ & $0.027\,(0.008,\,0.046)$ & $0.162\,(0.101,\,0.223)$ & $0.140\,(0.078,\,0.201)$ \\
Stride-duration variability & $-0.010\,(-0.043,\,0.023)$ & $-0.010\,(-0.024,\,0.004)$ & $0.038\,(-0.005,\,0.080)$ & $-0.001\,(-0.016,\,0.014)$ \\
Speed variability ($\geq$30 s) & $0.150\,(0.091,\,0.208)$ & $0.126\,(0.094,\,0.159)$ & $0.389\,(0.312,\,0.465)$ & $0.416\,(0.335,\,0.497)$ \\
Stride-length variability ($\geq$30 s) & $0.116\,(0.066,\,0.167)$ & $0.090\,(0.061,\,0.118)$ & $0.265\,(0.200,\,0.329)$ & $0.275\,(0.205,\,0.344)$ \\
\bottomrule
\end{tabular}
\endgroup
\end{table}

\clearpage

\begin{table}[htp!]
\centering
\caption{Individual digital mobility outcomes in PFF with LLFDI Function Total as the outcome at baseline (T1; $n=316$). Columns report $R^2(Y\mid M_j)$, mean $R^2(X_k\mid M_j)$ across the five clinical reference measurements, and the UR and BR signal recovery estimates. Entries are estimates (95\% confidence intervals); estimates and intervals are not truncated.}
\label{tab:mobilised-marker-pff-llfdi-t1}
\begingroup
\fontsize{7.5}{8.6}\selectfont
\setlength{\tabcolsep}{1.5pt}
\renewcommand{\arraystretch}{1.02}
\begin{tabular}{@{}>{\raggedright\arraybackslash}p{0.255\textwidth}cccc@{}}
\toprule
 & Outcome prediction & Reference prediction & \multicolumn{2}{c}{Signal recovery} \\
\cmidrule(lr){2-2}\cmidrule(lr){3-3}\cmidrule(l){4-5}
DMO & $R^2(Y\mid M_j)$ & Mean $R^2(X_k\mid M_j)$ & UR & BR \\
\midrule
\addlinespace[1pt]
\multicolumn{5}{@{}l}{\textit{Walking amount}} \\
Walking duration & $0.460\,(0.381,\,0.538)$ & $0.307\,(0.261,\,0.353)$ & $0.597\,(0.524,\,0.671)$ & $0.585\,(0.510,\,0.661)$ \\
Steps & $0.482\,(0.406,\,0.558)$ & $0.313\,(0.269,\,0.358)$ & $0.614\,(0.540,\,0.687)$ & $0.598\,(0.524,\,0.672)$ \\
\addlinespace[1pt]
\multicolumn{5}{@{}l}{\textit{Walking pattern}} \\
Total walking bouts & $0.458\,(0.382,\,0.534)$ & $0.304\,(0.257,\,0.352)$ & $0.589\,(0.510,\,0.668)$ & $0.574\,(0.494,\,0.654)$ \\
Bouts $\geq$10 s & $0.390\,(0.296,\,0.485)$ & $0.279\,(0.229,\,0.329)$ & $0.542\,(0.458,\,0.626)$ & $0.539\,(0.455,\,0.622)$ \\
Bouts $\geq$30 s & $0.226\,(0.140,\,0.312)$ & $0.171\,(0.120,\,0.222)$ & $0.320\,(0.234,\,0.406)$ & $0.322\,(0.234,\,0.409)$ \\
Bouts $\geq$60 s & $0.195\,(0.109,\,0.281)$ & $0.128\,(0.081,\,0.175)$ & $0.247\,(0.167,\,0.326)$ & $0.248\,(0.164,\,0.332)$ \\
Mean bout duration & $0.073\,(0.026,\,0.120)$ & $0.057\,(0.023,\,0.092)$ & $0.116\,(0.069,\,0.162)$ & $0.027\,(0.007,\,0.047)$ \\
P90 bout duration & $0.061\,(0.003,\,0.119)$ & $0.013\,(-0.017,\,0.044)$ & $0.080\,(0.038,\,0.122)$ & $0.028\,(0.005,\,0.051)$ \\
Bout-duration variability & $0.187\,(0.095,\,0.278)$ & $0.126\,(0.081,\,0.172)$ & $0.268\,(0.191,\,0.346)$ & $0.274\,(0.192,\,0.355)$ \\
\addlinespace[1pt]
\multicolumn{5}{@{}l}{\textit{Pace}} \\
Speed (10-30 s) & $0.451\,(0.373,\,0.528)$ & $0.271\,(0.227,\,0.316)$ & $0.586\,(0.501,\,0.671)$ & $0.547\,(0.467,\,0.627)$ \\
Stride length (10-30 s) & $0.247\,(0.161,\,0.332)$ & $0.160\,(0.106,\,0.214)$ & $0.381\,(0.286,\,0.477)$ & $0.360\,(0.264,\,0.456)$ \\
P90 speed ($\geq$10 s) & $0.549\,(0.481,\,0.617)$ & $0.334\,(0.293,\,0.376)$ & $0.695\,(0.629,\,0.761)$ & $0.660\,(0.597,\,0.724)$ \\
Speed ($\geq$30 s) & $0.539\,(0.467,\,0.611)$ & $0.336\,(0.296,\,0.376)$ & $0.673\,(0.608,\,0.739)$ & $0.646\,(0.583,\,0.708)$ \\
Stride length ($\geq$30 s) & $0.286\,(0.185,\,0.387)$ & $0.240\,(0.186,\,0.293)$ & $0.518\,(0.430,\,0.606)$ & $0.477\,(0.392,\,0.562)$ \\
P90 speed ($\geq$30 s) & $0.586\,(0.519,\,0.654)$ & $0.368\,(0.327,\,0.410)$ & $0.735\,(0.678,\,0.792)$ & $0.704\,(0.644,\,0.763)$ \\
\addlinespace[1pt]
\multicolumn{5}{@{}l}{\textit{Rhythm}} \\
Mean cadence & $0.217\,(0.140,\,0.294)$ & $0.133\,(0.092,\,0.174)$ & $0.223\,(0.147,\,0.299)$ & $0.186\,(0.125,\,0.247)$ \\
Mean stride duration & $0.080\,(0.020,\,0.139)$ & $0.033\,(0.002,\,0.064)$ & $0.077\,(0.025,\,0.129)$ & $0.076\,(0.036,\,0.116)$ \\
Cadence ($\geq$30 s) & $0.303\,(0.211,\,0.395)$ & $0.151\,(0.105,\,0.196)$ & $0.275\,(0.183,\,0.366)$ & $0.237\,(0.157,\,0.317)$ \\
Stride duration ($\geq$30 s) & $0.186\,(0.121,\,0.252)$ & $0.069\,(0.030,\,0.109)$ & $0.163\,(0.094,\,0.232)$ & $0.109\,(0.056,\,0.162)$ \\
P90 cadence ($\geq$30 s) & $0.371\,(0.284,\,0.459)$ & $0.193\,(0.148,\,0.238)$ & $0.400\,(0.306,\,0.494)$ & $0.351\,(0.261,\,0.441)$ \\
\addlinespace[1pt]
\multicolumn{5}{@{}l}{\textit{Gait variability}} \\
Cadence variability & $0.042\,(-0.007,\,0.091)$ & $0.032\,(0.002,\,0.062)$ & $0.058\,(0.018,\,0.098)$ & $0.055\,(0.018,\,0.091)$ \\
Stride-duration variability & $-0.022\,(-0.058,\,0.013)$ & $0.000\,(-0.019,\,0.019)$ & $0.006\,(-0.028,\,0.040)$ & $0.017\,(-0.007,\,0.041)$ \\
Speed variability ($\geq$30 s) & $0.255\,(0.167,\,0.343)$ & $0.182\,(0.130,\,0.234)$ & $0.360\,(0.273,\,0.448)$ & $0.344\,(0.256,\,0.432)$ \\
Stride-length variability ($\geq$30 s) & $0.205\,(0.135,\,0.276)$ & $0.143\,(0.096,\,0.191)$ & $0.273\,(0.199,\,0.347)$ & $0.254\,(0.176,\,0.331)$ \\
\bottomrule
\end{tabular}
\endgroup
\end{table}

\clearpage

\subsection{Sensitivity to estimation of \texorpdfstring{$\alpha_0$}{alpha0}}\label{sec:supp-mobilised-alpha}

To assess sensitivity to the regression used to estimate $\alpha_0(x)=E_0\{\phi(M)\mid X=x\}$, we replace the primary $\alpha_0$ learner with multiresponse kernel ridge regression using a Gaussian kernel. All other analysis components, including the samples, basis functions, cross-fitting splits, outcome nuisance fits, and denominator estimates, are held fixed.

Table~\ref{tab:mobilised-alpha-kernel-ridge} shows the results. The joint-panel estimates remain close to those from the primary analysis, and the leading individual DMO is unchanged in all six cohort--outcome analyses. More generally, the pattern of recovery across the individual DMOs is largely preserved. These results indicate that the Mobilise-D conclusions are not sensitive to replacing the primary regression method for $\alpha_0$ with Gaussian kernel ridge regression. This sensitivity analysis concerns estimation of $\alpha_0$ and does not assess the basis restriction itself.

\begin{landscape}
\begin{table}[htp!]
\centering
\caption{Mobilise-D sensitivity analysis for estimation of $\alpha_0(x)=E_0\{\phi(M)\mid X=x\}$. BR estimates use multiresponse kernel ridge regression with a Gaussian kernel for $\alpha_0$; all other analysis choices match the primary analysis. Entries are estimates with 95\% Wald confidence intervals for the joint 24-DMO panel and individual DMOs at baseline (T1).}
\label{tab:mobilised-alpha-kernel-ridge}
\begingroup\renewcommand{\baselinestretch}{1}\fontsize{8}{9.5}\selectfont
\setlength{\tabcolsep}{2pt}\renewcommand{\arraystretch}{1.03}
\begin{tabular*}{\linewidth}{@{\extracolsep{\fill}}lcccccc@{}}
\toprule
Candidate & MS & PD & MS & PD & COPD & PFF \\
 & MSWS-12 & MDS-UPDRS II & LLFDI & LLFDI & LLFDI & LLFDI \\
 & $n=479$ & $n=514$ & $n=489$ & $n=513$ & $n=502$ & $n=316$ \\
\midrule
\textbf{Joint 24-DMO panel} & $0.630\,(0.576,0.684)$ & $0.348\,(0.224,0.472)$ & $0.560\,(0.506,0.614)$ & $0.450\,(0.387,0.513)$ & $0.615\,(0.541,0.689)$ & $0.770\,(0.717,0.822)$ \\
\midrule
Walking duration & $0.300\,(0.233,0.368)$ & $0.071\,(0.020,0.123)$ & $0.287\,(0.222,0.353)$ & $0.127\,(0.074,0.181)$ & $0.442\,(0.361,0.523)$ & $0.586\,(0.513,0.659)$ \\
Steps & $0.365\,(0.296,0.433)$ & $0.077\,(0.023,0.131)$ & $0.344\,(0.278,0.410)$ & $0.146\,(0.090,0.203)$ & $0.455\,(0.374,0.537)$ & $0.599\,(0.528,0.671)$ \\
Total walking bouts & $0.198\,(0.139,0.258)$ & $0.108\,(0.053,0.162)$ & $0.181\,(0.126,0.236)$ & $0.142\,(0.089,0.195)$ & $0.316\,(0.233,0.399)$ & $0.572\,(0.495,0.650)$ \\
Bouts $\geq$10 s & $0.210\,(0.149,0.270)$ & $0.084\,(0.037,0.132)$ & $0.195\,(0.140,0.251)$ & $0.118\,(0.070,0.165)$ & $0.369\,(0.287,0.450)$ & $0.535\,(0.454,0.616)$ \\
Bouts $\geq$30 s & $0.250\,(0.182,0.317)$ & $0.050\,(0.015,0.085)$ & $0.240\,(0.175,0.305)$ & $0.075\,(0.036,0.114)$ & $0.401\,(0.326,0.475)$ & $0.322\,(0.236,0.408)$ \\
Bouts $\geq$60 s & $0.286\,(0.214,0.358)$ & $0.016\,(-0.010,0.041)$ & $0.280\,(0.208,0.353)$ & $0.035\,(0.004,0.065)$ & $0.298\,(0.227,0.370)$ & $0.255\,(0.171,0.339)$ \\
Mean bout duration & $0.019\,(0.000,0.039)$ & $0.004\,(-0.009,0.018)$ & $0.026\,(0.005,0.046)$ & $0.011\,(-0.005,0.027)$ & $0.102\,(0.051,0.153)$ & $0.027\,(0.006,0.048)$ \\
P90 bout duration & $0.144\,(0.090,0.199)$ & $0.108\,(0.021,0.196)$ & $0.142\,(0.090,0.193)$ & $0.050\,(0.021,0.078)$ & $0.198\,(0.131,0.264)$ & $0.028\,(0.005,0.051)$ \\
Bout-duration variability & $0.282\,(0.212,0.353)$ & $0.004\,(-0.010,0.018)$ & $0.266\,(0.197,0.334)$ & $0.022\,(-0.002,0.046)$ & $0.243\,(0.171,0.316)$ & $0.281\,(0.199,0.363)$ \\
Speed (10-30 s) & $0.334\,(0.269,0.398)$ & $0.200\,(0.123,0.277)$ & $0.292\,(0.226,0.358)$ & $0.300\,(0.237,0.364)$ & $0.157\,(0.096,0.218)$ & $0.553\,(0.474,0.632)$ \\
Stride length (10-30 s) & $0.101\,(0.056,0.146)$ & $0.160\,(0.086,0.233)$ & $0.089\,(0.045,0.132)$ & $0.244\,(0.181,0.307)$ & $0.098\,(0.043,0.153)$ & $0.361\,(0.265,0.457)$ \\
P90 speed ($\geq$10 s) & $0.490\,(0.428,0.552)$ & $0.216\,(0.129,0.302)$ & $0.442\,(0.377,0.507)$ & $0.331\,(0.267,0.395)$ & $0.380\,(0.307,0.454)$ & $0.665\,(0.605,0.726)$ \\
Speed ($\geq$30 s) & $0.472\,(0.408,0.537)$ & $0.174\,(0.095,0.253)$ & $0.421\,(0.352,0.489)$ & $0.279\,(0.214,0.344)$ & $0.308\,(0.236,0.381)$ & $0.653\,(0.591,0.715)$ \\
Stride length ($\geq$30 s) & $0.212\,(0.147,0.277)$ & $0.181\,(0.092,0.269)$ & $0.202\,(0.137,0.268)$ & $0.271\,(0.208,0.334)$ & $0.163\,(0.101,0.224)$ & $0.477\,(0.391,0.563)$ \\
P90 speed ($\geq$30 s) & $0.519\,(0.455,0.583)$ & $0.213\,(0.127,0.300)$ & $0.470\,(0.407,0.534)$ & $0.349\,(0.285,0.412)$ & $0.468\,(0.391,0.544)$ & $0.709\,(0.652,0.766)$ \\
Mean cadence & $0.246\,(0.185,0.308)$ & $0.007\,(-0.010,0.025)$ & $0.195\,(0.141,0.248)$ & $0.011\,(-0.006,0.029)$ & $0.032\,(-0.002,0.065)$ & $0.191\,(0.130,0.252)$ \\
Mean stride duration & $0.120\,(0.082,0.159)$ & $0.009\,(-0.012,0.029)$ & $0.105\,(0.067,0.142)$ & $0.013\,(-0.006,0.031)$ & $0.022\,(-0.006,0.049)$ & $0.077\,(0.037,0.118)$ \\
Cadence ($\geq$30 s) & $0.414\,(0.346,0.481)$ & $0.026\,(-0.003,0.054)$ & $0.343\,(0.278,0.408)$ & $0.041\,(0.013,0.069)$ & $0.174\,(0.112,0.237)$ & $0.246\,(0.165,0.327)$ \\
Stride duration ($\geq$30 s) & $0.286\,(0.219,0.353)$ & $0.036\,(0.004,0.068)$ & $0.260\,(0.194,0.325)$ & $0.064\,(0.028,0.099)$ & $0.155\,(0.096,0.214)$ & $0.110\,(0.056,0.165)$ \\
P90 cadence ($\geq$30 s) & $0.476\,(0.410,0.541)$ & $0.049\,(0.013,0.084)$ & $0.400\,(0.336,0.465)$ & $0.093\,(0.052,0.134)$ & $0.302\,(0.228,0.376)$ & $0.363\,(0.273,0.454)$ \\
Cadence variability & $0.014\,(-0.003,0.031)$ & $0.055\,(0.005,0.105)$ & $0.015\,(-0.003,0.032)$ & $0.046\,(0.012,0.081)$ & $0.134\,(0.074,0.195)$ & $0.053\,(0.017,0.088)$ \\
Stride-duration variability & $0.071\,(0.038,0.103)$ & $0.014\,(-0.012,0.040)$ & $0.044\,(0.020,0.068)$ & $0.007\,(-0.008,0.023)$ & $-0.002\,(-0.015,0.012)$ & $0.017\,(-0.007,0.041)$ \\
Speed variability ($\geq$30 s) & $0.196\,(0.140,0.252)$ & $0.118\,(0.057,0.180)$ & $0.199\,(0.147,0.251)$ & $0.203\,(0.148,0.258)$ & $0.393\,(0.314,0.473)$ & $0.339\,(0.252,0.425)$ \\
Stride-length variability ($\geq$30 s) & $0.059\,(0.022,0.095)$ & $0.093\,(0.035,0.151)$ & $0.074\,(0.035,0.113)$ & $0.144\,(0.094,0.195)$ & $0.259\,(0.191,0.328)$ & $0.249\,(0.173,0.326)$ \\
\bottomrule
\end{tabular*}
\endgroup
\end{table}
\end{landscape}

%%%%%%%%%%%%%%%%%%%%%%%%%%%%%%%%%%%%%%%%%%%%%%%%%%%%%%%%%%%%%%%%%%%%%%%%%%%%%%

%%%%%%%%%%%%%%%%%%%%%%%%%%%%%%%%%%%%%%%%%%%%%%%%%%%%%%%%%%%%%%%%%%%%%%%%%%%%%%

\clearpage
\bibliography{references}

@article{Adusumilli2018,
  author    = {Adusumilli, Gautam and Lancia, Samantha and Levasseur, Victoria A. and Amblee, Vaishak and Orchard, Megan and Wagner, Joanne M. and others},
  title     = {Turning Is an Important Marker of Balance Confidence and Walking Limitation in Persons with Multiple Sclerosis},
  journal   = {PLOS ONE},
  volume    = {13},
  number    = {6},
  pages     = {e0198178},
  year      = {2018},
  doi       = {10.1371/journal.pone.0198178}
}

@article{delong1988,
  author  = {DeLong, Elizabeth R. and DeLong, David M. and Clarke-Pearson, Daniel L.},
  title   = {Comparing the Areas under Two or More Correlated Receiver Operating Characteristic Curves: A Nonparametric Approach},
  journal = {Biometrics},
  year    = {1988},
  volume  = {44},
  number  = {3},
  pages   = {837--845},
  doi     = {10.2307/2531595}
}

@article{robin2011,
  author  = {Robin, Xavier and Turck, Natacha and Hainard, Alexandre and Tiberti, Natalia and Lisacek, Fr{\'e}d{\'e}rique and Sanchez, Jean-Charles and others},
  title   = {{pROC}: An Open-Source Package for {R} and {S+} to Analyze and Compare {ROC} Curves},
  journal = {BMC Bioinformatics},
  year    = {2011},
  volume  = {12},
  pages   = {77},
  doi     = {10.1186/1471-2105-12-77}
}

@article{Amadoru2020,
  author    = {Amadoru, Sanka and Dor{\'e}, Vincent and McLean, Catriona A. and Hinton, Fairlie and Shepherd, Claire E. and Halliday, Glenda M. and others},
  title     = {Comparison of Amyloid {PET} Measured in Centiloid Units with Neuropathological Findings in Alzheimer's Disease},
  journal   = {Alzheimer's Research \& Therapy},
  volume    = {12},
  number    = {1},
  pages     = {22},
  year      = {2020},
  doi       = {10.1186/s13195-020-00587-5}
}

@article{Bang2005,
  author    = {Bang, Heejung and Robins, James M.},
  title     = {Doubly Robust Estimation in Missing Data and Causal Inference Models},
  journal   = {Biometrics},
  volume    = {61},
  number    = {4},
  pages     = {962--973},
  year      = {2005},
  doi       = {10.1111/j.1541-0420.2005.00377.x}
}

@misc{Becker2026,
  author       = {Becker, Clemens and Miller, Ram and Rochester, Lynn and Roubenoff, Ronenn and Rooks, Daniel and Maetzler, Walter and others},
  title        = {{Mobilise-D} Clinical Validation Study ({CVS}) Dataset},
  year         = {2026},
  howpublished = {Zenodo, Version 1.0.0},
  note         = {Data set},
  doi          = {10.5281/zenodo.21060991}
}

@book{bickel1993,
  author    = {Bickel, Peter J. and Klaassen, Chris A. J. and Ritov, Ya'acov and Wellner, Jon A.},
  title     = {Efficient and Adaptive Estimation for Semiparametric Models},
  publisher = {Johns Hopkins University Press},
  address   = {Baltimore},
  year      = {1993}
}

@article{Brittain2026,
  author    = {Brittain, Gavin and Long, Michael and Buckley, Ellen and Becker, Clemens and Buekers, Joren and de las Heras, Mart{\'i} and others},
  title     = {Testing the Construct Validity of Real-World Digital Mobility Outcomes in Multiple Sclerosis},
  journal   = {Multiple Sclerosis Journal},
  pages     = {13524585261464537},
  year      = {2026},
  doi       = {10.1177/13524585261464537}
}

@article{Buekers2025,
  author    = {Buekers, Joren and Chernova, Julia and Koch, Sarah and Marchena, Jos{\'e} and Lemos, Jorge and Becker, Clemens and others},
  title     = {Digital Assessment of Real-World Walking in People with Impaired Mobility: How Many Hours and Days Are Needed?},
  journal   = {International Journal of Behavioral Nutrition and Physical Activity},
  volume    = {22},
  number    = {1},
  pages     = {148},
  year      = {2025},
  doi       = {10.1186/s12966-025-01851-3}
}

@book{Carroll2006,
  author    = {Carroll, Raymond J. and Ruppert, David and Stefanski, Leonard A. and Crainiceanu, Ciprian M.},
  title     = {Measurement Error in Nonlinear Models: A Modern Perspective},
  edition   = {2},
  publisher = {Chapman and Hall/CRC},
  year      = {2006},
  doi       = {10.1201/9781420010138}
}

@inproceedings{chen2024zipper,
  author    = {Chen, Geng and Jia, Yinxu and Wang, Guanghui and Zou, Changliang},
  title     = {Zipper: Addressing Degeneracy in Algorithm-Agnostic Inference},
  booktitle = {Advances in Neural Information Processing Systems},
  volume    = {37},
  pages     = {65884--65911},
  year      = {2024},
  doi       = {10.52202/079017-2106}
}

@article{Chen2020,
  author    = {Chen, Liang-Kung and Woo, Jean and Assantachai, Prasert and Auyeung, Tung-Wai and Chou, Ming-Yueh and Iijima, Katsuya and others},
  title     = {Asian Working Group for Sarcopenia: 2019 Consensus Update on Sarcopenia Diagnosis and Treatment},
  journal   = {Journal of the American Medical Directors Association},
  volume    = {21},
  number    = {3},
  pages     = {300--307.e2},
  year      = {2020},
  doi       = {10.1016/j.jamda.2019.12.012}
}

@article{Chernozhukov2018,
  author    = {Chernozhukov, Victor and Chetverikov, Denis and Demirer, Mert and Duflo, Esther and Hansen, Christian and Newey, Whitney and others},
  title     = {Double/Debiased Machine Learning for Treatment and Structural Parameters},
  journal   = {The Econometrics Journal},
  volume    = {21},
  number    = {1},
  pages     = {C1--C68},
  year      = {2018},
  doi       = {10.1111/ectj.12097}
}

@misc{Chernozhukov2026,
  author        = {Chernozhukov, Victor and Newey, Whitney and Singh, Rahul and Syrgkanis, Vasilis},
  title         = {Automatic Debiased Machine Learning for Dynamic Treatment Effects and General Nested Functionals},
  year          = {2026},
  eprint        = {2203.13887},
  archivePrefix = {arXiv},
  primaryClass  = {econ.EM}
}

@article{ChernozhukovNeweySingh2022a,
  author    = {Chernozhukov, Victor and Newey, Whitney K. and Singh, Rahul},
  title     = {Automatic Debiased Machine Learning of Causal and Structural Effects},
  journal   = {Econometrica},
  volume    = {90},
  number    = {3},
  pages     = {967--1027},
  year      = {2022}
}

@article{Cleveland1988,
  author    = {Cleveland, William S. and Devlin, Susan J.},
  title     = {Locally Weighted Regression: An Approach to Regression Analysis by Local Fitting},
  journal   = {Journal of the American Statistical Association},
  volume    = {83},
  number    = {403},
  pages     = {596--610},
  year      = {1988},
  doi       = {10.1080/01621459.1988.10478639}
}

@article{Dai2024,
  author    = {Dai, Ben and Shen, Xiaotong and Pan, Wei},
  title     = {Significance Tests of Feature Relevance for a Black-Box Learner},
  journal   = {IEEE Transactions on Neural Networks and Learning Systems},
  volume    = {35},
  number    = {2},
  pages     = {1898--1911},
  year      = {2024},
  doi       = {10.1109/TNNLS.2022.3185742}
}

@article{Eckert2026,
  author    = {Eckert, Tobias and Berge, Martin Aursand and Long, Michael and de las Heras, Mart{\'i} and Alvarez, Paula and Blain, Hubert and others},
  title     = {Construct Validity of Real-World Digital Mobility Outcomes in Patients after Proximal Femoral Fracture: A Cross-Sectional Observational Study},
  journal   = {Scientific Reports},
  volume    = {16},
  number    = {1},
  pages     = {9535},
  year      = {2026},
  doi       = {10.1038/s41598-026-43297-y}
}

@article{Elliott2023,
  author    = {Elliott, Michael R.},
  title     = {Surrogate Endpoints in Clinical Trials},
  journal   = {Annual Review of Statistics and Its Application},
  volume    = {10},
  pages     = {75--96},
  year      = {2023},
  doi       = {10.1146/annurev-statistics-032921-035359}
}

@article{farrell2021,
  author  = {Farrell, Michelle E. and Jiang, Shu and Schultz, Aaron P. and Properzi, Michael J. and Price, Julie C. and Becker, J. Alex and others},
  title   = {Defining the Lowest Threshold for Amyloid-PET to Predict Future Cognitive Decline and Amyloid Accumulation},
  journal = {Neurology},
  year    = {2021},
  volume  = {96},
  number  = {4},
  pages   = {e619--e631},
  doi     = {10.1212/WNL.0000000000011214}
}

@misc{Fisher2023,
  author        = {Fisher, Aaron and Fisher, Virginia},
  title         = {Three-Way Cross-Fitting and Pseudo-Outcome Regression for Estimation of Conditional Effects and Other Linear Functionals},
  year          = {2023},
  eprint        = {2306.07230},
  archivePrefix = {arXiv},
  primaryClass  = {stat.ME}
}

@article{Goldsack2020,
  author    = {Goldsack, Jennifer C. and Coravos, Andrea and Bakker, Jessie P. and Bent, Brinnae and Dowling, Ariel V. and Fitzer-Attas, Cheryl and others},
  title     = {Verification, Analytical Validation, and Clinical Validation ({V3}): The Foundation of Determining Fit-for-Purpose for Biometric Monitoring Technologies ({BioMeTs})},
  journal   = {npj Digital Medicine},
  volume    = {3},
  number    = {1},
  pages     = {55},
  year      = {2020},
  doi       = {10.1038/s41746-020-0260-4}
}

@manual{gold2025,
  author = {{Global Initiative for Chronic Obstructive Lung Disease}},
  title  = {Global Strategy for Prevention, Diagnosis and Management of {COPD}: 2025 Report},
  year   = {2025},
  url    = {https://goldcopd.org/2025-gold-report/},
  note   = {Accessed August 31, 2026}
}

@article{Goetz2008,
  author    = {Goetz, Christopher G. and Tilley, Barbara C. and Shaftman, Stephanie R. and Stebbins, Glenn T. and Fahn, Stanley and Martinez-Martin, Pablo and others},
  title     = {Movement Disorder Society-Sponsored Revision of the Unified Parkinson's Disease Rating Scale ({MDS-UPDRS}): Scale Presentation and Clinimetric Testing Results},
  journal   = {Movement Disorders},
  volume    = {23},
  number    = {15},
  pages     = {2129--2170},
  year      = {2008},
  doi       = {10.1002/mds.22340}
}

@article{Haley2002,
  author    = {Haley, Stephen M. and Jette, Alan M. and Coster, Wendy J. and Kooyoomjian, Jill T. and Levenson, Suzette and Heeren, Tim and others},
  title     = {Late Life Function and Disability Instrument: II. Development and Evaluation of the Function Component},
  journal   = {The Journals of Gerontology: Series A},
  volume    = {57},
  number    = {4},
  pages     = {M217--M222},
  year      = {2002},
  doi       = {10.1093/gerona/57.4.M217}
}

@article{Hansson2018,
  author    = {Hansson, Oskar and Seibyl, John and Stomrud, Erik and Zetterberg, Henrik and Trojanowski, John Q. and Bittner, Tobias and others},
  title     = {{CSF} Biomarkers of Alzheimer's Disease Concord with Amyloid-{$\beta$} {PET} and Predict Clinical Progression: A Study of Fully Automated Immunoassays in {BioFINDER} and {ADNI} Cohorts},
  journal   = {Alzheimer's \& Dementia},
  volume    = {14},
  number    = {11},
  pages     = {1470--1481},
  year      = {2018},
  doi       = {10.1016/j.jalz.2018.01.010}
}

@article{Hobart2003,
  author    = {Hobart, J. C. and Riazi, A. and Lamping, D. L. and Fitzpatrick, R. and Thompson, A. J.},
  title     = {Measuring the Impact of {MS} on Walking Ability},
  journal   = {Neurology},
  volume    = {60},
  number    = {1},
  pages     = {31--36},
  year      = {2003},
  doi       = {10.1212/WNL.60.1.31}
}

@article{Jack2018,
  author    = {Jack, Clifford R., Jr. and Bennett, David A. and Blennow, Kaj and Carrillo, Maria C. and Dunn, Billy and Haeberlein, Samantha Budd and others},
  title     = {{NIA-AA} Research Framework: Toward a Biological Definition of Alzheimer's Disease},
  journal   = {Alzheimer's \& Dementia},
  volume    = {14},
  number    = {4},
  pages     = {535--562},
  year      = {2018},
  doi       = {10.1016/j.jalz.2018.02.018}
}

@article{Jack2023,
  author    = {Jack, Clifford R., Jr. and Wiste, Heather J. and Algeciras-Schimnich, Alicia and Figdore, Dan J. and Schwarz, Christopher G. and Lowe, Val J. and others},
  title     = {Predicting Amyloid {PET} and Tau {PET} Stages with Plasma Biomarkers},
  journal   = {Brain},
  volume    = {146},
  number    = {5},
  pages     = {2029--2044},
  year      = {2023},
  doi       = {10.1093/brain/awad042}
}

@article{Kaaks1997,
  author    = {Kaaks, R. J.},
  title     = {Biochemical Markers as Additional Measurements in Studies of the Accuracy of Dietary Questionnaire Measurements: Conceptual Issues},
  journal   = {The American Journal of Clinical Nutrition},
  volume    = {65},
  number    = {4},
  pages     = {1232S--1239S},
  year      = {1997},
  doi       = {10.1093/ajcn/65.4.1232S}
}

@incollection{Kennedy2024,
  author    = {Kennedy, Edward H.},
  title     = {Semiparametric Doubly Robust Targeted Double Machine Learning: A Review},
  booktitle = {Handbook of Statistical Methods for Precision Medicine},
  editor    = {Laber, Eric B. and Chakraborty, Bibhas and Moodie, Erica E. M. and Cai, Tianxi and van der Laan, Mark J.},
  chapter   = {10},
  pages     = {207--236},
  publisher = {Chapman and Hall/CRC},
  year      = {2024},
  doi       = {10.1201/9781003216223-10}
}

@article{Keogh2020,
  author    = {Keogh, Ruth H. and Shaw, Pamela A. and Gustafson, Paul and Carroll, Raymond J. and Deffner, Veronika and Dodd, Kevin W. and others},
  title     = {{STRATOS} Guidance Document on Measurement Error and Misclassification of Variables in Observational Epidemiology: Part 1---Basic Theory and Simple Methods of Adjustment},
  journal   = {Statistics in Medicine},
  volume    = {39},
  number    = {16},
  pages     = {2197--2231},
  year      = {2020},
  doi       = {10.1002/sim.8532}
}

@article{Kurtzke1983,
  author    = {Kurtzke, John F.},
  title     = {Rating Neurologic Impairment in Multiple Sclerosis: An Expanded Disability Status Scale ({EDSS})},
  journal   = {Neurology},
  volume    = {33},
  number    = {11},
  pages     = {1444--1452},
  year      = {1983},
  doi       = {10.1212/WNL.33.11.1444}
}

@article{Landau2010,
  author    = {Landau, S. M. and Harvey, D. and Madison, C. M. and Reiman, E. M. and Foster, N. L. and Aisen, P. S. and others},
  title     = {Comparing Predictors of Conversion and Decline in Mild Cognitive Impairment},
  journal   = {Neurology},
  volume    = {75},
  number    = {3},
  pages     = {230--238},
  year      = {2010},
  doi       = {10.1212/WNL.0b013e3181e8e8b8}
}

@article{Lei2018,
  author    = {Lei, Jing and G'Sell, Max and Rinaldo, Alessandro and Tibshirani, Ryan J. and Wasserman, Larry},
  title     = {Distribution-Free Predictive Inference for Regression},
  journal   = {Journal of the American Statistical Association},
  volume    = {113},
  number    = {523},
  pages     = {1094--1111},
  year      = {2018},
  doi       = {10.1080/01621459.2017.1307116}
}

@article{MartinezMartin2015,
  author    = {Mart{\'i}nez-Mart{\'i}n, Pablo and Rodr{\'i}guez-Bl{\'a}zquez, Carmen and Alvarez, Mario and Arakaki, Tomoko and Campos Arillo, V{\'i}ctor and Chan{\'a}, Pedro and others},
  title     = {Parkinson's Disease Severity Levels and {MDS-Unified Parkinson's Disease Rating Scale}},
  journal   = {Parkinsonism \& Related Disorders},
  volume    = {21},
  number    = {1},
  pages     = {50--54},
  year      = {2015},
  doi       = {10.1016/j.parkreldis.2014.10.026}
}

@article{MattssonCarlgren2023,
  author    = {Mattsson-Carlgren, Niklas and Salvad{\'o}, Gemma and Ashton, Nicholas J. and Tideman, Pontus and Stomrud, Erik and Zetterberg, Henrik and others},
  title     = {Prediction of Longitudinal Cognitive Decline in Preclinical Alzheimer Disease Using Plasma Biomarkers},
  journal   = {JAMA Neurology},
  volume    = {80},
  number    = {4},
  pages     = {360--369},
  year      = {2023},
  doi       = {10.1001/jamaneurol.2022.5272}
}

@article{McClean2026,
  author    = {McClean, Alec and Balakrishnan, Sivaraman and Kennedy, Edward H. and Wasserman, Larry},
  title     = {Double Cross-Fit Doubly Robust Estimators: Beyond Series Regression},
  journal   = {Journal of the Royal Statistical Society Series B: Statistical Methodology},
  volume    = {88},
  number    = {4},
  pages     = {1469--1491},
  year      = {2026},
  doi       = {10.1093/jrsssb/qkag057}
}

@article{Mikolaizak2022,
  author    = {Mikolaizak, A. Stefanie and Rochester, Lynn and Maetzler, Walter and Sharrack, Basil and Demeyer, Heleen and Mazz{\`a}, Claudia and others},
  title     = {Connecting Real-World Digital Mobility Assessment to Clinical Outcomes for Regulatory and Clinical Endorsement---The {Mobilise-D} Study Protocol},
  journal   = {PLOS ONE},
  volume    = {17},
  number    = {10},
  pages     = {e0269615},
  year      = {2022},
  doi       = {10.1371/journal.pone.0269615}
}

@book{Murphy2012,
  author    = {Murphy, Kevin P.},
  title     = {Machine Learning: A Probabilistic Perspective},
  publisher = {The MIT Press},
  address   = {Cambridge, MA},
  series    = {Adaptive Computation and Machine Learning},
  year      = {2012},
  isbn      = {9780262018029}
}

@article{Newey1994,
  author    = {Newey, Whitney K.},
  title     = {The Asymptotic Variance of Semiparametric Estimators},
  journal   = {Econometrica},
  volume    = {62},
  number    = {6},
  pages     = {1349--1382},
  year      = {1994}
}

@misc{Newey2018,
  author        = {Newey, Whitney K. and Robins, James R.},
  title         = {Cross-Fitting and Fast Remainder Rates for Semiparametric Estimation},
  year          = {2018},
  eprint        = {1801.09138},
  archivePrefix = {arXiv},
  primaryClass  = {math.ST},
  url           = {https://arxiv.org/abs/1801.09138}
}

@article{Ossenkoppele2018,
  author    = {Ossenkoppele, Rik and Rabinovici, Gil D. and Smith, Ruben and Cho, Hanna and Sch{\"o}ll, Michael and Strandberg, Olof and others},
  title     = {Discriminative Accuracy of {[${}^{18}\mathrm{F}$]}flortaucipir Positron Emission Tomography for Alzheimer Disease vs Other Neurodegenerative Disorders},
  journal   = {JAMA},
  volume    = {320},
  number    = {11},
  pages     = {1151--1162},
  year      = {2018},
  doi       = {10.1001/jama.2018.12917}
}

@article{Palmqvist2025,
  author    = {Palmqvist, Sebastian and Whitson, Heather E. and Allen, Laura A. and Suarez-Calvet, Marc and Galasko, Douglas and Karikari, Thomas K. and others},
  title     = {Alzheimer's Association Clinical Practice Guideline on the Use of Blood-Based Biomarkers in the Diagnostic Workup of Suspected Alzheimer's Disease within Specialized Care Settings},
  journal   = {Alzheimer's \& Dementia},
  volume    = {21},
  number    = {7},
  pages     = {e70535},
  year      = {2025},
  doi       = {10.1002/alz.70535}
}

@article{Prentice1989,
  author    = {Prentice, Ross L.},
  title     = {Surrogate Endpoints in Clinical Trials: Definition and Operational Criteria},
  journal   = {Statistics in Medicine},
  volume    = {8},
  number    = {4},
  pages     = {431--440},
  year      = {1989},
  doi       = {10.1002/sim.4780080407}
}

@article{Rosner1989,
  author    = {Rosner, B. and Willett, W. C. and Spiegelman, D.},
  title     = {Correction of Logistic Regression Relative Risk Estimates and Confidence Intervals for Systematic Within-Person Measurement Error},
  journal   = {Statistics in Medicine},
  volume    = {8},
  number    = {9},
  pages     = {1051--1069},
  year      = {1989},
  doi       = {10.1002/sim.4780080905}
}

@article{Schindler2024,
  author    = {Schindler, Suzanne E. and Petersen, Kellen K. and Saef, Benjamin and Tosun, Duygu and Shaw, Leslie M. and Zetterberg, Henrik and others},
  title     = {Head-to-Head Comparison of Leading Blood Tests for Alzheimer's Disease Pathology},
  journal   = {Alzheimer's \& Dementia},
  volume    = {20},
  number    = {11},
  pages     = {8074--8096},
  year      = {2024},
  doi       = {10.1002/alz.14315}
}

@article{Stone1982,
  author    = {Stone, Charles J.},
  title     = {Optimal Global Rates of Convergence for Nonparametric Regression},
  journal   = {The Annals of Statistics},
  volume    = {10},
  number    = {4},
  pages     = {1040--1053},
  year      = {1982}
}

@article{Toots2013,
  author    = {Toots, Annika and Rosendahl, Erik and Lundin-Olsson, Lillemor and Nordstr{\"o}m, Peter and Gustafson, Yngve and Littbrand, H{\aa}kan},
  title     = {Usual Gait Speed Independently Predicts Mortality in Very Old People: A Population-Based Study},
  journal   = {Journal of the American Medical Directors Association},
  volume    = {14},
  number    = {7},
  pages     = {529.e1--529.e6},
  year      = {2013},
  doi       = {10.1016/j.jamda.2013.04.006}
}

@article{Tuo2020,
  author    = {Tuo, Rui and Wang, Yan and Wu, C. F. Jeff},
  title     = {On the Improved Rates of Convergence for {Mat{\'e}rn}-Type Kernel Ridge Regression with Application to Calibration of Computer Models},
  journal   = {SIAM/ASA Journal on Uncertainty Quantification},
  volume    = {8},
  number    = {4},
  pages     = {1522--1547},
  year      = {2020},
  doi       = {10.1137/19M1304222}
}

@misc{FDA2025,
  author       = {{U.S. Food and Drug Administration}},
  title        = {{FDA Clears First Blood Test Used in Diagnosing Alzheimer's Disease}},
  howpublished = {FDA News Release},
  month        = {May},
  year         = {2025},
  url          = {https://www.fda.gov/news-events/press-announcements/fda-clears-first-blood-test-used-diagnosing-alzheimers-disease},
  note         = {Accessed: August 30, 2026}
}

@article{murphytopel1985,
  author  = {Murphy, Kevin M. and Topel, Robert H.},
  title   = {Estimation and Inference in Two-Step Econometric Models},
  journal = {Journal of Business \& Economic Statistics},
  volume  = {3}, number = {4}, pages = {370--379}, year = {1985}}

@incollection{newey1994large,
  author    = {Newey, Whitney K. and McFadden, Daniel},
  title     = {Large Sample Estimation and Hypothesis Testing},
  booktitle = {Handbook of Econometrics},
  editor    = {Engle, Robert F. and McFadden, Daniel L.},
  volume    = {4}, pages = {2111--2245},
  publisher = {Elsevier}, address = {Amsterdam}, year = {1994}}

@article{vanDerLaan2007,
  author    = {van der Laan, Mark J. and Polley, Eric C. and Hubbard, Alan E.},
  title     = {Super Learner},
  journal   = {Statistical Applications in Genetics and Molecular Biology},
  volume    = {6},
  number    = {1},
  year      = {2007},
  doi       = {10.2202/1544-6115.1309}
}

@book{vanDerLaan2011,
  author    = {van der Laan, Mark J. and Rose, Sherri},
  title     = {Targeted Learning: Causal Inference for Observational and Experimental Data},
  series    = {Springer Series in Statistics},
  publisher = {Springer},
  address   = {New York},
  year      = {2011},
  doi       = {10.1007/978-1-4419-9782-1}
}

@inproceedings{Wang2024,
  author    = {Wang, Wenshuo and Janson, Lucas and Lei, Lihua and Ramdas, Aaditya},
  title     = {Total Variation Floodgate for Variable Importance Inference in Classification},
  booktitle = {Proceedings of the 41st International Conference on Machine Learning},
  series    = {Proceedings of Machine Learning Research},
  volume    = {235},
  pages     = {50711--50725},
  year      = {2024},
  publisher = {PMLR}
}

@article{Wang2020,
  author    = {Wang, Xuan and Parast, Layla and Tian, Lu and Cai, Tianxi},
  title     = {Model-Free Approach to Quantifying the Proportion of Treatment Effect Explained by a Surrogate Marker},
  journal   = {Biometrika},
  volume    = {107},
  number    = {1},
  pages     = {107--122},
  year      = {2020},
  doi       = {10.1093/biomet/asz065}
}

@article{Williamson2021,
  author    = {Williamson, Brian D. and Gilbert, Peter B. and Carone, Marco and Simon, Noah},
  title     = {Nonparametric Variable Importance Assessment Using Machine Learning Techniques},
  journal   = {Biometrics},
  volume    = {77},
  number    = {1},
  pages     = {9--22},
  year      = {2021},
  doi       = {10.1111/biom.13392}
}

@article{Williamson2023,
  author    = {Williamson, Brian D. and Gilbert, Peter B. and Simon, Noah R. and Carone, Marco},
  title     = {A General Framework for Inference on Algorithm-Agnostic Variable Importance},
  journal   = {Journal of the American Statistical Association},
  volume    = {118},
  number    = {543},
  pages     = {1645--1658},
  year      = {2023},
  doi       = {10.1080/01621459.2021.2003200}
}

@misc{Zhang2022,
  author        = {Zhang, Lu and Janson, Lucas},
  title         = {Floodgate: Inference for Model-Free Variable Importance},
  year          = {2022},
  eprint        = {2007.01283},
  archivePrefix = {arXiv},
  primaryClass  = {stat.ME},
  url={https://arxiv.org/abs/2007.01283},
}

@inproceedings{ZiaUrRehman2021,
  author    = {Zia Ur Rehman, Rana and Rochester, Lynn and Yarnall, Alison J. and Del Din, Silvia},
  title     = {Predicting the Progression of Parkinson's Disease {MDS-UPDRS-III} Motor Severity Score from Gait Data Using Deep Learning},
  booktitle = {2021 43rd Annual International Conference of the IEEE Engineering in Medicine \& Biology Society (EMBC)},
  pages     = {249--252},
  year      = {2021},
  doi       = {10.1109/EMBC46164.2021.9630769}
}
\end{document}